\documentclass[12pt]{article}
\usepackage{geometry}
\usepackage{fullpage}
\usepackage{amsfonts}
\usepackage{graphicx}
\usepackage{mathrsfs}
\usepackage{amsmath}
\usepackage{amssymb}
\usepackage{float,color}
\usepackage{tabularx}
\usepackage[normalem]{ulem} 
\usepackage{enumerate}
\usepackage{lineno}
\usepackage{xr}
\usepackage{diagbox}
\usepackage{booktabs}
\usepackage{hyperref}
\usepackage{amsthm}
\usepackage{dsfont}
\usepackage[plain,noend]{algorithm2e}

\usepackage[round,authoryear]{natbib}

\usepackage{bbm}
\usepackage{bm}
\usepackage{subfigure}
\usepackage{caption}
\newtheorem{theorem}{Theorem}
\newtheorem{proposition}{Proposition}
\newtheorem{lemma}{Lemma}
\newtheorem{corollary}{Corollary}
\newtheorem{remark}{Remark}

\newenvironment{keywords}
  {\par\noindent\textbf{Keywords: }\ignorespaces}
  {\par}

\makeatletter
\renewcommand{\algocf@captiontext}[2]{#1\algocf@typo. \AlCapFnt{}#2}

\def\@algocf@capt@plain{top}
\renewcommand{\algocf@makecaption}[2]{%
  \addtolength{\hsize}{\algomargin}%
  \sbox\@tempboxa{\algocf@captiontext{#1}{#2}}%
  \ifdim\wd\@tempboxa >\hsize
    \hskip .5\algomargin%
    \parbox[t]{\hsize}{\algocf@captiontext{#1}{#2}}%
  \else
    \global\@minipagefalse%
    \hbox to\hsize{\box\@tempboxa}%
  \fi
  \addtolength{\hsize}{-\algomargin}%
}
\makeatother

\graphicspath{{./figures/}}

\def\bbH{\mathbb{H}}
\def\bbN{\mathbb{N}}
\def\calA{\mathcal{A}}

\def\calD{\mathcal{D}}
\def\calF{\mathcal{F}}
\def\calH{\mathcal{H}}
\def\calM{\mathcal{M}}
\def\calR{\mathcal{R}}
\def\calU{\mathcal{U}}

\newcommand{\ind}{\mathbbm{1}}
\newcommand{\FDP}{\mathrm{FDP}}
\newcommand{\FDR}{\mathrm{FDR}}
\newcommand{\bFDR}{\mathrm{bFDR}}
\newcommand{\kbFDR}{k\mbox{-}\mathrm{bFDR}}

\newcommand{\kFWER}{k\mbox{-}\mathrm{FWER}}
\newcommand{\decaykbFDR}{k\mbox{-}\mathrm{bFDR}_{\mathrm{decay}}}
\newcommand{\Power}{\operatorname{Power}}
\newcommand{\TP}{\operatorname{TP}}
\newcommand{\rank}{\operatorname{rank}}

\DeclareMathOperator{\pr}{pr}

\title{\bfseries Online generalized boundary false discovery rate control under arbitrary dependence}
\author{%
    Yifan Zhang$^{1}$\thanks{The first two authors contributed equally to this work.},
    Wentao Zhang$^{1}$\footnotemark[1],
    Changliang Zou$^{2}$\thanks{Correspondence to: Changliang Zou \texttt{<nk.chlzou@gmail.com>}, Haojie Ren \texttt{<haojieren@sjtu.edu.cn>}.}, and
    Haojie Ren$^{1}$\footnotemark[2]\\[0.2em]
    {\footnotesize\itshape $^{1}$School of Mathematical Sciences, Shanghai Jiao Tong University, Shanghai, China}\\
    {\footnotesize\itshape $^{2}$School of Statistics and Data Sciences, Nankai University, Tianjin, China}
}
\date{}

\begin{document}
\maketitle

\vspace{-1.5em}

\begin{abstract}
Online multiple testing procedures typically control an error rate over the full rejection set, without considering the reliability of least significant discoveries. To this end, we introduce the online $k$-boundary false discovery rate, the probability that the $k$ least significant discoveries are all false. To control this criterion, we propose BLOCK, a boundary-targeted online framework that designs the testing levels to preserve a closed-testing certificate for the evolving boundary. Once the boundary is established, only rejections that alter it require a new certificate. Under arbitrary dependence, BLOCK controls the probability of a boundary error occurring at any time along the stream and retains its guarantee at the data-dependent stopping time. We also show that the long-run power of BLOCK is fully characterized by its limiting boundary under an independent mixture model. We further develop computationally efficient implementations and extensions incorporating memory decay and feedback. Simulations and real data analyses illustrate the benefits of boundary error control in balancing discovery power and the reliability of marginal discoveries. 
\end{abstract}


\section{Introduction}
\label{sec:introduction}

In applications such as scientific screening, online experimentation and real-time monitoring, hypotheses often arise sequentially, requiring testing decisions before future hypotheses and their evidence become available. This setting can be formulated as an online multiple testing problem. At time $t$, the procedure observes evidence against a new null hypothesis $\mathbb H_t$ and must decide whether to reject it based on only the information currently available. Consequently, it must design testing levels sequentially while ensuring error rate control without knowing how many hypotheses will be tested in advance.

Classical online error criteria assess false discoveries across the entire rejection set. The familywise error rate (FWER) control bounds the probability of any false rejection, and its generalization $k$-FWER is the probability of making at least $k$ false rejections. Alpha-spending provides a direct construction for online FWER control under arbitrary dependence by allocating a prespecified sequence of testing levels with total budget at most $\alpha$ \citep{foster2008alpha}. With a total budget of at most $k\alpha$, the same construction yields online $k$-FWER control at level $\alpha$. Online Sidak and Online Fallback extend classical offline procedures, while Adaptive-Spending and ADDIS-Spending improve power through adaptation and discarding under suitable independence or local-dependence conditions \citep{tian2021online}. These guarantees restrict false rejections throughout the testing process and can be conservative for long testing streams. 

False discovery rate (FDR) instead controls the expected proportion of false discoveries \citep{benjamini1995controlling}. Early work on alpha-investing and generalized alpha-investing served as the fundamental framework for the online FDR control \citep{foster2008alpha,aharoni2014generalized}. Subsequent works include LOND and LORD \citep{javanmard2018online}, LORD++ and extensions to decaying-memory error criteria \citep{ramdas2017online}. Further refinements such as SAFFRON \citep{ramdas2018saffron} and ADDIS \citep{tian2019addis} improve power by adapting to estimated null proportions or exploiting conservative null distributions. More recently, \citet{xu2024online,zhang2025egai} developed procedures based on e-values that relax the dependence assumptions required by those p-value-based methods discussed above. However, FDR control guarantees only the average quality of the rejection set. Genuine discoveries accumulated early in the testing process can dilute the impact of subsequent false rejections on the overall error proportion. This raises a natural concern in sequential testing, where past discoveries can support increasingly liberal testing levels for future hypotheses \citep{ramdas2017online}. 

This limitation is consequential in applications such as sequential fraudulent transaction detection, where rejecting the null hypothesis that a transaction is legitimate flags it for intervention. Many online FDR procedures reward rejections with additional testing budget, allowing early detections of clear fraud to support more liberal testing levels for subsequent transactions \citep{ramdas2017online,zhang2026generalized}. Suppose that all 100 transactions flagged so far were fraudulent. A new transaction arrives with weaker evidence of fraud than any of those previously flagged. Even if this transaction were legitimate, flagging it would leave the proportion of false flags below $1\%$. In practice, each intervention incurs a review cost, and blocking a legitimate transaction may result in additional losses. Do the past 100 successful detections justify intervening on weaker evidence than for any transaction flagged so far? As transactions continue to arrive, the rejection boundary may expand further, but the costs of earlier interventions have already been incurred. It is therefore important to assess the reliability of discoveries that extend the rejection boundary throughout the testing process. 

Boundary-oriented error criteria have recently been investigated in offline multiple testing. To assess the reliability of the least significant discovery, \citet{soloff2024edge,xiang2026frequentist} introduced the boundary false discovery rate (bFDR), defined as the probability that this discovery is false. \citet{soloff2024edge} related bFDR to local false discovery rates and developed the Support Line procedure, while \citet{xiang2026frequentist} introduced a frequentist local false discovery rate and studied a closely related finite-sample boundary criterion. These results rely on independence assumptions for the p-values. \citet{zhang2026generalized} extended bFDR to the $k$ least significant discoveries through the $k$-boundary false discovery rate ($k$-bFDR). Their closure-based framework controls this criterion under arbitrary dependence and accommodates both p-values and e-values. 

Extending boundary error control to online multiple testing poses several challenges. In the offline setting, all hypotheses and their evidence are available when the rejection boundary is determined. In an online setting, the boundary evolves as new discoveries are made, and each testing decision must be made without access to future hypotheses and cannot subsequently be reversed. Simply rerunning an offline procedure on all hypotheses observed so far may change earlier decisions. It also requires repeated computation over an expanding collection, imposing a substantial cumulative burden over long streams. Moreover, controlling $k$-bFDR at each fixed time does not generally control the probability of encountering a false boundary when the process terminates at a data-dependent stopping time. 

In this paper, we introduce the online $k$-boundary false discovery rate and develop \textbf{B}oundary-\textbf{L}ocalized \textbf{O}nline \textbf{C}losure procedure (BLOCK) for its control. The key observation is that a new rejection may not alter the existing boundary. Once the boundary has formed, a more significant discovery can be added without affecting its validity, while a discovery entering the boundary requires a new guarantee. BLOCK exploits this distinction by applying the closure principle locally to the updated boundary. The resulting closed-testing certificate links an entirely false boundary to rejection of the intersection of all true null hypotheses. The main contributions of the paper are as follows. First, we establish that BLOCK controls the probability of an entirely null boundary occurring at any time along the testing stream under arbitrary dependence, thereby ensuring online $k$-bFDR control even under data-dependent stopping. This general framework accommodates a wide range of alpha-allocation rules and is compatible with both p-values and e-values. Second, under suitable structural conditions on the alpha-allocation rules, we derive simpler and more computationally efficient implementations that retain the error guarantee. Third, under an independent mixture model, we characterize the limiting power of BLOCK in terms of its limiting rejection boundary. Finally, we develop a memory-decay extension that incorporates the temporal relevance of discoveries and a feedback-enhanced extension that exploits subsequently revealed hypothesis states to refine boundary certification and testing levels. Simulations and real-data analyses illustrate the performance of the proposed procedures.

\section{Online \texorpdfstring{$k$}{k}-boundary false discovery rate control}
\label{sec:main}

\subsection{Sequential formulation and boundary error}
\label{sec:online_kbfdr}

Consider a sequence of null hypotheses $\bbH_1,\bbH_2,\ldots$. Let $\theta_t=0$ if $\bbH_t$ is true and $\theta_t=1$ otherwise, and write $\calH_0(t)=\{j\leq t:\theta_j=0\}$ for the set of true nulls up to time $t$. The procedure observes evidence for $\bbH_t$ and makes a decision $\delta_t$, where $\delta_t=1$ denotes rejection. In the main text, the evidence is a p-value $p_t$; an e-value version is given in Appendix~\ref{appendix:testing_via_e-values}. For the p-value formulation, each null p-value is assumed to be marginally super-uniform, that is, $\pr(p_t\leq u)\leq u$ for all $0\leq u\leq 1$ whenever $\theta_t=0$. The p-values may be arbitrarily dependent, and no conditional calibration given the past is required. Let $\calF_t=\sigma(p_1,\ldots,p_t)$ be the sigma-field that is generated by all observations that are available at time $t$. At time $t$, a predictable testing level $\alpha_t\in[0,1]$ is chosen with $\alpha_t$ measurable with respect to $\mathcal F_{t-1}$, and the decision is $\delta_t=\mathbbm 1\{p_t\leq\alpha_t\}$. We also allow the sentinel value $\alpha_t=-\infty$ to indicate that rejection is disabled. The rejection set at time $t$ is $\calR(t)=\{j\leq t:\delta_j=1\}$ and $R_t=|\mathcal R(t)|$. At each time $t$, an online procedure must choose a testing level $\alpha_t$ using the information available so far, while maintaining control of the target error criterion. 

Fix an integer $k\geq 1$ and a target level $\alpha\in(0,1)$ before testing. Throughout the paper, ties among p-values are broken in favor of the smaller index. For rejection set $\calR(t)$ at time $t$, let $i_{t}^{(r)}$ denote the index of the $r$th least significant discovery in $\calR(t)$, that is, the one with the $r$th largest p-value such that $p_{i_{t}^{(1)}}\geq \ldots\geq p_{i_{t}^{(R_t)}}$. When $R_t\geq k$, define the boundary set of $\calR(t)$ by
\begin{equation*}
\calM^k(t)=\left\{i_{t}^{(1)},\ldots,i_{t}^{(k)}\right\}, 
\label{eq:boundary_set}
\end{equation*}
standing for the set of the $k$ least significant discoveries made by time $t$. The online $k$-boundary false discovery rate is the probability that all $k$ discoveries at the boundary are false, defined as
\begin{equation}
\kbFDR(t)=\pr\{\calM^k(t)\subseteq\calH_0(t)\},
\label{eq:online_kbfdr_main}
\end{equation}
with the convention that this event does not occur when $R_t<k$ throughout this paper. For $k=1$, the criterion is the online $\bFDR(t)$, the probability that the least significant discovery made by time $t$ is false. 

An entirely null boundary entails at least $k$ false rejections. Hence,
\begin{equation*}
    \kbFDR(t)\leq \pr\{|\mathcal R(t)\cap\mathcal H_{0}(t)|\geq k\}=\kFWER(t),
\end{equation*}
and equality holds under the global null. Therefore, any online procedure that controls $k$-FWER at level $\alpha$ also controls online $k$-bFDR at the same level. However, such a procedure may be conservative, as it restricts false rejections across the full rejection set. 
Our goal is to control $\kbFDR(t)$ at level $\alpha$ for every $t\geq 1$ under arbitrary dependence, without requiring $k$-FWER control over the full rejection set.

\subsection{Boundary-localized closure and BLOCK}
\label{sec:boundary_closure}

Unlike its offline counterpart, the boundary set $\calM^k(t)$ evolves as new hypotheses are rejected. For $R_{t-1}\geq k$, define the boundary floor $B_{t-1}$ and the candidate boundary set $M_t^+$ by
\begin{equation*}
    B_{t-1}=p_{i_{t-1}^{(k)}},
    \qquad
    M_t^+=\left(\calM^k(t-1)\setminus\{i_{t-1}^{(k)}\}\right)\cup\{t\}.
\end{equation*}
A new rejection with $p_t\leq B_{t-1}$ leaves the boundary unchanged under the stated tie convention. A rejection with $p_t>B_{t-1}$ enters it by replacing $i_{t-1}^{(k)}$ with $t$ and produces the candidate boundary set $M_t^+$. Thus, once a boundary has been established, the key question is how to determine whether a new discovery can be admitted to the boundary while maintaining error control.

To address this question, we appeal to the closure principle \citep{marcus1976closed}, a fundamental approach to FWER control \citep{bretz2009graphical,hartog2025family,xu2025bringing} that has been generalized to $k$-FWER control \citep{guo2010stepwise} and online FWER control \citet{fischer2024online}. For $k$-bFDR control, the error of interest occurs when all members of the boundary are true nulls. This motivates a localized application of the closure principle to the intersection hypothesis indexed by the candidate boundary, allowing additional rejections that leave an already certified boundary unchanged.

The building block of our framework is the online $k$-local test. For a potentially infinite index set $J\subseteq \bbN$ with $|J|\geq k$, denote $\bbH_J=\cap_{j\in J}\bbH_{j}$ as the corresponding intersection null hypothesis. An online $k$-local test $\phi_J^k$ is an $\calF_{\sup J}$-measurable $\{0,1\}$-valued test of $\bbH_J$, with $\phi_J^k=1$ indicating rejection, where $\calF_\infty=\sigma(\bigcup_{s\geq0}\calF_s)$. It is a valid $k$-local test at level $\alpha$ if 
\begin{equation}
    \pr(\phi_J^k=1)\leq\alpha \text{ under }\bbH_J.
    \label{eq:local_validity}
\end{equation}
For $|J|<k$, we set $\phi_J^k=0$ by default. 

A useful family of local tests is obtained by alpha allocation. For each $J\subseteq\bbN$ with $|J|\geq k$, choose prespecified allocations $\{\alpha_j^{k,J}\in[0,1]:j\in J\}$ satisfying
\begin{equation}
    \sum_{j\in J}\alpha_j^{k,J}\leq k\alpha,
    \label{eq:alpha_allocation_sum}
\end{equation}
and set the corresponding $k$-local test as 
\begin{equation}
    \phi_J^k=\mathbbm 1\left\{\sum_{j\in J}\mathbbm 1\{p_j\leq \alpha_j^{k,J}\}\geq k \right\}.
    \label{eq:alpha_allocation_test}
\end{equation}
Marginal validity and Markov's inequality make this an $\alpha$-level test under arbitrary dependence. We call an index $j\in J$ a local hit in $J$ if $p_j\leq\alpha_j^{k,J}$. 

In an online problem, we need to make real-time decisions without utilizing future information, and the decision made at time $t$ must remain compatible with hypotheses that arrive after time $t$. Additionally, once a boundary has been certified, later hypotheses should not invalidate that certificate. These require the family of intersection tests to satisfy the predictability condition \citep{fischer2024online}. A family of online $k$-local tests $\{\phi_J^k\}_{J\subseteq\bbN}$ is predictable if, for every $t\geq k$ and every $J\subseteq[t]$,
\begin{equation}
\phi_J^k=1 \quad\Longrightarrow\quad\phi_{J\cup L}^k=1, \text { for every } L\subseteq\{\ell\in\bbN:\ell>t\}.
\label{eq:test_predictability}
\end{equation}
Predictability ensures that rejection of an intersection hypothesis based on the information available at time $t$ cannot be reversed when future hypotheses are appended. It is therefore the basic requirement that makes the closure construction compatible with online decision making. 

For a set $M\subseteq[t]$ of size $k$, define its boundary-closure certificate by
\begin{equation}
    \mathcal C_t(M)=\min_{J:\,M\subseteq J\subseteq[t]}\phi_J^k.
    \label{eq:boundary_certificate}
\end{equation}
We say that $M$ is certified at time $t$ if $\mathcal C_t(M)=1$, that is, if every intersection hypothesis containing $M$ is rejected. If all members of $M$ are true nulls, then $M\subseteq\calH_0(t)$, and certification necessarily implies $\phi_{\calH_0(t)}^k=1$. This is a localized use of the closure principle in the sense that it certifies the boundary as a set instead of requiring full closed-testing rejection of every element of $\mathcal R(t)$. Moreover, predictability ensures that
$\mathcal C_s(M)=1$ implies $\mathcal C_t(M)=1$ for all $t\geq s$ (Lemma~\ref{lem:persistence}). Thus, an existing boundary requires no further certification as long as its membership remains unchanged.

For a $k$-size set $M$, suppose $t\in M$ and $M\setminus\{t\}$ is determined before observing $p_t$. Hold the past fixed and replace $p_t$ by $u$, writing $\phi_J^{k,(u)}$ for the resulting local decision. Assume that these decisions are measurable functions of the past and $u$, and their rejection sets in $u\in[0,1]$ are closed lower intervals, possibly empty. Define the boundary-admission level
\begin{equation}
    \beta_t(M)=\sup\{u\in[0,1]:
    \phi_J^{k,(u)}=1\text{ for every }M\subseteq J\subseteq[t]\},
    \label{eq:beta}
\end{equation}
with $\sup\varnothing=-\infty$. The value $\beta_t(M)=-\infty$ denotes a disabled rejection branch. Its nonempty feasible set is $[0,\beta_t(M)]$, and $\beta_t(M)$ is $\calF_{t-1}$-measurable. In particular, Lemma~\ref{lem:interval} gives that $p_t\leq\beta_t(M)$ holds if and only if $\mathcal{C}_t(M)=1$ holds. Hence, $\beta_t(M)$ is the largest testing level at which admitting $t$ to the candidate boundary preserves its certification. 

\begin{figure}[htb]
    \centering
    \includegraphics[width=\linewidth]{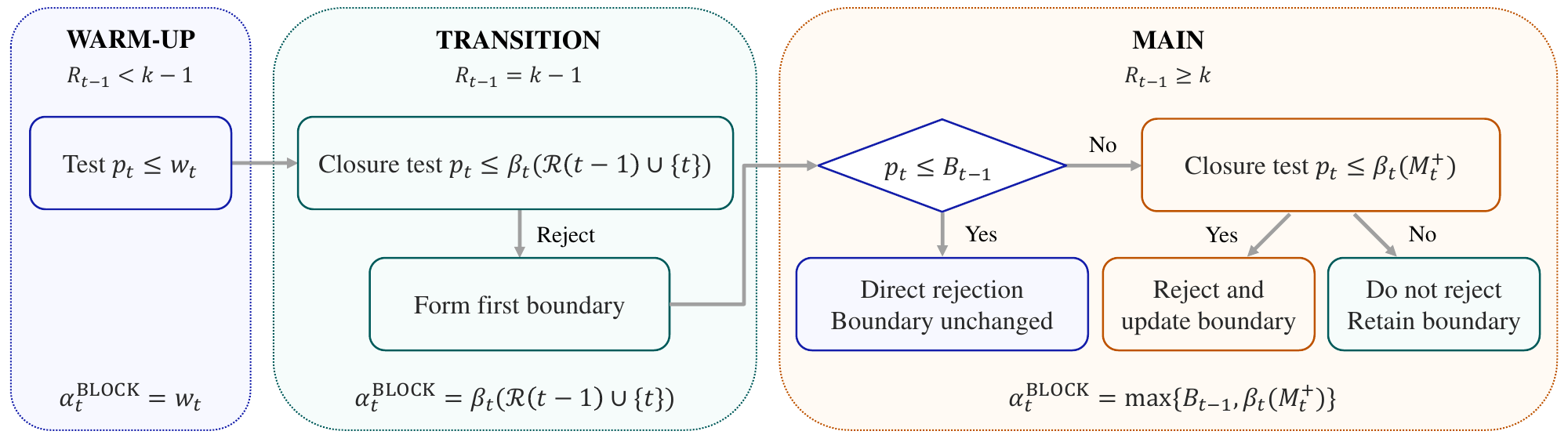}
    \caption{Flowchart of the BLOCK procedure.}
    \label{fig:block_flowchart}
\end{figure}

We next apply the preceding online closure principle to construct BLOCK. The procedure consists of three phases, corresponding to the initialization, formation, and subsequent evolution of the rejection boundary, as illustrated in Figure~\ref{fig:block_flowchart}. The need for the warm-up and transition phases arises from the fact that a $k$-local test requires at least $k$ indices, while the boundary itself cannot be defined until $k$ hypotheses have been rejected. Once the first boundary is established, the procedure exploits its structure to localize closure testing to candidates that change the boundary. 

\begin{enumerate}
\item \textit{Warm-up phase.}
The warm-up phase uses predictable testing levels $w_t\in[0,1]$ until $k-1$ rejections have accumulated. When $k=1$, warm-up is absent. 

\item \textit{Transition phase.} 
The transition phase applies the preceding online closure principle until the rejection count first reaches $k$, at which point the first boundary set is formed and certified. Specifically, while $R_{t-1}=k-1$, reject $\mathbb H_t$ if $ p_t\leq \beta_t(\mathcal R(t-1)\cup\{t\})$. Upon rejection, add $t$ to the rejection set and initialize the boundary as $\mathcal M^k(t)=\mathcal R(t)$ containing exactly $k$ hypotheses, and then enter the main phase. 

\item \textit{Main phase.} 
Once $R_{t-1}\geq k$, a boundary set $\mathcal M^k(t-1)$ has been established, and the decision follows two rejection branches. 
\begin{enumerate}
    \item If $p_t\leq B_{t-1}$, reject $\bbH_t$ and leave the current boundary unchanged. 
    \item Otherwise, reject $\bbH_t$ only if $p_t\leq\beta_t(M_t^+)$. The new discovery then replaces $i_{t-1}^{(k)}$, giving the new boundary $M_t^+$. 
\end{enumerate}
Note that the closure principle is restricted to the current candidate boundary $M_t^+$ that would result from admitting the new hypothesis. This boundary-localized use of closure is the defining feature of BLOCK. 
\end{enumerate}

Combining the three phases, the testing level of BLOCK can be written as
\begin{equation}
    \alpha_t^{\mathrm{BLOCK}}=\left\{
    \begin{array}{@{}l@{\quad}l@{\quad}l@{}}
        w_t, & R_{t-1}<k-1, & \qquad \text{(Warm-up phase)}\\
        \beta_t(\calR(t-1)\cup\{t\}), & R_{t-1}=k-1, & \qquad \text{(Transition phase)}\\
        \max\{B_{t-1},\beta_t(M_t^+)\}, & R_{t-1}\geq k. & \qquad \text{(Main phase)}
    \end{array}
    \right.
    \label{eq:block_exact}
\end{equation}
The resulting decision is $\delta_t=\mathbbm{1}\{p_t\leq\alpha_t^{\mathrm{BLOCK}}\}$. This exact procedure allows any predictable warm-up levels in $[0,1]$. For the allocation-based local tests \eqref{eq:alpha_allocation_test}, a convenient choice is $w_t=\alpha_t^{k,\mathbb N}$, which is compatible with the alpha allocation used in subsequent phases. Incompatible warm-up choices may delay or even preclude formation of the first boundary. 

\begin{theorem}[Boundary error control]
\label{thm:block}
Suppose that \eqref{eq:local_validity} and \eqref{eq:test_predictability} hold, together with the stated measurability and closed-threshold assumptions. Then BLOCK in \eqref{eq:block_exact} is an online procedure satisfying $\mathcal C_t\{\calM^k(t)\}=1$ whenever $R_t\geq k$. Moreover, it holds that 
\begin{equation}
    \pr\{\exists\,t\geq1:\calM^k(t)\subseteq\calH_0(t)\}\leq\alpha.
    \label{eq:block_uniform}
\end{equation}
In particular, $\kbFDR(t)\leq\alpha$ for every $t$.
\end{theorem}

Theorem~\ref{thm:block} bounds the probability that an entirely null boundary occurs at any time along the testing stream, thereby establishing online $k$-bFDR control for BLOCK. The key to this uniform guarantee is that a boundary error at time $t$ implies $\phi_{\calH_0(t)}^k=1$. By predictability, the events $\{\phi_{\calH_0(t)}^k=1\}$ are nested in $t$, each with probability at most $\alpha$. Therefore, boundary error control remains valid under data-dependent stopping. For any almost surely finite stopping time $T$ with respect to the observed history, $\pr\{\calM^k(T)\subseteq\calH_0(T)\}\leq\alpha$. These guarantees hold under arbitrary dependence whenever the local tests are valid under such dependence. All proofs are given in the Appendix.

\subsection{Computation and allocation-based implementations}
\label{sec:computation}

After the warm-up phase, exact BLOCK in \eqref{eq:block_exact} requires evaluating the boundary-admission level in \eqref{eq:beta} at each time. Direct enumeration involves $2^{t-k}$ intersection hypotheses for a candidate boundary $M$ of size $k$, which becomes computationally demanding as the stream grows. A simpler and more efficient implementation may use a smaller level, provided that it preserves the boundary certificate. Specifically, a transition level is sufficient if every allowed rejection certifies the first boundary. In the main phase, a predictable level $a_t$ is sufficient if, on the implementation's attainable histories,
\begin{equation}
    a_t>B_{t-1}\quad\Longrightarrow\quad a_t\leq\beta_t(M_t^+).
    \label{eq:sufficient_level}
\end{equation}
The reported testing level $\max\{B_{t-1},a_t\}$ then preserves the boundary certificate and the error guarantees of Theorem~\ref{thm:block}, including the online $k$-bFDR control. 

Throughout this section, we consider the $k$-local tests in \eqref{eq:alpha_allocation_test} with prespecified allocations $\{\alpha_j^{k,J}\in[0,1]:j\in J\}$ satisfying \eqref{eq:alpha_allocation_sum}. For initialization and computation, the allocations are also defined on nonempty sets with fewer than $k$ elements, while their local tests remain zero. To ensure that the family $\{\phi_J^k\}$ is predictable, we require that appending later indices leaves earlier allocations unchanged: 
\begin{equation}
    \alpha_j^{k,J}=\alpha_j^{k,J\cup L}
    \label{eq:allocation_prefix}
\end{equation}
for every $t\geq1$, nonempty $J\subseteq[t]$, $L\subseteq\{\ell\in\bbN:\ell>t\}$ and $j\in J$. We call this property prefix consistency. 

We first construct a sufficient implementation under deletion monotonicity, simplify it under rank structure and illustrate it with a common spending allocation. We then exploit the same rank structure to compute the exact boundary-admission level efficiently.

\noindent\textit{A sufficient allocation-based implementation.}
Suppose the allocations are deletion-monotone, that is,
\begin{equation}
    \alpha_i^{k,J}\geq\alpha_i^{k,I}
    \quad\text{for every nonempty }J\subseteq I\text{ and }i\in J.
    \label{eq:deletion_monotonicity}
\end{equation}
Deletion monotonicity preserves local hits when other indices are removed. Thus, whenever $\phi_I^k=1$, any $k$ local hits form a witness $W\subseteq I$ such that $\phi_J^k=1$ for every $W\subseteq J\subseteq I$. We refer to the existence of such a witness for every rejected intersection as $k$-consonance. For $k=1$, this reduces to the consonance condition used by \citet{fischer2024online}. 

We exploit this preservation of local hits to construct a sufficient implementation. Let $a_t$ denote a predictable base level, using $w_t$ during warm-up and a sufficient closure-based level thereafter. The construction below ensures $a_t\leq\beta_t(M_t^+)$ in the main phase. Define
\begin{equation*}
    \calD(t)=\{j\leq t:p_j\leq a_j\}=\{j\in\calR(t):p_j\leq a_j\},\qquad \calD(0)=\calR(0)=\varnothing.
\end{equation*}
Thus, $\calD(t)$ records rejections through the closure-based branch, together with the warm-up rejections. The key is to choose $a_t$ so that every $k$-element subset $M\subseteq\calD(t)$ satisfies $\mathcal C_t(M)=1$, and we therefore call the elements of $\calD(t)$ protected rejections. It then suffices to keep the reported boundary within $\calD(t)$ whenever it exists. The full reported set $\calR(t)$ may additionally contain rejections made only through the boundary-preserving branch. Such discoveries may not be local hits in the relevant intersection tests, so treating them as protected could invalidate subsequent closure-based certification. 

For initialization, choose predictable warm-up levels satisfying 
\begin{equation}
    0\leq w_t\leq\alpha_t^{k,\bbN}.
    \label{eq:warmup_match}
\end{equation}
A convenient default is $w_t=\alpha_t^{k,\bbN}$, which is compatible with the alpha allocation used in subsequent phases. This compatibility condition in \eqref{eq:warmup_match} ensures that warm-up rejections remain local hits in the intersections used to certify the first boundary. After warm-up, let $\calU(t)=([t-1]\setminus\calD(t-1))\cup\{t\}$
collect the current index and all previous indices outside $\calD(t-1)$. To add $t$ to $\calD(t)$, we need to certify every new $k$-element subset $S\cup\{t\}$, where $S\subseteq\calD(t-1)$ and $|S|=k-1$. Intersections containing at least $k$ previously protected indices are already rejected by the existing certificates and predictability. For a given $S$, every remaining intersection $J$ containing $S\cup\{t\}$ satisfies $S\cup\{t\}\subseteq J\subseteq\calU(t)\cup S$. By deletion monotonicity, the largest such intersection, $\calU(t)\cup S$, imposes the most stringent allocation to $t$. Requiring $p_t\leq\alpha_t^{k,\calU(t)\cup S}$ ensures that $t$ is a local hit in all these intersections. We therefore minimize the current allocation over all such support sets. Extending smaller supports to size $k-1$ also ensures that partial collections of protected local hits are preserved for subsequent certification. The base level is
\begin{equation}
    a_t=\begin{cases}
        w_t,&|\calD(t-1)|<k-1,\\
        \displaystyle \min_{\substack{S\subseteq\calD(t-1)\\|S|=k-1}}\alpha_t^{k,\calU(t)\cup S},&|\calD(t-1)|\geq k-1.
    \end{cases}
    \label{eq:minS_level}
\end{equation}
The reported testing level is
\begin{equation}
    \alpha_t^{\operatorname{suff}}=
    \begin{cases}
        a_t,&R_{t-1}<k,\\
        \max\{B_{t-1},a_t\},&R_{t-1}\geq k.
    \end{cases}
    \label{eq:base_reported}
\end{equation}
The rejection set $\calR(t)$ is updated using $\alpha_t^{\operatorname{suff}}$, whereas membership in $\calD(t)$ is determined by $p_t\leq a_t$. The two sets coincide through the formation of the first boundary. At transition, the unique support is $\calD(t-1)$, giving $a_t=\alpha_t^{k,[t]}$. In the main phase, a rejection satisfying only $p_t\leq B_{t-1}$ remains in $\calU(t+1)$ unless it also passes $a_t$. 

\begin{proposition}[A sufficient allocation implementation]
\label{prop:minS}
Under \eqref{eq:allocation_prefix}, \eqref{eq:deletion_monotonicity} and \eqref{eq:warmup_match}, the procedure \eqref{eq:minS_level}--\eqref{eq:base_reported} satisfies
\begin{equation}
    |J\cap\calD(t)|\geq k\quad\Longrightarrow\quad\phi_J^k=1
    \qquad(J\subseteq[t]).
    \label{eq:base_certificate}
\end{equation}
Whenever $R_t\geq k$, the reported boundary satisfies $\calM^k(t)\subseteq\calD(t)$ and $\mathcal C_t\{\calM^k(t)\}=1$. Consequently, the uniform error bound \eqref{eq:block_uniform} holds, and $\kbFDR(t)\leq\alpha$ for every $t$. Moreover, $a_t\leq\beta_t(M_t^+)$ on every attainable main-phase history of this implementation. 
\end{proposition}

The proof of Proposition~\ref{prop:minS} establishes a stronger property. In any intersection $J$, the first $k$ protected indices in order of arrival, or all protected indices if there are fewer than $k$, are local hits. This ensures that the base-level construction preserves earlier protected hits as the testing process evolves. For example, the online graphical allocation \citep{tian2021online,fischer2024online} satisfies prefix consistency and deletion monotonicity and therefore admits the sufficient implementation in Proposition~\ref{prop:minS}. We evaluate this allocation in Appendix~\ref{appendix:graphical_allocation}. 

When $k=1$, the sufficient implementation and exact BLOCK coincide pathwise under the same allocations. 

\begin{corollary}[Exactness when $k=1$]
\label{cor:k1_exact}
Let $k=1$. Under the conditions of Proposition~\ref{prop:minS}, $a_t=\alpha_t^{1,\calU(t)}=\beta_t(\{t\})$ for every $t\geq1$. Consequently, the sufficient implementation and exact BLOCK yield the same testing levels, rejection decisions, and boundary sets pathwise under identical allocations. 
\end{corollary}

The equality can fail when $k>1$, as illustrated by the example in Appendix~\ref{appendix:suff_not_exact}. In particular, the minimum in \eqref{eq:minS_level} may involve intersections that already contain $k$ historical hits, since an index outside $\calD(t-1)$ can still be a local hit in some intersections. Hence, such intersections impose no constraint on the exact admission level. In addition, direct evaluation of \eqref{eq:minS_level} after warm-up requires $\binom{|\calD(t-1)|}{k-1}$ allocation calculations, motivating the structural simplifications below. 

\noindent\textit{Rank-based simplifications.}
Suppose further that the allocations depend on an index set only through temporal rank:
\begin{equation}
    \alpha_i^{k,J}=h_i\{\rank(i;J)\},\qquad \rank(i;J)=|J\cap[i]|.
    \label{eq:rank_allocation}
\end{equation}
The functions $h_i$ are specified in advance and take values in $[0,1]$. Under \eqref{eq:rank_allocation}, prefix consistency holds automatically, and deletion monotonicity requires each $h_i(r)$ to be nonincreasing in its feasible rank $r$. No monotonicity across times $i$ is required. 

\begin{corollary}[Single-support implementation]
\label{cor:rank_single}
Under the conditions of Proposition~\ref{prop:minS} and \eqref{eq:rank_allocation}, the base level after warm-up is
\begin{equation}
    a_t=h_t\{t-|\calD(t-1)|+k-1\}.
    \label{eq:single_rank_level}
\end{equation}
In the main phase, it equals $\alpha_t^{k,\calU(t)\cup M_t^+}$, without support-set enumeration.
\end{corollary}

Indeed, every eligible support set $S$ in \eqref{eq:minS_level} has $k-1$ elements and is disjoint from $\calU(t)$, so the temporal rank of $t$ in all candidate unions is $t-|\calD(t-1)|+k-1$, regardless of the choice of $S$. In the main phase, $M_t^+\setminus\{t\}$ is one such support, giving the stated single-support identity. 

A concrete instance of the rank allocation in \eqref{eq:rank_allocation} is obtained from a common spending sequence. Let $\{\gamma_t\}_{t\geq1}$ be a prespecified nonnegative, nonincreasing sequence with $\sum_{t\geq1}\gamma_t\leq1$, and set
\begin{equation}
    c_t=(k\alpha\gamma_t)\wedge1,
    \qquad
    \alpha_i^{k,J}=c_{\rank(i;J)}.
    \label{eq:spending_allocation}
\end{equation}
These allocations satisfy the testing level budget, prefix consistency, and deletion monotonicity conditions, extending the closed alpha-spending construction of \citet{fischer2024online}. For predictable warm-up levels $0\leq w_t\leq c_t$, the base level in \eqref{eq:minS_level} becomes
\begin{equation}
    a_t^{\mathrm{sp}}=
    \begin{cases}
        w_t,&|\calD(t-1)|<k-1,\\
        c_{t-|\calD(t-1)|+k-1},&|\calD(t-1)|\geq k-1.
    \end{cases}
    \label{eq:protected_spending}
\end{equation}
Together with the reporting rule \eqref{eq:base_reported} and the protected-set update, this gives online $k$-bFDR control by Corollary~\ref{cor:rank_single}.

\noindent\textit{Exact computation under rank structure.}
The rank structure in \eqref{eq:rank_allocation} also permits exact computation of \eqref{eq:beta}, independently of the protected-set construction. Write $Q(J)=\sum_{j\in J}\ind\{p_j\leq \alpha_j^{k,J}\}$ and hence $\phi_J^k=\ind\{Q(J)\geq k\}$. Set $Q(\varnothing)=0$ by convention. To see which intersections determine the admission level, consider a candidate boundary $M^-\cup\{t\}$, where $M^-\subseteq[t-1]$ and $|M^-|=k-1$. Every relevant intersection takes the form $I\cup\{t\}$ with $M^-\subseteq I\subseteq[t-1]$. By prefix consistency, 
\begin{equation*}
    Q(I\cup\{t\})=Q(I)+\ind\{p_t\leq h_t(|I|+1)\}. 
\end{equation*}
If any such $I$ contains fewer than $k-1$ local hits, the current observation cannot bring the hit count to $k$, precluding admission. Otherwise, only intersections with exactly $k-1$ historical hits constrain the admission level. Since $h_t$ is nonincreasing in rank, the admission level is determined by the maximum cardinality of such intersections. This observation motivates a dynamic programming formulation. Let $\mathcal T_s=\calR(s)$ before the first boundary and $\mathcal T_s=\calM^k(s)$ thereafter. For $S\subseteq\mathcal T_s$ and $\ell=0,\ldots,k-1$, define
\begin{equation}
    L_s(\ell,S)=\max\{|I|:S\subseteq I\subseteq[s],\ Q(I)\leq\ell\},
    \label{eq:rank_state}
\end{equation}
with $\max\varnothing=-\infty$. Thus, $L_s(\ell,S)$ is the maximum cardinality of a historical intersection containing $S$ and having at most $\ell$ local hits, whenever such an intersection exists. 

\begin{theorem}[Exact rank computation]
\label{thm:rank_dp}
Under \eqref{eq:rank_allocation}, suppose $h_i(r+1)\leq h_i(r)$ for every feasible rank. Let $M^-\subseteq\mathcal T_{t-1}$ have size $k-1$ and put $r_\ell=L_{t-1}(\ell,M^-)$. Then
\begin{equation}
    \beta_t(M^-\cup\{t\})=
    \begin{cases}
        -\infty,&k>1\text{ and }r_{k-2}>-\infty,\\
        h_t(r_{k-1}+1),&\text{otherwise}.
    \end{cases}
    \label{eq:rank_beta}
\end{equation}
The table \eqref{eq:rank_state} can be maintained exactly in one pass with $O(k2^k)$ operations per observation and $O(k2^k)$ state entries, assuming constant-time evaluation of $h_t(r)$. 
\end{theorem}

To evaluate \eqref{eq:rank_beta}, take $M^-=\calR(t-1)$ at transition and $M^-=\calM^k(t-1)\setminus\{i_{t-1}^{(k)}\}$ in the main phase. Every observation updates the table, including warm-up observations and nonrejections. Since $\mathcal T_t\subseteq\mathcal T_{t-1}\cup\{t\}$, the required states can be updated without revisiting the past. The computational cost per observation and the number of stored states thus depend on $k$ alone, irrespective of the length of the testing stream. The recursion and its proof are given in Appendix~\ref{appendix:rank_proof}. For more general allocations satisfying \eqref{eq:allocation_prefix} and \eqref{eq:deletion_monotonicity}, Appendix~\ref{appendix:frontier} gives an exact representative-state recursion.

\subsection{Power analysis}
\label{sec:power_analysis}

The preceding error guarantees allow arbitrary dependence among the p-values. To study the power of BLOCK, we now consider an independent mixture model commonly used in online testing \citep{javanmard2018online}.  Suppose that $\{(\theta_t,p_t)\}_{t\geq1}$ are independent and identically distributed, with $\pr(\theta_t=1)=\pi_1$ and $\pr(\theta_t=0)=\pi_0=1-\pi_1$, where $\pi_0,\pi_1\in(0,1)$. Conditional on $\theta_t=0$, $p_t$ is uniform on $[0,1]$; conditional on $\theta_t=1$, it has continuous distribution function $F$ with $F(0)=0$. The marginal distribution function of $p_t$ is therefore $G(x)=\pi_0x+\pi_1F(x)$. Let
\begin{equation*}
    \TP_n=\sum_{t=1}^n\theta_t\delta_t,
    \qquad
    \Power(n)=E\left[\frac{\TP_n}{\left(\sum_{t=1}^n\theta_t\right)\vee1}\right]
    \label{eq:power_definition}
\end{equation*}
denote the number of true discoveries and the power by time $n$, respectively.

We first characterize the asymptotic power of BLOCK, covering both exact and sufficient implementations. Let $\tau_k=\inf\{t\geq1:R_t=k\}$ denote the time at which the first boundary is formed, with $\inf\varnothing=\infty$. 

\begin{theorem}[Asymptotic power]
\label{thm:power}
Fix $k$ and consider either the exact or a sufficient implementation of BLOCK as described in Sections~\ref{sec:boundary_closure}--\ref{sec:computation}, with main-phase testing level as $\max\{B_{t-1},a_t\}$, where $a_t=\beta_t(M_t^+)$ for exact BLOCK in \eqref{eq:block_exact}. Under the independent mixture model, on $\{\tau_k<\infty\}$, $B_t$ is nondecreasing and converges almost surely to a limit $B_\infty\in(0,1]$; set $B_\infty=0$ otherwise. Then 
\begin{equation}
    \lim_{n\to\infty}\Power(n)=E\{F(B_\infty)\}.
    \label{eq:power_limit}
\end{equation}
Moreover,
\begin{equation*}
    \frac{1}{n}\bigl(R_n,\TP_n,V_n\bigr)
    \longrightarrow
    \bigl(G(B_\infty),\pi_1F(B_\infty),\pi_0B_\infty\bigr)
    \quad\text{almost surely},
\end{equation*}
where $V_n=|\calR(n)\cap\calH_0(n)|$. Furthermore, on $\{\tau_k<\infty\}$,
$\FDP(n)=V_n/(R_n\vee1)\to\pi_0B_\infty/G(B_\infty)$ almost surely. 
\end{theorem}

Theorem~\ref{thm:power} follows from two properties of the rejection boundary. Once a boundary floor $B_m$ is attained, every subsequent p-value below $B_m$ is rejected. Conversely, at most $k-1$ rejected p-values can exceed $B_\infty$. Applying a uniform strong law to these bounds, followed by bounded convergence, yields \eqref{eq:power_limit}. Thus, the long-run detection power is determined by both the formation of the first boundary and the level to which it subsequently rises.

For the rank-based allocations in \eqref{eq:rank_allocation}, we further derive threshold bounds, finite-time stabilization and a computable power bound. 

\begin{proposition}[Threshold bounds and stabilization]
\label{prop:stabilization}
Consider the prespecified allocations in \eqref{eq:rank_allocation} satisfying the budget condition \eqref{eq:alpha_allocation_sum} and deletion monotonicity \eqref{eq:deletion_monotonicity}. Set $w_t=h_t(t)$ and write $\overline h=\sup_{i\geq1}h_i(1)$. For both exact BLOCK in \eqref{eq:block_exact} and the protected-set implementation in \eqref{eq:base_reported} with base levels \eqref{eq:single_rank_level} after warm-up, $h_t(t)\leq\alpha_t\leq\overline h$ for every $t$. Under the independent mixture model, on $\{\tau_k<\infty\}$, there is an almost surely finite $T$ such that
\begin{equation*}
    B_t=B_\infty,\qquad
    \alpha_t=B_\infty,\qquad
    \delta_t=\ind\{p_t\leq B_\infty\}
    \qquad(t\geq T).
\end{equation*}
\end{proposition}

The budget constraint over all intersections and deletion monotonicity imply that $\sup_{i\geq r}h_i(r)\to0$ as $r\to\infty$. For the protected-set implementation, this uniform decay forces the base level below the positive boundary floor once its effective rank is sufficiently large. For exact BLOCK, the proof constructs intersections with at most $k-1$ local hits to rule out infinitely many boundary replacements and then bound the admission level below the stabilized boundary. A sufficient condition for the formation of the first boundary almost surely is given in Appendix~\ref{appendix:first_boundary_rank}. 

Theorem~\ref{thm:power} expresses limiting power as $E\{F(B_\infty)\}$, but the distribution of $B_\infty$ is generally difficult to characterize. The deterministic threshold floor on $\alpha_t$ in Proposition~\ref{prop:stabilization} yields a lower bound that does not require this distribution. For $m\geq k$, let $\underline h_m=\min_{1\leq t\leq m}h_t(t)$, and define $Z_{m,x}=\sum_{t=1}^{m}\ind\{x\leq p_t\leq\underline h_m\}$ for $0<x<\underline h_m$. 
\begin{proposition}[A computable power lower bound]
\label{prop:power_bound}
Under the conditions of Proposition~\ref{prop:stabilization} and the independent mixture model, for $m\geq k$ and $0<x<\underline h_m$,
\begin{equation*}
    Z_{m,x}
    \sim\operatorname{Binomial}\{m,G(\underline h_m)-G(x)\}.
\end{equation*}
For either implementation,
\begin{equation}
        \pr(B_\infty\geq x)
        \geq\pr(Z_{m,x}\geq k),\qquad
        \lim_{n\to\infty}\Power(n)
        \geq
        \sup_{m\geq k}\sup_{0<x<\underline h_m}
            F(x)\pr(Z_{m,x}\geq k),
    \label{eq:power_lower_bound}
\end{equation}
where the inner supremum is taken to be zero when $\underline h_m=0$.
\end{proposition}

Since $\alpha_t\geq h_t(t)\geq\underline h_m$ for $t\leq m$, every p-value in $[x,\underline h_m]$ among the first $m$ observations is rejected. Thus, $\{Z_{m,x}\geq k\}$ implies $B_m\geq x$ and hence $B_\infty\geq x$ by boundary monotonicity. The bound therefore balances the power associated with a higher boundary level against the probability of reaching that level by time $m$. This lower bound on limiting power can be evaluated from the mixture distribution and the prespecified allocation functions. For the common spending allocation in \eqref{eq:spending_allocation}, $h_t(r)=c_r$, giving $\overline h=c_1$ and $\underline h_m=c_m$.

For $k=1$, the distribution of $B_\infty$ can be obtained explicitly under uniform spending over the first $m_0$ ranks, $\gamma_t^{[m_0]}=\ind\{t\leq m_0\}/m_0$. By \eqref{eq:protected_spending}, the base level remains $\alpha/m_0$ until $m_0$ p-values have exceeded it, after which it becomes zero. Subsequent rejections preserve the boundary, so $B_\infty$ is the largest p-value rejected before the base level becomes zero. For any $x\in[0,\alpha/m_0]$, after discarding p-values at most $x$, the event $\{B_\infty\leq x\}$ occurs precisely when the first $m_0$ remaining p-values all exceed $\alpha/m_0$. 

\begin{proposition}[Exact power under uniform-prefix spending]
\label{prop:uniform_power}
Under the independent mixture model, let $k=1$ and use the common spending allocation in \eqref{eq:spending_allocation} with $\gamma_t=\gamma_t^{[m_0]}$ for a fixed integer $m_0\geq1$. For both exact BLOCK and the protected-set implementation with letting $c=\alpha/m_0$, 
\begin{equation}
    \pr(B_\infty\leq x)
    =\left\{\frac{1-G(c)}{1-G(x)}\right\}^{m_0},
    \qquad 0\leq x\leq c.
    \label{eq:uniform_boundary_law}
\end{equation}
Consequently,
\begin{equation}
    \lim_{n\to\infty}\Power(n)
    =\int_0^c
       \left[
           1-\left\{\frac{1-G(c)}{1-G(x)}\right\}^{m_0}
       \right]\,\mathrm dF(x).
    \label{eq:uniform_power}
\end{equation}
\end{proposition}

Proposition~\ref{prop:uniform_power} illustrates the trade-off in choosing the spending prefix. A shorter prefix raises the base level and can produce a larger boundary, but permits fewer base failures before that level becomes zero. Since $B_\infty\leq\alpha/m_0$, the limiting power is at most $F(\alpha/m_0)$ and tends to zero as $m_0\to\infty$.

\section{Long-term and feedback extensions}\label{sec:extensions}

\subsection{Memory-decay boundary}
\label{sec:memory_decay_boundary}

As shown in Proposition~\ref{prop:stabilization}, the rejection boundary of BLOCK can remain fixed even as new discoveries accumulate. However, in a long-running testing stream, the reliability of recent discoveries may be of greater interest. Decaying-memory FDR criteria account for temporal relevance by discounting the false- and total-discovery counts \citep{ramdas2017online,rebjock2021online,zhang2025egai}. Here, we instead incorporate temporal relevance directly into the selection of the boundary, allowing recent discoveries to displace earlier ones.

Fix a decay parameter $\eta\in(0,1]$ and assign each rejected hypothesis $j\in\calR(t)$ a memory-decay weakness score
\begin{equation}
    q_{j,t}=\eta^{t-j}p_j.
    \label{eq:discount_score}
\end{equation}
The score increases with the p-value and, for a given p-value, with recency when $\eta<1$. The choice $\eta=1$ recovers the original p-value ordering. 

Let $i_t^{\eta,(r)}$ denote the index of the $r$th largest score $q_{j,t}$ among the reported rejections, with ties resolved as before. For $R_t\geq k$, define the memory-decay boundary by $\calM^{\eta,k}(t)=
    \{i_t^{\eta,(1)},\ldots,i_t^{\eta,(k)}\}.$ The corresponding memory-decay $k$-bFDR is
\begin{equation}
    \decaykbFDR(t)
    =\pr\{\calM^{\eta,k}(t)\subseteq\calH_0(t)\},
    \label{eq:discount_error}
\end{equation}
with the boundary-error event taken to be empty when $R_t<k$. Unlike the ordinary $k$-bFDR, \eqref{eq:discount_error} evaluates the reliability of the boundary after accounting for temporal relevance. The resulting boundary is therefore determined jointly by statistical weakness and recency. 

\begin{remark}
One possible alternative is to retain the ordinary boundary $\calM^k(t)$ and multiply its error indicator by a decay factor in $[0,1]$. The resulting criterion is bounded by $\kbFDR(t)$ and may become small merely because the boundary discoveries are old, even when every boundary discovery is false. Our construction instead applies decay before boundary selection, allowing more recent discoveries to displace older boundary members instead of merely downweighting the same error event. 
\end{remark}

The memory-decay boundary preserves the one-element update structure of ordinary BLOCK. Indeed, for every previous discovery $j<t$, $q_{j,t}=\eta q_{j,t-1}$. Since all previous scores undergo the same rescaling between times $t-1$ and $t$, their relative ordering is preserved. Consequently, the boundary set is either unchanged or differs from its previous value by the replacement of a single member with the newly rejected hypothesis. When $R_t\geq k$, define
\begin{equation*}
    B_t^\eta=q_{i_t^{\eta,(k)},t}=\min_{j\in\calM^{\eta,k}(t)}\eta^{t-j}p_j.
\end{equation*}
In the main phase, the previous boundary has minimum score $\eta B_{t-1}^\eta$ at time $t$, and the candidate updated boundary is 
\begin{equation*}
    M_t^{\eta,+}
    =\bigl(\calM^{\eta,k}(t-1)\setminus\{i_{t-1}^{\eta,(k)}\}\bigr)
    \cup\{t\}.
\end{equation*}
Since $q_{t,t}=p_t$, the exact main-phase level of the memory-decay version of BLOCK is 
\begin{equation}
    \alpha_t^\eta=\max\{\eta B_{t-1}^\eta,\beta_t(M_t^{\eta,+})\}.
    \label{eq:discount_level}
\end{equation}
Warm-up and exact transition are unchanged. The scores are used only for ordering; all local tests continue to use the original p-values. When $\eta<1$, the comparison level decays geometrically while the boundary membership remains fixed, allowing newly rejected hypotheses to enter at lower raw p-values. For $\eta=1$, the procedure reduces to ordinary BLOCK.

\begin{proposition}[Memory-decay boundary control]
\label{prop:discount}
Fix $\eta\in(0,1]$. Under the conditions of Theorem~\ref{thm:block}, retain the warm-up and transition phases in \eqref{eq:block_exact} and use the main-phase level in \eqref{eq:discount_level}. The resulting procedure satisfies
\[
    \decaykbFDR(t)\leq\alpha
    \qquad\text{for every }t\geq1.
\]
Under the additional conditions of Theorem~\ref{thm:rank_dp}, its exact admission levels can be computed using the same recursion, retaining $\calM^{\eta,k}(t)$ after boundary formation, with $O(k2^k)$ operations per observation and $O(k2^k)$ state entries. 
\end{proposition}

The protected-set construction also extends to memory-decay boundaries, yielding a sufficient implementation without exact boundary-admission calculations.

\begin{corollary}[A sufficient memory-decay implementation]
\label{cor:discount_sufficient}
Fix $\eta\in(0,1]$. Under the conditions of Proposition~\ref{prop:minS}, compute the base levels $a_t$ by \eqref{eq:minS_level}, and update the protected set as $\calD(t)=\{j\leq t:p_j\leq a_j\}$. Starting from $\calD(0)=\calR(0)=\varnothing$, use the reported testing level
\begin{equation}
    \alpha_t^{\eta,\operatorname{suff}}
    =
    \begin{cases}
        a_t,&R_{t-1}<k,\\
        \max\{\eta B_{t-1}^\eta,a_t\},&R_{t-1}\geq k.
    \end{cases}
    \label{eq:discount_sufficient}
\end{equation}
Whenever $R_t\geq k$, the resulting boundary satisfies $\calM^{\eta,k}(t)\subseteq\calD(t)$ and $\mathcal C_t\{\calM^{\eta,k}(t)\}=1$. Consequently, $\decaykbFDR(t)\leq\alpha$ for every $t$. Under the rank-based allocation \eqref{eq:rank_allocation}, the base level $a_t$ is still given by \eqref{eq:single_rank_level} after warm-up and admits the single-support representation $a_t=\alpha_t^{k,\calU(t)\cup M_t^{\eta,+}}$ in the main phase. In particular, \eqref{eq:protected_spending} remains valid under the common spending allocation \eqref{eq:spending_allocation}. 
\end{corollary}

\subsection{Feedback-enhanced boundary control}
\label{sec:feedback}

In many sequential testing problems, the true states of previously tested hypotheses may become available after the testing decisions have been made \citep{lu2026feedback}. For example, in fraudulent transaction detection, a subsequent investigation may confirm whether a flagged transaction was indeed fraudulent. Such information can be used to improve subsequent testing decisions.
We next incorporate this feedback into the boundary certification of BLOCK. Let $\calA(t)\subseteq[t-1]$ contain the alternatives verified before testing $\bbH_t$. Assume that $\calA(t)\subseteq\calA(t+1)$ and $\calA(t)\cap\calH_0(t)=\varnothing$ almost surely. For feedback arriving with a fixed delay $\Delta\in\mathbb N_0$, $\calA(t)=\{j<t-\Delta:\theta_j=1\}$, where $\Delta=0$ corresponds to revelation before the next test. Feedback may also be partial or arrive in batches. In this feedback-available setting, all testing levels are chosen using the pre-test information $\calF_{t-1}^{F}=\calF_{t-1}\vee\sigma\{\text{feedback received before testing }\bbH_t\}$. 

An intersection hypothesis containing a verified alternative is known to be a false null and imposes no further constraint on boundary certification. Retaining the original family of local tests $\{\phi_J^k\}$, we define the feedback certificate for a $k$-element set $M\subseteq[t]$ by
\begin{equation}
    \mathcal C_t^F(M)
    =\min_{\substack{M\subseteq J\subseteq[t]\\J\cap\calA(t)=\varnothing}}
        \phi_J^k,
    \qquad \min\varnothing=1.
    \label{eq:feedback_certificate}
\end{equation}
Thus, feedback removes intersections containing verified alternatives from the certification constraints, without changing the local tests for the remaining intersections. 

For a candidate boundary $M$ containing $t$, with $M\setminus\{t\}$ determined before observing $p_t$, let $\mathcal C_t^{F,(u)}(M)$ denote the feedback certificate obtained by replacing $p_t$ with $u$, holding the past and $\calA(t)$ fixed. Define the feedback-enhanced admission level by
\begin{equation*}
    \beta_t^F(M)
    =\sup\{u\in[0,1]:\mathcal C_t^{F,(u)}(M)=1\},
    \label{eq:feedback_beta}
\end{equation*}
with $\sup\varnothing=-\infty$. Under the measurability and closed-threshold assumptions of Section~\ref{sec:boundary_closure}, a nonempty feasible set is $[0,\beta_t^F(M)]$, and $\beta_t^F(M)$ is $\calF_{t-1}^F$-measurable. If $M\cap\calA(t)\ne\varnothing$, then $\beta_t^F(M)=1$, since the candidate boundary already contains a verified true discovery. The feedback-enhanced BLOCK procedure retains the three-phase structure of \eqref{eq:block_exact} and uses
\begin{equation}
    \alpha_t^F=
    \begin{cases}
        w_t,&R_{t-1}<k-1,\\
        \beta_t^F\{\calR(t-1)\cup\{t\}\},&R_{t-1}=k-1,\\
        \max\{B_{t-1},\beta_t^F(M_t^+)\},&R_{t-1}\geq k,
    \end{cases}
    \label{eq:feedback_level}
\end{equation}
where the warm-up levels $w_t\in[0,1]$ are $\calF_{t-1}^F$-measurable. These levels may be taken from a feedback-aware online $k$-FWER procedure. For the common spending allocation in \eqref{eq:spending_allocation}, a convenient choice is $w_t=c_{1+|[t-1]\setminus\calA(t)|}=c_{t-|\calA(t)|}$. This choice excludes verified alternatives when indexing the spending sequence, since they cannot contribute false rejections. The boundary comparison and update are unchanged. Feedback neither revises past decisions nor restricts the boundary to hypotheses with unresolved states: $\calM^k(t)$ is still formed from all reported discoveries. 

\begin{proposition}[Boundary control with correct feedback]
\label{prop:feedback}
Under the conditions of Theorem~\ref{thm:block} and the feedback assumptions above, the procedure \eqref{eq:feedback_level} is online with respect to the feedback-augmented information and satisfies $\mathcal C_t^F\{\calM^k(t)\}=1$ whenever $R_t\geq k$. Consequently, $\kbFDR(t)\leq\alpha$ for every $t$. Moreover, for a fixed pre-test history and candidate boundary $M$, $\beta_t^F(M)\geq\beta_t(M)$ for the same local test family.
\end{proposition}

New feedback only removes intersection constraints, while predictability preserves the rejection of retained intersections when the current index is appended. Moreover, $\calH_0(t)$ is never excluded by correct feedback, so an entirely null certified boundary implies $\phi_{\calH_0(t)}^k=1$.

For allocation-based local tests satisfying \eqref{eq:allocation_prefix}, exact admission uses the historical-hit characterization from Section~\ref{sec:computation}, restricted to intersections avoiding $\calA(t)$. Under the conditions of Theorem~\ref{thm:rank_dp}, the corresponding intersection-size states can be recomputed on the retained history. Newly verified alternatives exclude historical intersections that may have determined the stored states used to compute the admission levels. Hence, the original $O(k2^k)$ incremental update bound does not carry over directly. 

A sufficient implementation is available under prefix consistency in \eqref{eq:allocation_prefix}, deletion monotonicity in \eqref{eq:deletion_monotonicity} and feedback-compatible initialization. It excludes verified alternatives from the uncertified set and restores supports from $\calD(t-1)\setminus\calA(t)$. Denote $n_t=|[t-1]\setminus\calA(t)|$, $d_t=|\calD(t-1)\setminus\calA(t)|$. The required support size is $\min\{k-1,d_t\}$. Thus, if newly available feedback reduces the number of eligible protected indices below $k-1$, all remaining protected indices are used without restarting the warm-up phase. Under rank-based allocations, support-set enumeration is again unnecessary. For the common spending allocation in \eqref{eq:spending_allocation}, the base level after warm-up simplifies to $a_t^{F,\mathrm{sp}}=c_{1+n_t-d_t+\min\{k-1,d_t\}}$, with chosen $\calF_{t-1}^F$-measurable warm-up levels $0\leq w_t\leq c_{n_t+1}$. This implementation maintains the feedback certificate and hence controls online $k$-bFDR. Details are provided in Appendix~\ref{appendix:feedback_protected}.

Feedback and memory decay modify different components of BLOCK: feedback reduces the intersection constraints used for certification, whereas memory decay changes the ordering used to form the boundary. Combining these modifications yields a feedback-enhanced procedure for memory-decay boundary control. 

\begin{proposition}[Memory-decay boundary control with correct feedback]
\label{prop:discount_feedback}
Fix $\eta\in(0,1]$. Under the conditions of Proposition~\ref{prop:feedback}, replace the main-phase level in \eqref{eq:feedback_level} by $\max\{\eta B_{t-1}^\eta,\beta_t^F(M_t^{\eta,+})\}$, and update the boundary as Section~\ref{sec:memory_decay_boundary}. The resulting procedure satisfies
$\mathcal C_t^F\{\calM^{\eta,k}(t)\}=1$
whenever $R_t\geq k$ and controls
$\decaykbFDR(t)$ at level $\alpha$ for every $t$.
\end{proposition}

The protected-set implementation also extends to the combined setting by replacing the main-phase comparison term $B_{t-1}$ with $\eta B_{t-1}^\eta$. Implementation details and further discussions of BLOCK in the feedback-available setting are provided in Appendix~\ref{appendix:feedback_proof}.

\begin{remark}
    For each procedure in this section, an entirely null boundary at time $t$ implies $\phi_{\calH_0(t)}^k=1$. By predictability, these local rejection events are increasing in $t$. Therefore, the argument of Theorem~\ref{thm:block} yields the same uniform error guarantee, that is the probability of a boundary error occurring at any time along the stream is bounded by $\alpha$. The corresponding error guarantee remains valid at any almost surely finite stopping time. 
\end{remark}

\section{Numerical experiments}
\label{sec:numerical}

In this section, we first investigate the finite-sample performance of BLOCK, with particular attention to the formation of the rejection boundary and the choice of the spending sequence and boundary order. We then compare BLOCK with existing online multiple testing procedures. 

Throughout this section, we consider a Gaussian online testing model with $T=1000$ hypotheses. We independently generate $\theta_t\sim{\rm Bernoulli}(\pi_1)$, where $\theta_t=0$ indicates a true null and $\theta_t=1$ a non-null. Conditional on $(\theta_1,\ldots,\theta_T)$, we generate $X=(X_1,\ldots,X_T)^\top\sim N(\mu,\Sigma)$, where $\mu_t=\mu_c\theta_t$ and 
\[
    \Sigma_{ij}=\rho^{|i-j|}\ind\{|i-j|\leq L\}.
\]
Here, $\pi_1\in (0,1)$ and $\mu_c>0$ determine the signal proportion and strength, respectively, and $\rho\in [0,1)$ is the correlation parameter and and $L$ is the dependence range. At time $t$, we test $\bbH_t:\mu_t=0$ against $\mu_t>0$ using the one-sided Gaussian p-value $p_t=1-\Phi(X_t)$. Thus, the null p-values are marginally uniform but may be dependent.

Unless otherwise specified, we set $\mu_c=3$, $\rho=0.5$, $L=20$ and $\alpha=0.1$. We evaluate the empirical $k$-bFDR, the true discovery rate (TDR), defined as $1-\FDR$, and power as defined in Section~\ref{sec:power_analysis}, based on 1000 independent repetitions.

\subsection{Performance of BLOCK}
\label{sec:simu}

We set $\pi_1=0.3$ and consider the common spending allocation in \eqref{eq:spending_allocation}. 

\noindent{\it Formation of the rejection threshold.}
We first examine how the rejection threshold evolves along a single testing stream for $k=1$ and $5$. We compare the sufficient implementation in \eqref{eq:base_reported} with the base level computed by \eqref{eq:single_rank_level}, and the exact implementation with $\beta_t$ computed by \eqref{eq:rank_beta}. Both implementations use the polynomial spending sequence $\gamma_m^{(2)}=m^{-2}/Z(2,1)$, where $Z(q,1)=\sum_{m\geq1}m^{-q}$.

\begin{figure}[!htb]
\centering
\includegraphics[width=\textwidth]{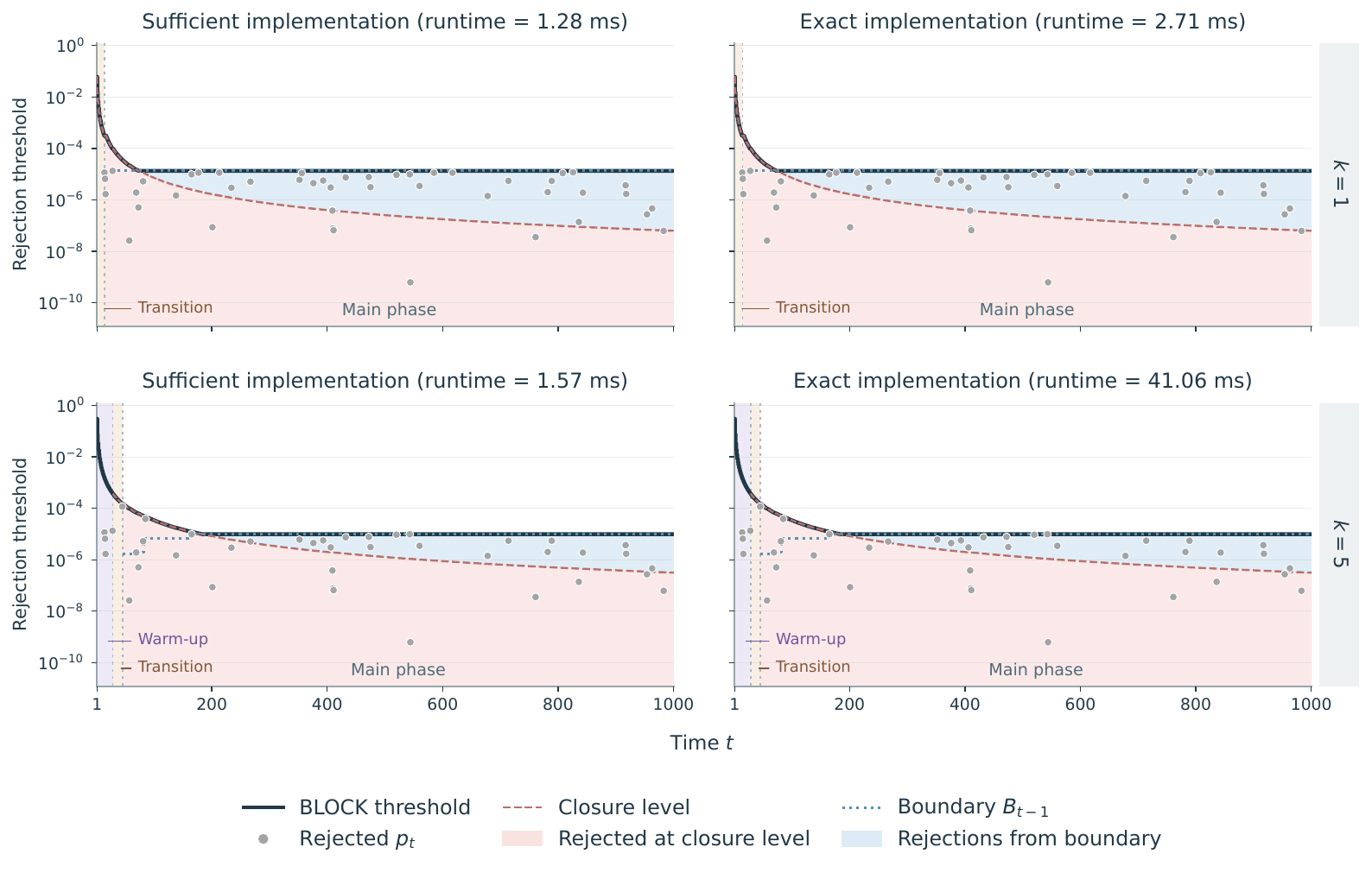}
\caption{Evolution of the BLOCK rejection threshold under the sufficient (left) and exact (right) implementations for $k=1$ (top) and $k=5$ (bottom). Dots indicate rejected p-values. In the main phase, the red region corresponds to rejections at the closure level and the blue region to additional rejections below $B_{t-1}$.}
\label{fig:threshold_formation}
\end{figure}

Figure~\ref{fig:threshold_formation} shows that the closure level decreases rapidly over time. Once the first $k$ rejections establish the boundary, the boundary p-value $B_{t-1}$ can rise as new discoveries enter the boundary set. For both values of $k$, the closure level eventually falls below $B_{t-1}$, after which the rejection threshold remains constant for the rest of the stream. Consequently, BLOCK continues to make discoveries even when the closure level becomes negligible. This behavior aligns with the finite-time stabilization result in Proposition~\ref{prop:stabilization} under the independent mixture model. 

For $k=1$, the sufficient and exact implementations yield identical rejection thresholds and decisions, as established in Corollary~\ref{cor:k1_exact}. For $k=5$, the two implementations exhibit similar threshold trajectories on this stream, but exact computation is considerably more expensive. In particular, exact computation takes 41.06ms while sufficient computation only needs 1.57ms. 
A further comparison across different spending sequences in Table~\ref{tab:suff_exact_allocations_full} of Appendix~\ref{appendix:gamma_sequence} shows that, exact computation takes approximately four times as long as the sufficient implementation, with a power gain of at most $0.0009$ for $k=2$.
We therefore adopt the sufficient implementation in the remaining experiments. 

\noindent{\it Effects of the spending sequence and boundary order.}
We next investigate how the performance of BLOCK varies with $k\in\{1,2,5\}$ under polynomial spending $\gamma_m^{(2)}$ and uniform spending over the first 100 ranks, $\gamma_m^{[100]}=100^{-1}\ind\{m\leq100\}$.

\begin{figure}[!htb]
\centering
\includegraphics[width=\textwidth]{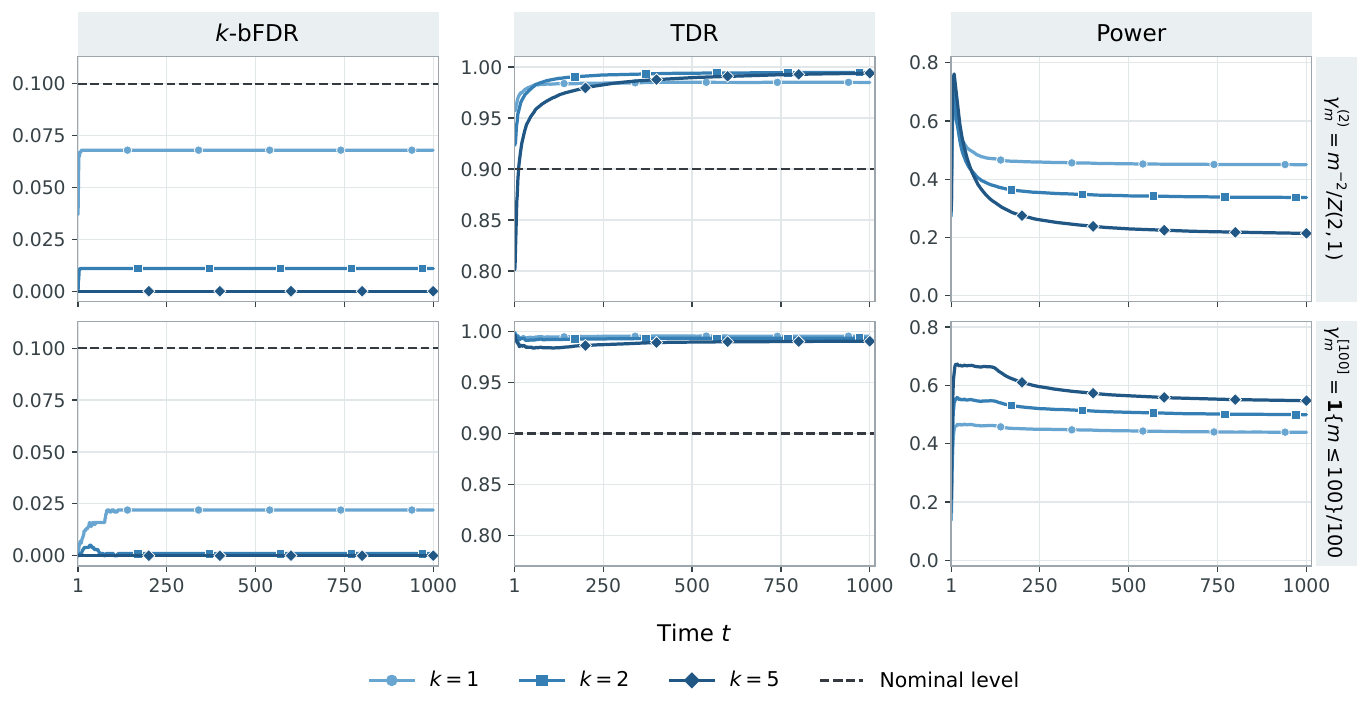}
\caption{Empirical $k$-bFDR, TDR and power of BLOCK over time for $k\in\{1,2,5\}$ under polynomial spending $\gamma_m^{(2)}$ (top) and uniform spending $\gamma_m^{[100]}$ (bottom).}
\label{fig:online_monitoring_k}
\end{figure}

As shown in Figure~\ref{fig:online_monitoring_k}, BLOCK maintains empirical $k$-bFDR below the nominal level under both spending sequences. The effect of $k$ on power differs substantially between the two allocations. Under polynomial spending, power decreases as $k$ increases. Although a larger $k$ allows higher warm-up levels, it also requires more rejections to establish the boundary. By then, the spending levels may have decayed substantially, leading to a smaller boundary p-value and hence a lower rejection threshold in the main phase.
Under uniform spending, the warm-up level remains at $k\alpha/100$ over the first 100 ranks. A larger $k$ thus allows less extreme p-values to be rejected during boundary formation without an immediate reduction in the spending levels. This facilitates the formation of a higher rejection threshold and improves power. The contrasting figures are consistent with the mechanism of the method: the practical benefit of increasing $k$ depends on how the spending sequence interacts with warm-up and boundary formation. 

Further investigations of the spending sequence and graphical allocation are provided in Appendices~\ref{appendix:gamma_sequence} and~\ref{appendix:graphical_allocation}, respectively. Experiments with memory decay and feedback are reported in Appendices~\ref{appendix:memory_decay_experiment} and~\ref{appendix:feedback_experiment}, respectively.

\subsection{Comparison with existing procedures}
\label{sec:comparison}

We compare BLOCK with two representative online multiple testing procedures, the online closure procedure (OCP) based on closed alpha-spending for FWER control \citep{fischer2024online} and LORD++ for FDR control \citep{ramdas2017online}. We set $k=1$ and $\pi_1=0.2$, and consider both dependent ($\rho=0.5$) and independent ($\rho=0$) test statistics. All three procedures use the same polynomial spending sequence $\gamma_m^{(2)}=m^{-2}/Z(2,1)$.

\begin{figure}[!htb]
\centering
\includegraphics[width=\textwidth]{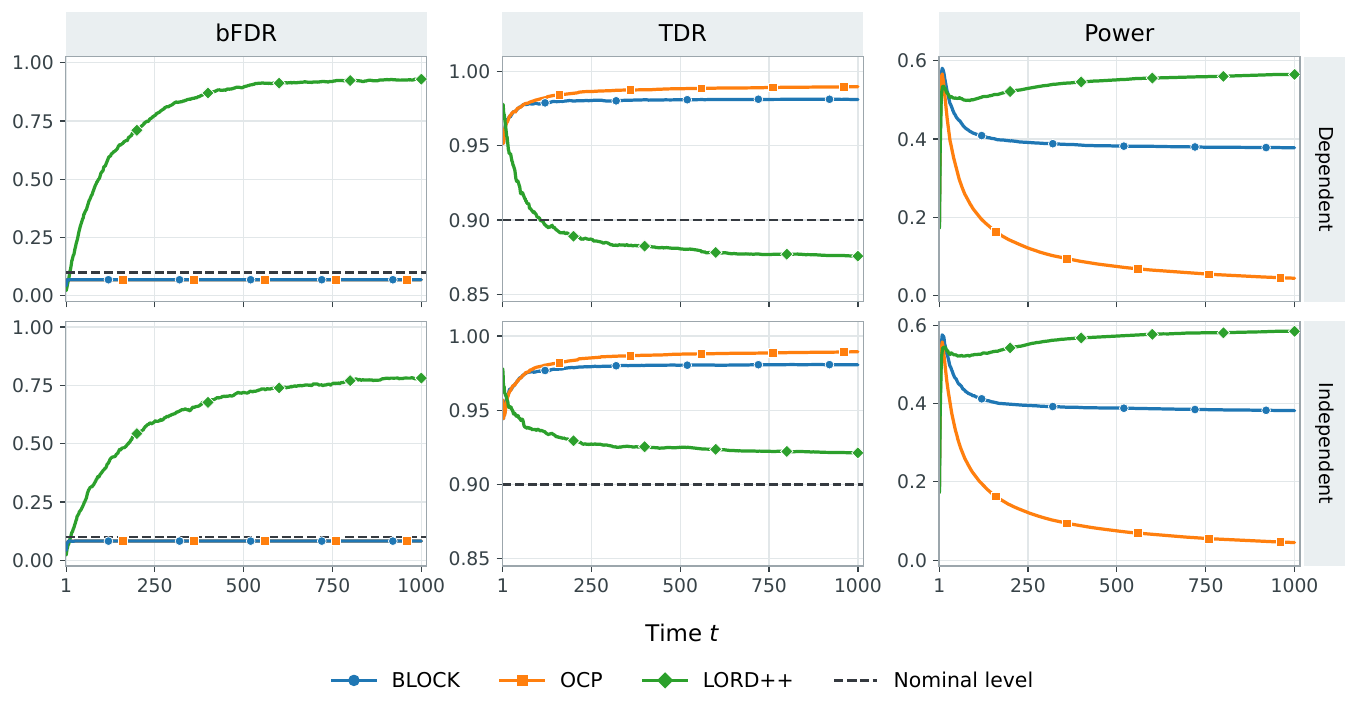}
\caption{Empirical bFDR, TDR and power of BLOCK, OCP and LORD++ under dependence (top) and independence (bottom).}
\label{fig:online_monitoring_methods}
\end{figure}

Figure~\ref{fig:online_monitoring_methods} shows that BLOCK and OCP have identical empirical bFDR, where both below the nominal level under both dependence and independence. However, their power differs substantially. As testing proceeds, BLOCK retains substantially higher power: after the initial transient, the power of BLOCK stabilizes at a favorable level
while that of OCP continues to decline. This difference can be explained by Figure~\ref{fig:threshold_formation}. For $k=1$, OCP rejects precisely the p-values in the red region. BLOCK additionally rejects those in the blue region, which exceed the closure level but fall below the established boundary.
These additional rejections leave the least significant discovery unchanged, explaining why BLOCK gains power over OCP without increasing bFDR. In contrast, LORD++ achieves higher power at the cost of both overall FDR
and severe boundary error inflation under dependence. Even under independence, where LORD++ maintains FDR below $\alpha$, its bFDR increases substantially over time.
By $T=1000$, its empirical bFDR approaches $0.8$ despite an FDR below $0.1$. Thus, even when the overall proportion of false discoveries is small on average, the least significant discovery can be highly unreliable.

Appendix~\ref{appendix:gaussian_sensitivity} further examines the sensitivity of the three procedures to the nominal level, signal strength and signal proportion.

\section{Real data analysis}

\label{sec:ieee_cis}

In this section, we consider the IEEE-CIS Fraud Detection data released by the IEEE Computational Intelligence Society and Vesta for a Kaggle competition \citep{ieee2019fraud}. The data contain 590,540 transactions, including 20,663 labelled as fraudulent with transaction amounts and anonymized transaction attributes. For each incoming transaction, we test sequentially whether it is legitimate. A rejection flags the transaction for intervention.

We construct fraud scores using a LightGBM classifier \citep{ke2017lightgbm} with transaction amounts and attributes as predictors. Transaction identifiers and times are excluded, categorical levels are learned from the training data, and unseen levels are treated as missing. After ordering the records by transaction time, we select 147,635 training observations uniformly from the first 206,690 records and use the next 29,527 for validation. In each of 1,000 repetitions, the remaining transactions are randomly split without replacement into 177,163 calibration and 236,215 test observations, and the test arrival order is independently randomized. The fitted model remains fixed, and all procedures share the same split and order within each repetition.

For a test transaction with fraud score $s_i$, we construct the one-sided conformal p-value
\begin{equation*}
    p_i=\frac{1+\sum_{j\in\mathcal I_0^{\rm cal}}\ind\{s_j\geq s_i\}}
                  {1+|\mathcal I_0^{\rm cal}|},
    \label{eq:ieee_conformal_p}
\end{equation*}
where $\mathcal I_0^{\rm cal}$ indexes the legitimate calibration transactions. Test labels are used only for evaluation. The shared calibration sample induces dependence among the p-values.

We compare BLOCK with $k=1$, OCP, and LORD++ at $\alpha\in\{0.05,0.1,0.15,0.2\}$. Both BLOCK and OCP use uniform spending over the first 500 ranks with $\gamma_m=500^{-1}\ind\{m\leq500\}$. LORD++ uses the spending sequence $\gamma_m^{\rm LORD}$ from Appendix~\ref{appendix:gamma_sequence} with initial wealth $\alpha/2$. Table~\ref{tab:ieee_cis_results} reports the empirical bFDR, TDR, power and average number of rejections $|\calR|$ at $\alpha=0.1$ and $0.2$.

\begin{table}[htbp]
\caption{Empirical bFDR, TDR, power, and average number of rejections for fraudulent transaction detection at $\alpha=0.1$ and $0.2$.}
\label{tab:ieee_cis_results}
\centering
\small
\setlength{\tabcolsep}{3.5pt}
\renewcommand{\arraystretch}{1.08}
\begin{tabular*}{\textwidth}{@{\extracolsep{\fill}}lrrrrrrrr@{}}
\toprule
 & \multicolumn{4}{c}{$\alpha=0.1$} & \multicolumn{4}{c}{$\alpha=0.2$} \\
\cmidrule(lr){2-5}\cmidrule(lr){6-9}
Procedure & bFDR & TDR & Power & $|\calR|$ & bFDR & TDR & Power & $|\calR|$ \\
\midrule
BLOCK & 0.050 & 0.974 & 0.08388 & 735.66 & 0.084 & 0.960 & 0.12469 & 1110.51 \\
OCP & 0.050 & 0.971 & 0.00028 & 2.45 & 0.084 & 0.952 & 0.00037 & 3.36 \\
LORD++ & 0.044 & 0.987 & 0.00628 & 55.96 & 0.305 & 0.960 & 0.07035 & 655.30 \\
\bottomrule
\end{tabular*}
\end{table}

BLOCK maintains empirical bFDR below the nominal level while making substantially more discoveries than OCP. For example, at $\alpha=0.1$, BLOCK flags an average of 735.66 transactions, compared with only 2.45 for OCP. With uniform spending, BLOCK can continue to reject hypotheses below the established boundary after the base level becomes zero, which is particularly beneficial for this long testing stream.
Relative to LORD++, BLOCK also achieves higher power. At $\alpha=0.1$, LORD++ has a slightly lower bFDR but considerably lower power. The difference in boundary reliability is particularly evident at $\alpha=0.2$. Although BLOCK and LORD++ both attain a TDR of $0.960$, their bFDRs are $0.084$ and $0.305$, respectively. In other words, the least significant transaction flagged by LORD++ is legitimate in more than 30\% of the repetitions, despite the high overall quality of its flagged transactions.

To further evaluate the economic benefits of high-quality rejection sets in practice, let $A_i$ denote the transaction amount and $Y_i$ the fraud indicator. Assuming full recovery of a blocked fraudulent transaction, a review cost of 10 per flagged transaction and an additional cost $c_i$ for blocking a legitimate transaction, the net benefit of a rejection is
\begin{equation*}
    u_i=A_iY_i-10-c_i(1-Y_i).
\end{equation*}
For $K\in\{30,50\}$, we evaluate the average net benefit across $K$ boundary slots by summing $u_i$ over the $\min(|\calR|,K)$ rejections with the largest p-values and dividing by $K$. Any unfilled slots when $|\calR|<K$ are assigned zero net benefit (neither gain nor loss).

\begin{figure}[htb]
\centering
\includegraphics[width=\textwidth]{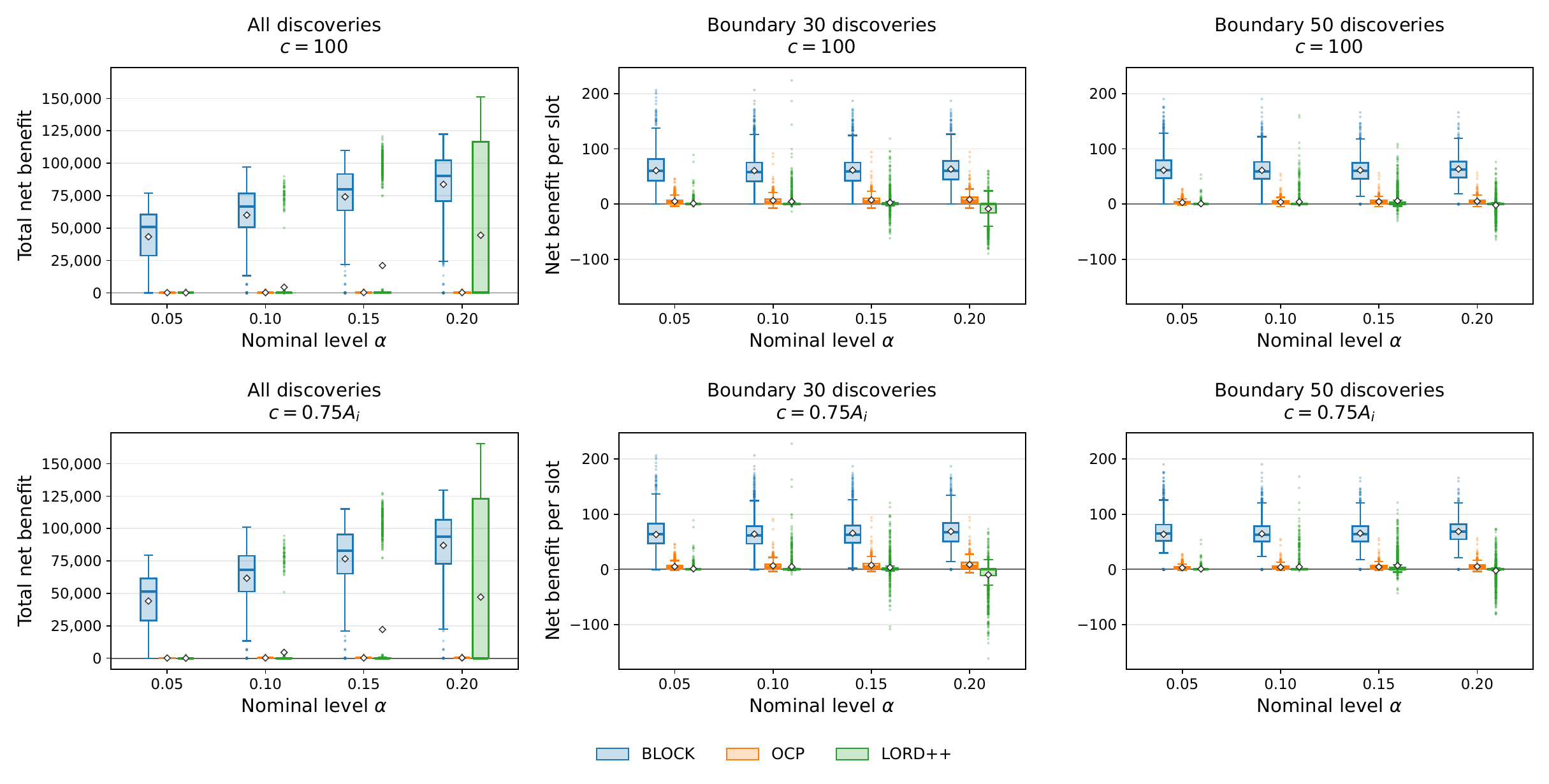}
\caption{Net benefit under $c_i=100$ (top) and $c_i=0.75A_i$ (bottom). Columns show total benefit and average benefit in $30$ and $50$ boundary discoveries, respectively. }
\label{fig:ieee_cis_benefit}
\end{figure}

Figure~\ref{fig:ieee_cis_benefit} shows the distributions of total net benefit $\sum_{i\in\calR}u_i$ and this boundary net benefit under two cost scenarios, $c_i = 100$ and $c_i = 0.75A_i$. Under both cost scenarios, the discoveries of BLOCK yield a higher average total net benefit than those of OCP and LORD++, illustrating that BLOCK obtains a high-quality rejection set without excessive conservatism. The advantage of BLOCK is also apparent at the rejection boundary. Its least significant discoveries retain a substantial positive average net benefit across the nominal levels considered, whereas the corresponding benefit of OCP and LORD++ is close to zero or even becomes negative at higher nominal levels. These results illustrate the practical implications of boundary error control. Even when two procedures produce rejection sets of similar overall quality, intervening on their least significant discoveries can have substantially different economic consequences.

\section{Discussion}
\label{sec:discussion}

We have developed BLOCK for online $k$-bFDR under arbitrary dependence with guarantees valid at any stopping time. By certifying only the evolving rejection boundary, BLOCK allows further discoveries without requiring a new certificate whenever the boundary remains unchanged. We further show that the limiting power is determined by the random limiting boundary under an independent mixture model. Memory decay and correct feedback extend the same principle by modifying boundary selection and the intersection constraints, respectively.

Several questions merit further investigation. Additional information on the dependence structure may be exploited to construct more powerful $k$-local tests. Extending the power analysis to dependent or nonstationary streams is also of interest, particularly for memory-decay boundaries where the monotonicity no longer holds. For feedback-enhanced testing, it would be useful to account for uncertainty in validation outcomes instead of assuming that revealed states are always correct.


\bibliographystyle{apalike}
\bibliography{ref}


\clearpage

\appendix

\section{Boundary-localized closure principle and BLOCK}\label{appendix:closure_proof}

\subsection{Admission levels and certificate persistence}

\begin{lemma}[The admission interval]\label{lem:interval}
Under the measurability and closed-lower-interval assumptions preceding \eqref{eq:beta}, the feasible set for a predictable candidate $M$ is either empty or $[0,\beta_t(M)]$. The variable $\beta_t(M)\in\{-\infty\}\cup[0,1]$ is $\calF_{t-1}$-measurable, and
\begin{equation*}
    p_t\leq\beta_t(M)\quad\Longleftrightarrow\quad\mathcal C_t(M)=1,
\end{equation*}
where both sides are false when the feasible set is empty.
\end{lemma}

\begin{proof}
First fix $M$. For each $J$ with $M\subseteq J\subseteq[t]$, let $A_J$ be the set of current values for which the local test rejects. The feasible set is $A_t(M)=\bigcap_J A_J$. There are finitely many such intersections, so $A_t(M)$ is empty or a closed lower interval in $[0,1]$. In the latter case it contains its supremum and equals $[0,\beta_t(M)]$. Evaluating at the observed $p_t$ proves the equivalence.

For each fixed $u\in[0,1]$, feasibility of $u$ is $\calF_{t-1}$-measurable by the assumed measurability of the local decisions. Since $\{\beta_t(M)\geq u\}=\{u\in A_t(M)\}$, these events are measurable. Feasibility of zero distinguishes a nonempty interval from the value $-\infty$, and the upper level sets at rational $u$ determine the remaining values of $\beta_t(M)$. Finally, a random predictable candidate set $M$ takes finitely many possible values at time $t$. Partitioning according to these values proves measurability for such candidates. 
\end{proof}

\begin{lemma}[Persistence of a boundary certificate]\label{lem:persistence}
Suppose that \eqref{eq:test_predictability} holds. If $M\subseteq[s]$, $|M|=k$ and $\mathcal C_s(M)=1$, then $\phi_J^k=1$ for every finite $J\supseteq M$. In particular, $\mathcal C_t(M)=1$ for every $t\geq s$.
\end{lemma}

\begin{proof}
For a finite $J\supseteq M$, put $I=J\cap[s]$. Since $M\subseteq I\subseteq[s]$, $|I|\geq k$ and the certificate gives $\phi_I^k=1$. Every index in $J\setminus I$ exceeds $s$, so predictability implies $\phi_J^k=1$. Applying this to all $J$ between $M$ and $[t]$ proves the last assertion. 
\end{proof}

\subsection{Proof of Theorem~\ref{thm:block}}

\begin{proof}
At each main-phase time $t$, the previous boundary, its candidate set and its minimum p-value are determined by the observed history up to time $t-1$. Lemma~\ref{lem:interval} therefore makes every level in \eqref{eq:block_exact} measurable before $p_t$ is observed, so BLOCK is an online procedure. 

Let $\tau_k=\inf\{t:R_t=k\}$. If $\tau_k<\infty$, the transition rejection satisfies
\begin{equation*}
    p_{\tau_k}\leq\beta_{\tau_k}
       \{\calR(\tau_k-1)\cup\{\tau_k\}\}.
\end{equation*}
Lemma~\ref{lem:interval} therefore certifies the first boundary $\calM^k(\tau_k)=\calR(\tau_k)$.

Suppose that the boundary at time $t-1$ is certified. If a new hypothesis is not rejected, or is rejected with $p_t\leq B_{t-1}$, the membership of the boundary is unchanged. Lemma~\ref{lem:persistence} preserves its certificate. If a rejection changes the boundary, then $p_t>B_{t-1}$ and hence $p_t\leq\beta_t(M_t^+)$ by \eqref{eq:block_exact}. Its new boundary is exactly $M_t^+$, which is certified by Lemma~\ref{lem:interval}. Induction proves
$\mathcal C_t\{\calM^k(t)\}=1$ whenever a boundary exists. 

Fix a truth configuration and put $\Omega_t=\{\phi_{\calH_0(t)}^k=1\}$. Since $\calH_0(t+1)\cap[t]=\calH_0(t)$, predictability in \eqref{eq:test_predictability} gives $\Omega_t\subseteq\Omega_{t+1}$ whenever $|\calH_0(t)|\geq k$. When $|\calH_0(t)|<k$, the zero-test convention gives $\Omega_t=\varnothing$, so the inclusion still holds. The boundary certificate gives $\{\calM^k(t)\subseteq\calH_0(t)\}\subseteq\Omega_t$, and local validity gives $\pr(\Omega_t)\leq\alpha$. By continuity from below, 
\begin{equation*}
    \pr\{\exists\,t\geq1:\calM^k(t)\subseteq\calH_0(t)\}
    \leq\pr\left(\bigcup_{t\geq1}\Omega_t\right)
    =\lim_{t\to\infty}\pr(\Omega_t)
    \leq\alpha.
\end{equation*}
The bound $\kbFDR(t)\leq\alpha$ for every $t$ follows immediately. 
\end{proof}

The same induction applies to a sufficient implementation whose transition certifies the first boundary and whose main-phase level satisfies \eqref{eq:sufficient_level}. When $a_t\leq B_{t-1}$, no rejection changes the boundary. When $a_t>B_{t-1}$, every rejection that changes the boundary has $p_t\leq a_t\leq\beta_t(M_t^+)$. This establishes the sufficient-implementation claim at the start of Section~\ref{sec:computation}.

Exact BLOCK certifies its first boundary at transition, and the proof of Theorem~\ref{thm:block} requires only pre-test measurability of the warm-up levels. For the sufficient allocation-based implementation, it additionally requires the compatibility condition \eqref{eq:warmup_match} to ensure that warm-up rejections remain local hits in the relevant intersections, as established in Appendix~\ref{appendix:base_proof}.

\section{Count-based local tests}\label{appendix:local_proof}

\subsection{Validity and allocation conditions}\label{appendix:local_properties}

For the allocation tests in \eqref{eq:alpha_allocation_test}, write
\begin{equation*}
    Q(J)=\sum_{j\in J}\ind\{p_j\leq\alpha_j^{k,J}\},
    \qquad Q(\varnothing)=0.
\end{equation*}
As in Section~\ref{sec:computation}, the allocations are also defined on all nonempty finite prefixes, including those with fewer than $k$ members. This does not change the convention $\phi_J^k=0$ for $|J|<k$. The individual allocations and the count $Q(J)$ are still needed for initialization and exact computation.

\begin{proposition}[Local allocation tests]\label{prop:local}
Prespecified allocations satisfying \eqref{eq:alpha_allocation_sum} give level-$\alpha$ local tests under marginal super-uniformity and arbitrary dependence. Allocation prefix consistency in \eqref{eq:allocation_prefix} implies test predictability in \eqref{eq:test_predictability}. Under deletion monotonicity, any $k$ local hits in a rejected intersection form a witness $W$ such that every intermediate intersection containing $W$ also rejects. 
\end{proposition}

\begin{proof}
Fix $J$ with $|J|\geq k$ and assume $\bbH_J$ is true null. Markov's inequality and marginal super-uniformity give
\begin{equation*}
    \pr(\phi_J^k=1)
    =\pr\{Q(J)\geq k\}
    \leq\frac{E\{Q(J)\}}{k}
    \leq\frac1k\sum_{j\in J}\alpha_j^{k,J}
    \leq\alpha.
\end{equation*}
For infinite $J$, the expectation of a countable sum is the sum of expectations by monotone convergence. For $|J|<k$, validity follows from the zero-test convention.

Under allocation prefix consistency, appending later indices leaves all historical allocations unchanged and adds only nonnegative indicators to $Q(J)$. Thus, an intersection with at least $k$ hits continues to reject, proving test predictability.

If $\phi_I^k=1$, choose $k$ indices $W\subseteq I$ satisfying $p_i\leq\alpha_i^{k,I}$, i.e., $k$ local hits. For every $W\subseteq J\subseteq I$, deletion monotonicity gives $p_i\leq\alpha_i^{k,I}\leq\alpha_i^{k,J}$ for all $i\in W$. Hence $Q(J)\geq k$ and $\phi_J^k=1$. This proves the property named $k$-consonance in the main paper. 
\end{proof}

For data-dependent allocations, local validity requires a separate argument. For example, deterministic bounds $\alpha_j^{k,J}\leq d_j^J$ with $\sum_jd_j^J\leq k\alpha$ give the same probability bound. Once local validity is established, the implementation proofs apply to pre-test measurable allocations satisfying prefix consistency and deletion monotonicity.

\subsection{Admission levels from historical hit counts}
\label{appendix:count_threshold}

For $t\in J\subseteq[t]$, allocation prefix consistency gives the historical count 
\begin{equation*}
    Q_{t-1}(J)=\sum_{j\in J\setminus\{t\}}
         \ind\{p_j\leq\alpha_j^{k,J}\}
       =Q(J\setminus\{t\}).
\end{equation*}
This identity also applies when the historical set has fewer than $k$ members. 

\begin{lemma}[Binding intersections]\label{lem:count_beta}
For a predictable candidate $M\subseteq[t]$ with $|M|=k$ and $t\in M$, the boundary-admission level is
\begin{equation}
    \beta_t(M)=
    \begin{cases}
        -\infty,&\displaystyle\min_{M\subseteq J\subseteq[t]}Q_{t-1}(J)\leq k-2,\\[2mm]
        \displaystyle\min_{\substack{M\subseteq J\subseteq[t]\\Q_{t-1}(J)=k-1}}
            \alpha_t^{k,J},&\text{otherwise}.
    \end{cases}
    \label{eq:beta_count}
\end{equation}
\end{lemma}

\begin{proof}
Put $S=M\setminus\{t\}$. Every relevant intersection has the form $J=I\cup\{t\}$ with $S\subseteq I\subseteq[t-1]$. At a current value $u$, its hit count is $Q(I)+\ind\{u\leq\alpha_t^{k,I\cup\{t\}}\}$. If some such $I$ has at most $k-2$ hits, no current value can make that intersection reject. Otherwise, intersections with at least $k$ historical hits impose no current constraint, while those with exactly $k-1$ hits require $u\leq\alpha_t^{k,I\cup\{t\}}$. Taking their minimum proves \eqref{eq:beta_count}. In the feasible case, $I=S$ has exactly $k-1$ hits and ensures nonemptiness of this minimum. For $k=1$, the infeasibility branch is absent because counts are nonnegative. All comparisons include equality, so the feasible endpoint is included. 
\end{proof}

The calculation also establishes the closed-threshold property for count tests. For a data-dependent allocation whose validity has been established separately, it applies when historical allocations remain fixed as the current value varies and the current allocation is pre-test measurable.

\section{Protected-set and single-support implementations}\label{appendix:base_proof}

\subsection{Proof of Proposition~\ref{prop:minS}}\label{appendix:protected_proof}

\begin{proof}
Each base level is pre-test measurable, since its minimum ranges over finitely many history-measurable supports. Before the first boundary, reported and protected decisions coincide. When $|\calD(t-1)|=k-1$, the unique support is $\calD(t-1)$ and the transition level is $\alpha_t^{k,[t]}$. 

We prove the stronger statement that, for every finite $J\subseteq[t]$, its first $\min\{k,|J\cap\calD(t)|\}$ protected indices are local hits in $J$. For a warm-up rejection $i\in J$, let $I=J\cup[i]$. Prefix consistency, warm-up compatibility and deletion monotonicity give
\begin{equation*}
    p_i\leq w_i\leq\alpha_i^{k,\bbN}=\alpha_i^{k,[i]}=\alpha_i^{k,I}\leq\alpha_i^{k,J}.
\end{equation*}

Now let $i$ be a non-warm-up member among the first $\min\{k,|J\cap\calD(t)|\}$ protected indices in $J$, ordered by arrival time. Since $i$ is protected, $p_i\leq a_i$. Let $T=J\cap\calD(i-1)$ be the set of its protected predecessors in $J$. Because $i$ is among the first $k$ protected indices in $J$, we have $|T|\leq k-1$. Moreover, $|\calD(i-1)|\geq k-1$ since warm-up has ended. We may therefore add $k-1-|T|$ indices from $\calD(i-1)\setminus T$ to obtain a support $S$ satisfying $T\subseteq S\subseteq\calD(i-1)$ with $|S|=k-1$. By definition, $\calU(i)=([i-1]\setminus\calD(i-1))\cup\{i\}$ contains every preceding index that is not protected, together with the current index $i$. The protected predecessors of $i$ in $J$ are precisely the members of $T$, all of which belong to $S$. Hence
\begin{equation*}
    J\cap[i]=\bigl((J\cap[i-1])\setminus\calD(i-1)\bigr)\cup T\cup\{i\}\subseteq\calU(i)\cup S.
\end{equation*}
To obtain a set containing all of $J$, including any indices arriving after $i$, put
\begin{equation*}
    I=(\calU(i)\cup S)\cup(J\setminus[i]).
\end{equation*}
The preceding inclusion gives $J\subseteq I$, while
$I\cap[i]=\calU(i)\cup S$ because the added indices all exceed $i$. We can now compare the base level with the allocation to $i$ in $J$:
\begin{equation*}
    p_i\leq a_i
       \leq\alpha_i^{k,\calU(i)\cup S}
       =\alpha_i^{k,I}
       \leq\alpha_i^{k,J}.
\end{equation*}
The second inequality holds because $S$ is one of the supports over which the minimum defining $a_i$ is taken. The equality follows from prefix consistency. The final inequality follows from deletion monotonicity, since $i\in J\subseteq I$. Thus $i$ is a local hit in $J$. 

Together with the warm-up argument, this proves the stronger statement that the first $\min\{k,|J\cap\calD(t)|\}$ protected indices in $J$ are all local hits. When $|J\cap\calD(t)|<k$, this means that every protected index in $J$ is a local hit. When $|J\cap\calD(t)|\geq k$, the first $k$ such indices provide at least $k$ local hits. This implies that $\phi_J^k=1$, thereby proving \eqref{eq:base_certificate}. 

If $\calD(t)$ contains at least $k$ true nulls, applying \eqref{eq:base_certificate} to the true null set $\calH_0(t)$ gives $\phi_{\calH_0(t)}^k=1$. Local validity therefore proves $k$-FWER control of $\calD(t)$. The first reported boundary consists of protected rejections. Thereafter, a rejection that changes the boundary has $p_t>B_{t-1}$ and must satisfy $p_t\leq a_t$, so its new member is protected. Rejections that preserve the boundary leave it unchanged. Thus $\calM^k(t)\subseteq\calD(t)$ whenever $R_t\geq k$. For every $J$ with $\calM^k(t)\subseteq J\subseteq[t]$, we have $|J\cap\calD(t)|\geq k$, so \eqref{eq:base_certificate} gives $\phi_J^k=1$. This establishes $\mathcal C_t\{\calM^k(t)\}=1$. An entirely null boundary contains $k$ true nulls in $\calD(t)$, while the boundary error event does not occur when $R_t<k$. Therefore,
\begin{equation*}
    \kbFDR(t)\leq\pr\{|\calD(t)\cap\calH_0(t)|\geq k\}\leq\alpha.
\end{equation*}
The increasing event argument in the proof of Theorem~\ref{thm:block} then gives the uniform error bound \eqref{eq:block_uniform}. 

Finally, fix an attainable main-phase history up to time $t-1$. Both $a_t$ and $M_t^+$ are determined by this history. For any $u\in[0,a_t]$, evaluate the construction at the current p-value $p_t=u$. The current index joins $\calD(t)$, and the preceding local-hit argument applies to this continuation. Since $M_t^+\subseteq\calD(t-1)\cup\{t\}\subseteq\calD(t)$, every intersection containing the candidate has at least $k$ protected indices and rejects by \eqref{eq:base_certificate}. Hence $\mathcal C_t(M_t^+)=1$ for every $u\in[0,a_t]$, so $[0,a_t]$ is feasible by definition of $\beta_t(M_t^+)$ and $a_t\leq\beta_t(M_t^+)$. The same argument certifies the transition candidate. 
\end{proof}

\subsection{Proof of Corollary~\ref{cor:k1_exact}}
\label{appendix:k1_exact}

\begin{proof}
When $k=1$, warm-up is absent, and the support in \eqref{eq:minS_level} is empty, so $a_t=\alpha_t^{1,\calU(t)}$ at every time. The proof of Proposition~\ref{prop:minS} gives $a_t\leq\beta_t(\{t\})$ both at transition and in the main phase. It remains to prove the reverse inequality. 

Fix $t\geq1$ and the history of the sufficient implementation up to time $t-1$. For any $i\in\calU(t)\setminus\{t\}$, we have $p_i>a_i$ and $\calU(t)\cap[i]=\calU(i)$. Prefix consistency therefore gives $\alpha_i^{1,\calU(t)}=\alpha_i^{1,\calU(i)}=a_i<p_i$. Thus all historical members of $\calU(t)$ are nonhits. With the current p-value replaced by $u\in[0,1]$, its local test satisfies $\phi_{\calU(t)}^{1,(u)}=\ind\{u\leq a_t\}$. Since $\calU(t)$ contains $t$, certification of $\{t\}$ requires this local test to reject. Hence $\beta_t(\{t\})\leq a_t$, proving equality.

For $k=1$, the candidate boundary is always $\{t\}$ both at transition and in the main phase. Starting from the same empty rejection set, equality of the admission and base levels therefore gives identical testing levels, rejection decisions and boundary sets by induction.
\end{proof}

\subsection{A sufficient level may not be exact}
\label{appendix:suff_not_exact}

The sufficient level can be strictly smaller than the exact boundary-admission level when $k>1$. Under the common spending allocation in \eqref{eq:spending_allocation}, take $k=2$, $\alpha=0.05$ and
\begin{equation*}
    (c_1,c_2,c_3,c_4,c_5,\ldots)
       =(0.04,0.03,0.02,0.01,0,\ldots).
\end{equation*}
The sequence is nonincreasing and satisfies $\sum_{t\geq1}c_t=k\alpha$. Use $w_t=c_t$. On the first three p-values $(0.005,0.035,0.018)$, exact BLOCK and the protected-set implementation both reject indices 1 and 3 and form the boundary $\{1,3\}$. At time 4, $B_3=0.005$, $M_4^+=\{3,4\}$ and $\calD(3)=\{1,3\}$, so the sufficient testing level is
\begin{equation*}
    \alpha_4^{\operatorname{suff}}
       =\max\{B_3,c_{4-|\calD(3)|+k-1}\}
       =\max\{0.005,0.02\}
       =0.02.
\end{equation*}
Table~\ref{tab:suff_not_exact} shows that among the intersections containing $M_4^+$, only $\{3,4\}$ imposes a constraint on $p_4$. 

\begin{table}[htbp]
\centering
\caption{Historical hit counts and conditions on $p_4$ for local rejection of each intersection containing $M_4^+=\{3,4\}$.}
\label{tab:suff_not_exact}
\begin{tabular}{lcc}
\toprule
$J$ & Historical hit count & Constraint on $p_4$\\
\midrule
$\{3,4\}$ & 1 & $p_4\leq0.03$\\
$\{1,3,4\}$ & 2 & none\\
$\{2,3,4\}$ & 2 & none\\
$\{1,2,3,4\}$ & 2 & none\\
\bottomrule
\end{tabular}
\end{table}

For example, in $\{2,3,4\}$ the historical p-values $0.035$ and $0.018$ satisfy the rank-one and rank-two levels $0.04$ and $0.03$. Lemma~\ref{lem:count_beta} therefore gives $\beta_4(\{3,4\})=0.03$. Thus, $p_4=0.025$ is rejected by exact BLOCK but not by the protected-set implementation.

\subsection{Proof of Corollary~\ref{cor:rank_single}}

\begin{proof}
For each eligible support $S$, the sets $\calU(t)$ and $S$ are disjoint and
\begin{equation*}
    |\calU(t)\cup S|=|\calU(t)|+|S|=t-|\calD(t-1)|+k-1.
\end{equation*}
The current index is the largest, so its temporal rank is the same for every support. Equation~\eqref{eq:rank_allocation} therefore makes every term in the minimum equal to \eqref{eq:single_rank_level}. 

In the main phase, $M_t^+\setminus\{t\}$ is an eligible support because it has $k-1$ members and is contained in $\calD(t-1)$. Since $t\in\calU(t)$, its union with $\calU(t)$ gives
$\calU(t)\cup M_t^+$ and hence the same level. 
\end{proof}

\section{Exact online computation}\label{appendix:computation_proofs}

\subsection{Rank-based recursion and implementation}
\label{appendix:rank_proof}

\begin{proof}[Proof of Theorem~\ref{thm:rank_dp}]
We first prove the query formula using Lemma~\ref{lem:count_beta}, then give the exact update recurrence and its complexity bound. The table is initialized at time zero and updated for every observation, including warm-up observations and nonrejections. It is a deterministic statement for every p-value sequence. 

Fix $S=M^-$. By Lemma~\ref{lem:count_beta}, the candidate is infeasible exactly when some $I$ with $S\subseteq I\subseteq[t-1]$ has $Q(I)\leq k-2$. For $k>1$, this is equivalent to $L_{t-1}(k-2,S)>-\infty$. Otherwise, every historical intersection containing $S$ with fewer than $k$ hits has exactly $k-1$ hits. Such an intersection exists since $I=S$ has only $k-1$ members and cannot have fewer than $k-1$ hits in the feasible case. The binding current level for any such $I$ is $h_t(|I|+1)$. Since $h_t$ is nonincreasing in rank, the minimum over such levels is attained at the largest feasible size $L_{t-1}(k-1,S)$. This proves \eqref{eq:rank_beta}, including $k=1$, for which the infeasibility branch is absent. 

For the update, the tracked set satisfies $\mathcal T_t\subseteq\mathcal T_{t-1}\cup\{t\}$. For every $S\subseteq\mathcal T_t\setminus\{t\}$ and $\ell=0,\ldots,k-1$, put $x_\ell=L_{t-1}(\ell,S)$. Since $S\subseteq\mathcal T_{t-1}$, these states are available in the old table. Define
\begin{equation*}
    y_\ell=
    \max\left\{
        |I|:S\cup\{t\}\subseteq I\subseteq[t],\
        Q(I)\leq\ell
    \right\},
\end{equation*}
with $\max\varnothing=-\infty$. Thus, $x_\ell$ is the largest historical intersection size when $S$ is required, whereas $y_\ell$ is the largest size after also requiring the current index $t$. 

Any set in this maximization can be written as $I=I^-\cup\{t\}$, where $S\subseteq I^-\subseteq[t-1]$. Put $r=|I^-|$. Since $t$ is larger than every index in $I^-$, appending it leaves all historical ranks, and hence all historical local-hit indicators, unchanged. The rank of $t$ in $I$ is $r+1$, so
\begin{equation*}
    Q(I)=Q(I^-)+\mathbbm{1}\{p_t\leq h_t(r+1)\}.
\end{equation*}
We use this identity to derive two candidate sizes for $y_\ell$. 

First, suppose that $\ell\geq1$ and $x_{\ell-1}>-\infty$. Choose a historical set $I^-$ attaining $x_{\ell-1}$. It contains $S$ and has at most $\ell-1$ hits. Adding $t$ creates at most one additional hit, so
\begin{equation*}
    Q(I^-\cup\{t\})\leq\ell,
    \qquad
    |I^-\cup\{t\}|=x_{\ell-1}+1.
\end{equation*}
Thus, $x_{\ell-1}+1$ is attainable without any condition on whether $t$ itself is a hit. Conversely, if $t$ is a hit in any feasible set $I$, then $Q(I^-)\leq\ell-1$, and therefore $|I|=|I^-|+1\leq x_{\ell-1}+1$. This candidate consequently bounds every feasible set in which the current index is a hit. 

Second, suppose that $x_\ell>-\infty$ and $p_t>h_t(x_\ell+1)$. A historical set attaining $x_\ell$ has at most $\ell$ hits, and the current index is a nonhit when appended to it. Hence $x_\ell+1$ is also attainable. To see why it suffices to check the maximal historical size, consider any feasible set $I$ in which $t$ is a nonhit. Its historical part satisfies $Q(I^-)\leq\ell$, $r\leq x_\ell$, and $p_t>h_t(r+1)$. Since $h_t$ is nonincreasing in rank, $h_t(x_\ell+1)\leq h_t(r+1)<p_t$. Thus, whenever any historical set permits $t$ to be added as a nonhit, a set attaining the maximal size $x_\ell$ also permits this addition. Moreover, $|I|\leq x_\ell+1$. No smaller historical size therefore needs to be retained for this case. 

Every feasible set has $t$ either as a hit or as a nonhit. The preceding arguments bound its size in either case and show that each available candidate size is attainable. Consequently,
\begin{equation}
    y_\ell=
    \max\Bigl(
       \{x_{\ell-1}+1:\ell\geq1,\ x_{\ell-1}>-\infty\}
       \cup
       \{x_\ell+1:x_\ell>-\infty,\ p_t>h_t(x_\ell+1)\}
    \Bigr),
    \label{eq:rank_include}
\end{equation}
where an empty maximum is again $-\infty$. In particular, when $\ell=0$, only the nonhit candidate is available. If only $S$ is mandatory, the current index may either be omitted, giving maximal size $x_\ell$, or included, giving maximal size $y_\ell$. If $S\cup\{t\}$ is mandatory, only the latter option is allowed. Hence
\begin{equation}
    L_t(\ell,S)=\max\{x_\ell,y_\ell\},\qquad
    L_t(\ell,S\cup\{t\})=y_\ell\quad(t\in\mathcal T_t).
    \label{eq:rank_update}
\end{equation}
The initialization is $L_0(\ell,\varnothing)=0$ for $\ell=0,\ldots,k-1$, since the empty set has size zero and satisfies every nonnegative hit budget. Starting from this initialization, the preceding argument proves the exactness of the table by induction. 

It remains to explain why a change in the tracked boundary does not require revisiting past observations. Every subset of $\mathcal T_t$ either excludes $t$ and is already a subset of $\mathcal T_{t-1}$, or has the form $S\cup\{t\}$ with $S\subseteq\mathcal T_{t-1}$. Thus, all historical states needed in \eqref{eq:rank_include} are available in the old table. If an old tracked index $j$ is removed, it ceases to be a possible mandatory member but remains available for inclusion in historical intersections. For any remaining mandatory set $S$, the old state $L_{t-1}(\ell,S)$ already optimizes over intersections both containing and omitting $j$, with ranks evaluated within each intersection. Relaxing the mandatory-membership constraint therefore requires using this existing state, rather than deleting $j$ from a previously maximizing intersection. The possible addition of $t$ is handled by \eqref{eq:rank_update}. These formulas consequently update every state indexed by a subset of $\mathcal T_t$ exactly, without rescanning the past. 

There are at most $2^k$ mandatory subsets and $k$ hit budgets. Each state update uses a bounded number of operations and evaluations of $h_t$. Enumerating subsets and remapping their masks after a boundary change costs $O(k2^k)$ operations. The table contains $O(k2^k)$ integers, together with at most $k$ boundary p-values and indices and a rejection counter. 
\end{proof}

Algorithm~\ref{alg:rank} updates the table after every observation, including warm-up observations and nonrejections. 

\begin{algorithm}[htbp]
\caption{Exact rank-allocation BLOCK}\label{alg:rank}
\DontPrintSemicolon
\KwIn{$k$, rank levels $h_t(r)$, warm-up levels $w_t$}
Set rejection count $r=0$, tracked set $\mathcal T_0=\varnothing$, and $L(\ell,\varnothing)=0$ for $0\leq\ell<k$\;
\For{$t=1,2,\ldots$}{
    \eIf{$r<k-1$}{
        Set $\alpha_t=w_t$\;
    }{
        \eIf{$r=k-1$}{
            Set $S=\mathcal T_{t-1}$\;
        }{
            Choose $b=i_{t-1}^{(k)}$, the minimum-p-value boundary member with the largest index among ties, and set $S=\mathcal T_{t-1}\setminus\{b\}$\;
        }
        Set $\beta=\beta_t(S\cup\{t\})$ using \eqref{eq:rank_beta}\;
        Set $\alpha_t=\beta$ if $r=k-1$ and $\alpha_t=\max\{p_b,\beta\}$ otherwise\;
    }
    Observe $p_t$ and set $\delta_t=\ind\{p_t\leq\alpha_t\}$\;
    Set $\mathcal T_t=\mathcal T_{t-1}$\;
    \If{$\delta_t=1$}{
        \eIf{$r<k$}{
            Set $\mathcal T_t=\mathcal T_{t-1}\cup\{t\}$\;
        }{
            \If{$p_t>p_b$}{
                Set $\mathcal T_t=(\mathcal T_{t-1}\setminus\{b\})\cup\{t\}$\;
            }
        }
        Set $r=r+1$\;
    }
    For each $S\subseteq\mathcal T_t\setminus\{t\}$ and $0\leq\ell<k$, update the table by \eqref{eq:rank_include}--\eqref{eq:rank_update}\;
    Output $\delta_t$ and the boundary, if formed\;
}
\end{algorithm}

\subsection{Representative states for more general allocations}\label{appendix:frontier}

For allocations that depend on more than temporal rank, intersection size alone may not determine the current level. We therefore retain representative index sets with fewer than $k$ local hits. 

Suppose the allocations are defined on all nonempty prefixes and satisfy prefix consistency and deletion monotonicity, pathwise for data-dependent allocations. We recursively construct a collection $\mathscr G_s$ of retained states, starting from $\mathscr G_0=\{(\varnothing,0)\}$. At each time $s\geq1$, apply the following update separately to every state $(I,q)\in\mathscr G_{s-1}$, where $I\subseteq[s-1]$ and $q=Q(I)<k$. Put $a_s(I)=\alpha_s^{k,I\cup\{s\}}$. If $p_s>a_s(I)$, generate only $(I\cup\{s\},q)$. If $p_s\leq a_s(I)$, generate $(I,q)$ and also $(I\cup\{s\},q+1)$ when $q+1<k$. Define $\mathscr G_s$ to be the set of all states generated from $\mathscr G_{s-1}$ by this update, with duplicates removed. The following proposition establishes the representative property of $\mathscr G_s$ and gives an exact formula for the admission level $\beta_t(M^-\cup\{t\})$. 

\begin{proposition}[Exact representative-state computation]\label{prop:frontier}
For every $L\subseteq[s]$ with $Q(L)<k$, there exists $(I,Q(I))\in\mathscr G_s$ such that $L\subseteq I$ and $Q(I)\leq Q(L)$. Moreover,
\begin{equation}
    |\mathscr G_s|\leq\sum_{q=0}^{\min(k-1,s)}\binom{s}{q}.
    \label{eq:frontier_size}
\end{equation}
For $|M^-|=k-1$, the exact admission level is $-\infty$ if a retained state containing $M^-$ has at most $k-2$ hits; otherwise,
\begin{equation}
    \beta_t(M^-\cup\{t\})=
    \min_{\substack{(I,q)\in\mathscr G_{t-1}\\M^-\subseteq I,\ q=k-1}}
       \alpha_t^{k,I\cup\{t\}}.
    \label{eq:frontier_beta}
\end{equation}
\end{proposition}

\begin{proof}
We prove the representative property by induction. It holds immediately at time 0. Let $L\subseteq[s]$ satisfy $Q(L)<k$. If $s\notin L$, take an old representative $(I,Q(I))\in\mathscr G_{s-1}$. If $p_s$ is a nonhit in $I\cup\{s\}$, the enlarged state still contains $L$ and has the same number of hits. If it is a hit, the unextended state $I$ is retained. Thus $L$ still has a representative. If $s\in L$, put $L^-=L\setminus\{s\}$ and take an old representative $(I,Q(I))\in\mathscr G_{s-1}$ with $I\supseteq L^-$, $Q(I)\leq Q(L^-)$. Deletion monotonicity gives $\alpha_s^{k,I\cup\{s\}}\leq\alpha_s^{k,L}$. Prefix consistency preserves the historical counts, and hence
\begin{equation*}
    Q(I\cup\{s\})
    =Q(I)+\ind\{p_s\leq\alpha_s^{k,I\cup\{s\}}\}
    \leq Q(L^-) +\ind\{p_s\leq\alpha_s^{k,L}\}
    =Q(L)<k.
\end{equation*}
The enlarged branch is therefore retained and represents $L$. 

For the size bound, fix the observed history. A collected state with $q$ local hits is uniquely determined by its hit indices since the update always includes a nonhit and includes a hit exactly when its index is among those specified. Hence there are at most $\binom{s}{q}$ such index sets. Since every state in $\mathscr G_s$ has $q<k$, summing over $q=0,\ldots,\min(k-1,s)$ proves \eqref{eq:frontier_size}.

Finally, we derive \eqref{eq:frontier_beta} using an argument similar to that employed in the proof of Theorem~\ref{thm:rank_dp}. For every historical set $J$ satisfying $M^-\subseteq J\subseteq[t-1]$ and $Q(J)<k$, the representative property gives a state $(I,q)\in\mathscr G_{t-1}$ such that $M^-\subseteq J\subseteq I$, $q=Q(I)\leq Q(J)$. In particular, if $Q(J)\leq k-2$, its representative also has at most $k-2$ hits and still contains $M^-$. Conversely, any retained state with these properties is itself a historical set witnessing infeasibility. Thus,
\begin{equation*}
    \exists\,J:\ M^-\subseteq J\subseteq[t-1],\ Q(J)\leq k-2
    \ \Longleftrightarrow\
    \exists\,(I,q)\in\mathscr G_{t-1}:
    M^-\subseteq I,\ q\leq k-2.
\end{equation*}
By Lemma~\ref{lem:count_beta}, this equivalence shows that infeasibility is detected exactly. 

In the feasible case, every historical set $J$ containing $M^-$ with fewer than $k$ hits must then have exactly $k-1$ hits. Such sets exist since $J=M^-$ has at most $k-1$ hits, and feasibility excludes a smaller count. Historical sets with at least $k$ hits impose no constraint on the current value. For any $J$ with $M^-\subseteq J\subseteq[t-1]$ and $Q(J)=k-1$, take its retained representative $(I,q)$. Since $q\leq Q(J)=k-1$ and $I$ contains $M^-$, feasibility also forces $q=k-1$. Moreover, $J\cup\{t\}\subseteq I\cup\{t\}$, so deletion monotonicity gives $\alpha_t^{k,I\cup\{t\}} \leq \alpha_t^{k,J\cup\{t\}}$. Thus, every historical set imposing a constraint on the current value has a retained representative imposing a constraint at least as stringent. It follows that
\begin{equation*}
    \min_{\substack{(I,q)\in\mathscr G_{t-1}\\
                    M^-\subseteq I,\ q=k-1}}
        \alpha_t^{k,I\cup\{t\}}
    \leq
    \min_{\substack{M^-\subseteq J\subseteq[t-1]\\
                    Q(J)=k-1}}
        \alpha_t^{k,J\cup\{t\}}.
\end{equation*}
Conversely, every retained state appearing in the left-hand minimum is itself one of the historical sets considered on the right. Taking the minimum over this subcollection therefore gives the reverse inequality. The two minima are equal, and Lemma~\ref{lem:count_beta} identifies the right-hand minimum with $\beta_t(M^-\cup\{t\})$, proving \eqref{eq:frontier_beta}. 
\end{proof}

\section{Power analysis}\label{appendix:power_proofs}

\subsection{Proof of Theorem~\ref{thm:power}}

We first establish empirical limits that hold uniformly over the threshold, so that they apply at the random boundary levels used below. 

\begin{lemma}[Uniform strong laws]\label{lem:marked_law}
Under the independent mixture model, suppose that $F$ is continuous on $[0,1]$. Then, almost surely, as $n\to\infty$, 
\begin{equation*}
    \begin{aligned}
        \sup_{x\in[0,1]}
        \left|
            \frac{1}{n}\sum_{t=1}^n
            \theta_t\ind\{p_t\leq x\}-\pi_1F(x)
        \right|
        &\longrightarrow0,\\
        \sup_{x\in[0,1]}
        \left|
            \frac{1}{n}\sum_{t=1}^n
            (1-\theta_t)\ind\{p_t\leq x\}-\pi_0x
        \right|
        &\longrightarrow0,\\
        \sup_{x\in[0,1]}
        \left|
            \frac{1}{n}\sum_{t=1}^n
            \ind\{p_t\leq x\}-G(x)
        \right|
        &\longrightarrow0.
    \end{aligned}
\end{equation*}
\end{lemma}

\begin{proof}
Write
\begin{equation*}
    A_n(x)=\frac{1}{n}\sum_{t=1}^n\theta_t\ind\{p_t\leq x\},
    \qquad
    B_n(x)=\frac{1}{n}\sum_{t=1}^n(1-\theta_t)\ind\{p_t\leq x\}.
\end{equation*}
By the strong law, on a common event of probability one, $A_n(x)\to\pi_1F(x)$ and $B_n(x)\to\pi_0x$ for every rational $x\in[0,1]$. Fix $\varepsilon>0$. By continuity, choose a finite rational grid $0=x_0<\cdots<x_m=1$ such that the increments of both $\pi_1F(x)$ and $\pi_0x$ across each grid interval are at most $\varepsilon$. Monotonicity gives
\begin{equation*}
    \sup_{x\in[0,1]}|A_n(x)-\pi_1F(x)|
    \leq \max_{0\leq j\leq m}|A_n(x_j)-\pi_1F(x_j)|+\varepsilon,
\end{equation*}
with the analogous bound for $B_n(x)-\pi_0x$. On the same event, the finite-grid errors tend to zero. Since $\varepsilon$ is arbitrary, the first two assertions follow. Finally, $n^{-1}\sum_{t=1}^n\ind\{p_t\leq x\}=A_n(x)+B_n(x)$ and $G(x)=\pi_1F(x)+\pi_0x$, so the third assertion follows by the triangle inequality. 
\end{proof}

\begin{proof}[Proof of Theorem~\ref{thm:power}]
On $\{\tau_k<\infty\}$, the boundary minimum is bounded and nondecreasing by construction, so it has a limit $B_\infty\in[0,1]$. The p-value distribution $G$ is continuous and has no mass at zero; all observations are positive almost surely. Consequently $B_{\tau_k}>0$ and $B_\infty>0$ on this event. For each $m\geq\tau_k$, every subsequent observation with $p_t\leq B_m$ is rejected, because its testing level is at least $B_{t-1}\geq B_m$. Conversely, the full rejection sequence contains at most $k-1$ p-values strictly larger than $B_\infty$. If it contained $k$, all would appear at some finite time and the $k$th largest rejected p-value at that time would exceed $B_\infty$, a contradiction. It follows that for $n>m\geq\tau_k$,
\begin{equation}
    \sum_{t=m+1}^n\theta_t\ind\{p_t\leq B_m\}
       \leq\TP_n
       \leq\sum_{t=1}^n\theta_t\ind\{p_t\leq B_\infty\}+k-1.
    \label{eq:power_sandwich}
\end{equation}
For each integer $m$ on the event $\{\tau_k\leq m\}$, divide \eqref{eq:power_sandwich} by $n$ and let $n\to\infty$. Applying Lemma~\ref{lem:marked_law} gives a lower limit of at least $\pi_1F(B_m)$ and an upper limit of at most $\pi_1F(B_\infty)$, almost surely. Letting $m\to\infty$ and using continuity of $F$ proves $\TP_n/n\to\pi_1F(B_\infty)$. The same sandwich with marks $1-\theta_t$ or marks identically one gives the limits for $V_n/n$ and $R_n/n$. 

On $\{\tau_k=\infty\}$, $R_{n}\leq k-1$ for all $n$, so all three normalized counts converge to zero. This agrees with the formulas after defining $B_\infty=0$. The strong law also gives $n^{-1}\sum_{t=1}^n\theta_t\to\pi_1>0$. Thus the realized fraction satisfies
\begin{equation}
    \frac{\TP_n}{(\sum_{t=1}^n\theta_t)\vee1}
       \longrightarrow F(B_\infty)\quad\text{almost surely}.
    \label{eq:realized_power_limit}
\end{equation}
The fraction is bounded between zero and one, so bounded convergence proves $\Power(n)\to E\{F(B_\infty)\}$. 

Furthermore, $G(B_\infty)>0$ on $\{\tau_k<\infty\}$, so division of the null and total discovery-rate limits gives the stated limit of $\FDP(n)$. 
\end{proof}

\subsection{Proof of Proposition~\ref{prop:stabilization}}
\label{appendix:rank_stabilization_proof}

Throughout the remaining power analysis, the functions $h_i:\{1,\ldots,i\}\to[0,1]$ are prespecified and nonincreasing in rank. The allocation budget in \eqref{eq:alpha_allocation_sum} means, in this representation, that
\begin{equation}
    \sum_{r=1}^{m}h_{j_r}(r)\leq k\alpha
    \quad\text{for every }j_1<\cdots<j_m,\quad m\geq k.
    \label{eq:rank_budget_all_sets}
\end{equation}
The budget applies to every increasing index intersection sequence; the functions may vary freely with the time index $i$ subject to this budget and rank monotonicity. 

\begin{lemma}[Consequences of the rank budget]
\label{lem:rank_uniform_decay}
Under \eqref{eq:rank_budget_all_sets}, let
\begin{equation}
    H(r)=\sup_{i\geq r}h_i(r),\qquad r\geq1.
    \label{eq:rank_tail_envelope}
\end{equation}
Then $H$ is nonincreasing and $H(r)\to0$ as $r\to\infty$. Moreover, for every $q\in(\alpha,1)$, there are at most $k-1$ indices $i\geq k$ such that $h_i(k)>q$. Consequently there is a deterministic $N_q\geq k$ such that $h_i(k)\leq q$ for all $i\geq N_q$. 
\end{lemma}

\begin{proof}
For the envelope in \eqref{eq:rank_tail_envelope}, monotonicity follows from that of each $h_i$ and the inclusion $\{i:i\geq r+1\}\subseteq\{i:i\geq r\}$. Fix $\varepsilon>0$ and choose an integer $m\geq k$ with $m\varepsilon>k\alpha$. If there were $m$ distinct indices $j_1<\cdots<j_m$, all at least $m$, with $h_{j_r}(m)>\varepsilon$, then
\begin{equation*}
    \sum_{r=1}^{m}h_{j_r}(r)
    \geq\sum_{r=1}^{m}h_{j_r}(m)>m\varepsilon>k\alpha,
\end{equation*}
contrary to \eqref{eq:rank_budget_all_sets}. Thus the set of $i\geq m$ for which $h_i(m)>\varepsilon$ is finite. For every sufficiently large $r$ and every $i\geq r$, rank monotonicity gives $h_i(r)\leq h_i(m)\leq\varepsilon$. Hence $H(r)\leq\varepsilon$ eventually. 

Similarly, $k$ distinct indices $j_1<\cdots<j_k$ with $j_r\geq k$ and $h_{j_r}(k)>q$ would give $\sum_{r=1}^k h_{j_r}(r)>kq>k\alpha$. There are therefore at most $k-1$ such indices. Choosing $N_q$ beyond them proves the last assertion. 
\end{proof}

\begin{proof}[Proof of Proposition~\ref{prop:stabilization}]
Use $w_t= h_t(t)$. We first prove the threshold bounds on every p-value sequence. 

For the protected-set implementation, before boundary formation, the reported and protected sets agree. After warm-up, $|\calD(t-1)|\geq k-1$ and the current rank $t-|\calD(t-1)|+k-1$ is at most $t$. Hence its base level is at least $h_t(t)$. Warm-up uses this lower floor exactly. All base levels are at most $h_t(1)\leq\overline h$, and induction over the reported rejections gives $B_t\leq\overline h$ whenever the boundary exists. Thus $ h_t(t)\leq\alpha_t\leq\overline h$. For exact BLOCK, every candidate $M$ at time $t$ contains $t$ and has exactly $k$ members. Its own local test can reject only if the current value is at most $h_t(k)$, since there are only $k-1$ historical members. Therefore $\beta_t(M)\leq h_t(k)\leq\overline h$. The inequality also holds when the feasible set is empty, since then $\beta_t(M)=-\infty$. During warm-up, $\alpha_t=w_t\leq\overline h$, so every rejected p-value is at most $\overline h$. At transition, the complete threshold equals the admission level and satisfies the same bound. In the main phase, suppose that all previously rejected p-values are at most $\overline h$. Their boundary floor then satisfies $B_{t-1}\leq\overline h$, and hence $\alpha_t=\max\{B_{t-1},\beta_t(M_t^+)\}\leq\overline h$. Any new rejection again satisfies $p_t\leq\overline h$, completing the induction for the upper bound. 

For the lower bound, fix a current value $u\in[0, h_t(t)]$. For every $J\subseteq[t]$ containing $t$, the current index has rank $|J|\leq t$. Rank monotonicity therefore gives
\begin{equation*}
    u\leq h_t(t)\leq h_t(|J|)
    =\alpha_t^{k,J}.
\end{equation*}
Thus the current index is a local hit in every relevant intersection. It remains to show that each such intersection contains at least $k-1$ historical hits. At transition, the candidate is
$M=\mathcal R(t-1)\cup\{t\}$, where
$|\mathcal R(t-1)|=k-1$. Fix any $J$ with
$M\subseteq J\subseteq[t]$. Each historical rejection
$j\in\mathcal R(t-1)$ was made during warm-up and satisfies
\begin{equation*}
    p_j\leq h_j(j)
    \leq h_j\{\rank(j;J)\}
    =\alpha_j^{k,J}
\end{equation*}
since $\rank(j;J)\leq j$. These $k-1$ historical hits, together with the current hit, make the local test in $J$ reject. Since this holds for every such $J$ and every $u\in[0, h_t(t)]$, the first-boundary candidate is certified throughout $[0, h_t(t)]$, giving $\beta_t(M)\geq h_t(t)$. In the main phase, the old boundary $\mathcal M^k(t-1)$ is certified. Fix $J$ with $M_t^+\subseteq J\subseteq[t]$, where $M_t^+=\bigl(\mathcal M^k(t-1)\setminus\{i_{t-1}^{(k)}\}\bigr)\cup\{t\}$. If $i_{t-1}^{(k)}\in J$, then $J\setminus\{t\}$ contains the old boundary and therefore has at least $k$ local hits. Prefix consistency preserves these hits when $t$ is appended. If $i_{t-1}^{(k)}\notin J$, put $I=(J\setminus\{t\})\cup\{i_{t-1}^{(k)}\}$. Then $\mathcal M^k(t-1)\subseteq I\subseteq[t-1]$, so certification of the old boundary implies that $I$ has at least $k$ local hits. Deleting $i_{t-1}^{(k)}$ loses at most one of them, and deletion monotonicity preserves all remaining hits since appending $t$ preserves their allocations by prefix consistency. In either case, $J$ contains at least $k-1$ historical hits. A current value $u\leq h_t(t)$ supplies another hit, so every relevant intersection rejects. Hence $[0, h_t(t)]$ is feasible and $\beta_t(M_t^+)\geq h_t(t)$. The complete threshold equals the admission level at transition and is at least the admission level in the main phase. Together with the warm-up lower bound, this proves $\alpha_t\geq h_t(t)$ at every time.

We next work under the independent mixture model to prove stabilization separately for the protected-set and exact implementations. Fix $q\in(\alpha,1)$ and take $N_q$ from Lemma~\ref{lem:rank_uniform_decay}. Under the mixture model,
\begin{equation*}
    \pr(p_i>q)=1-G(q)\geq\pi_0(1-q)>0.
\end{equation*}
The independent indicators $\ind\{p_i>q\}$ therefore equal one infinitely often almost surely, after every finite cutoff. Also, all p-values are positive almost surely. Work on the intersection of these probability-one events and on $\{\tau_k<\infty\}$ and $B_{\tau_k}>0$. The ordinary boundary is nondecreasing, so $B_t\geq B_{\tau_k}$ for $t\geq\tau_k$. 

For the protected-set implementation, the main-phase base rank
\begin{equation*}
    u_t=t-|\calD(t-1)|+k-1
       =k+|[t-1]\setminus\calD(t-1)|
\end{equation*}
is at least $k$. For $t\geq N_q$, the base level satisfies $a_t=h_t(u_t)\leq h_t(k)\leq q$. Every sufficiently late observation with $p_t>q\geq a_t$ remains outside $\calD$, whether or not it is reported through the boundary branch. Infinitely many such observations occur, so $u_t\to\infty$. Lemma~\ref{lem:rank_uniform_decay} gives
\begin{equation*}
    a_t=h_t(u_t)\leq H(u_t)\longrightarrow0.
\end{equation*}
Eventually $a_t<B_{\tau_k}\leq B_{t-1}$ at every subsequent time. The complete threshold then equals the current boundary floor, every rejection preserves the boundary, and both the boundary and the complete threshold remain fixed. 

For exact BLOCK, to obtain a contradiction, suppose that the boundary changes infinitely often. Historical p-values retain their ordering, and a member that leaves an ordinary boundary can never return. Let $P$ be the set of indices that eventually belong to the boundary forever. Then $|P|\leq k-1$: if there were $k$ permanent members, all would be present after a finite time and further replacements would be impossible. For every finite index cutoff, all nonpermanent boundary members below that cutoff have left by some finite time. Choose $r_0\geq k$ such that $H(r_0)<B_{\tau_k}$. Since $p_j>q$ occurs infinitely often, select a finite set $E$ of indices exceeding both $N_q$ and every member of $P$, such that $p_j>q$ for all $j\in E$ and $I_0=P\cup E$ has at least $r_0$ members. Take $\max\varnothing=0$ when $P$ is empty. In $I_0$, every element of rank at least $k$ belongs to $E$, and its local level is at most $h_j(k)\leq q<p_j$. Therefore, only the first $k-1$ ranks can be hits, and hence $Q(I_0)\leq k-1$. At all sufficiently late times, $P$ is contained in the boundary and every other boundary index exceeds $\max I_0$. For any such time $t$, consider $J_t=I_0\cup\calM^k(t)$. Appending the later boundary members leaves the hits in $I_0$ unchanged. Every appended boundary member $i$ has rank at least $r_0$ in $J_t$, and therefore
\begin{equation*}
    h_i\{\rank(i;J_t)\}
    \leq H\{\rank(i;J_t)\}\leq H(r_0)<B_{\tau_k}\leq p_i.
\end{equation*}
Thus, $Q(J_t)=Q(I_0)\leq k-1$, contradicting the certificate for $\calM^k(t)$. This proves that exact BLOCK has only finitely many boundary replacements. 

It remains to show that the complete exact threshold eventually equals the fixed boundary floor. Let $M_*$ be the final exact boundary, with floor $b_*=\min_{j\in M_*}p_j>0$, and let $S_*\subseteq M_*$ consist of the $k-1$ indices with the largest p-values. For all sufficiently large $t$, set
\begin{equation*}
    E_t=\{j<t:j>\max M_*,\ j\geq N_q,\ p_j>q\},
    \qquad I_t=S_*\cup E_t.
\end{equation*}
Since observations with $p_j>q$ occur infinitely often after any finite cutoff, $|E_t|\to\infty$. 
Certification of $M_*$ and deletion monotonicity imply $Q(S_*)=k-1$. Appending the later indices in $E_t$ preserves these hits by prefix consistency. For each $j\in E_t$, its rank in $I_t$ is at least $k$, and $h_j\{\operatorname{rank}(j;I_t)\}\leq h_j(k)\leq q<p_j$. Thus no member of $E_t$ is a local hit in $I_t$, and $Q(I_t)=Q(S_*)=k-1$. The intersection $I_t\cup\{t\}$ contains $S_*\cup\{t\}$ and implies 
\begin{equation*}
    \beta_t(S_*\cup\{t\})
       \leq h_t(|I_t|+1)\leq H(|I_t|+1)\longrightarrow0.
\end{equation*}
Eventually this bound is below $b_*$, so the complete exact threshold equals $b_*$ at every later time. For each implementation, choose a sufficiently late finite $T$ after both its last boundary change and the time at which its allocation or admission level remains below that boundary. Then $B_t=B_\infty$, $\alpha_t=B_\infty$ and $\delta_t=\ind\{p_t\leq B_\infty\}$ for every $t\geq T$. 
\end{proof}

\subsection{Proof of Proposition~\ref{prop:power_bound}}
\label{appendix:rank_power_bound_proof}

\begin{proof}
By continuity of $G$ and independence, it holds that
\begin{equation*}
    Z_{m,x}\sim \operatorname{Binomial}\{m,G(\underline h_m)-G(x)\}.
\end{equation*}
For $t\leq m$, Proposition~\ref{prop:stabilization} gives $\alpha_t\geq h_t(t)\geq\underline h_m$. Every p-value counted by $Z_{m,x}$ is therefore rejected. If $Z_{m,x}\geq k$, a boundary has formed by time $m$, its $k$ members all have p-values at least $x$, and $B_\infty\geq B_m\geq x$. Ordinary boundary monotonicity then implies
\begin{equation*}
    \{Z_{m,x}\geq k\}\subseteq\{B_\infty\geq x\},
    \qquad F(B_\infty)\geq F(x)\ind\{Z_{m,x}\geq k\}.
\end{equation*}
Taking probabilities proves the first inequality. Taking expectations yields $E[F(B_\infty)]\geq F(x)\pr(Z_{m,x}\geq k)$. Using Theorem~\ref{thm:power} and then taking the stated suprema proves the limiting power bound. If $\underline h_m=0$, there is no admissible positive $x$, and the prescribed value zero is consistent with the bound. 
\end{proof}

\subsection{Proof of Proposition~\ref{prop:uniform_power}}
\label{appendix:uniform_power}

\begin{proof}
By Corollary~\ref{cor:k1_exact}, it suffices to consider the protected-set implementation. When $k=1$, its base level is $a_t=c_{t-|\calD(t-1)|}$, where the spending rank $t-|\calD(t-1)|$ equals one plus the number of preceding base failures. Thus the base level equals $c$ up to and including the $m_0$th p-value exceeding $c$, and is zero thereafter. Since $1-G(c)\geq\pi_0(1-c)>0$, this failure occurs almost surely in finite time. Until then, the reported testing level also equals $c$, since every previous rejection has a p-value at most $c$. Once the base level becomes zero, all subsequent rejections preserve the boundary. Therefore, $B_\infty$ is the largest p-value in $[0,c]$ observed before the $m_0$th p-value exceeding $c$, with value zero if there is none. 

Fix $x\in[0,c]$. Observations in $[0,x]$ neither count towards the $m_0$ failures nor make the boundary exceed $x$. After removing these observations, the event $\{B_\infty\leq x\}$ occurs exactly when the first $m_0$ remaining p-values all exceed $c$. The remaining observations are independent, each with the distribution of a p-value conditional on exceeding $x$. Hence
\begin{equation*}
    \pr(B_\infty\leq x)
    =\{\pr(p_t>c\mid p_t>x)\}^{m_0}
    =\left\{\frac{1-G(c)}{1-G(x)}\right\}^{m_0},
\end{equation*}
which proves \eqref{eq:uniform_boundary_law}. 

Since $F$ is continuous, $F(0)=0$ and $B_\infty\in[0,c]$, Tonelli's theorem gives
\begin{equation*}
    E\{F(B_\infty)\}
    =\int_0^c\pr(B_\infty>x)\,\mathrm dF(x).
\end{equation*}
Substituting \eqref{eq:uniform_boundary_law} and applying Theorem~\ref{thm:power} yields \eqref{eq:uniform_power}. 
\end{proof}

\subsection{Formation of the first boundary}
\label{appendix:first_boundary_rank}

Under the rank-allocation and independent mixture-model assumptions of Proposition~\ref{prop:stabilization}, consider first $k=1$. By Corollary~\ref{cor:k1_exact}, the exact and protected-set implementations coincide. Before the first rejection, $\calD(t-1)=\varnothing$, so their common testing level is $h_t(t)$. For the probability of no first rejection, independence gives
\begin{equation*}
    \pr(\tau_1>n)
    =
    \pr\left(
        \bigcap_{m=1}^n\{p_m>h_m(m)\}
    \right)
    =
    \prod_{m=1}^n\{1-G(h_m(m))\}.
\end{equation*}
Since $\{\tau_1>n\}\to\{\tau_1=\infty\}$, letting $n\to\infty$ gives $\pr(\tau_1=\infty) =\prod_{m=1}^{\infty}\{1-G(h_m(m))\}$. Since $h_m(m)\leq\alpha<1$ for $k=1$, every factor is positive. If $\sum_{m=1}^{\infty}G(h_m(m))<\infty$, the product is also positive. Thus the first boundary may never form, in which case $B_\infty=0$ and the realized limiting fraction is zero. 

For any fixed $k\geq1$, suppose that $\sum_{m=1}^{\infty}G(h_m(m))=\infty$. The independent events $\{p_m\leq h_m(m)\}$ then occur infinitely often almost surely by the Borel--Cantelli lemma. Each produces a reported rejection because $\alpha_m\geq h_m(m)$ by Proposition~\ref{prop:stabilization}, so $\tau_k<\infty$ almost surely. Since all observed p-values are positive almost surely, boundary monotonicity gives $B_\infty\geq B_{\tau_k}>0$. If additionally $F(x)>0$ for every $x>0$, then the realized limiting fraction $F(B_\infty)>0$ in \eqref{eq:realized_power_limit} almost surely.

\section{Memory-decay boundaries}\label{appendix:discount_proof}

\subsection{Proof of Proposition~\ref{prop:discount}}

\begin{proof}
For every historical rejected index $j$, $q_{j,t}=\eta q_{j,t-1}$. Multiplication by the same positive constant $\eta$ preserves the order of all historical scores, including ties. Thus, before the current observation, the old memory-decay boundary still consists of the $k$ largest historical scores. A rejection with $p_t\leq\eta B_{t-1}^\eta$ leaves that boundary unchanged, with old members retained at equality by the fixed tie rule. A rejection above this comparison level must satisfy $p_t\leq\beta_t(M_t^{\eta,+})$, so Lemma~\ref{lem:interval} certifies the updated boundary $M_t^{\eta,+}$. Exact transition certifies the first boundary, and Lemma~\ref{lem:persistence} preserves its certificate at every unchanged-boundary step. Induction therefore gives $\mathcal C_t\{\calM^{\eta,k}(t)\}=1$ whenever $R_t\geq k$. A wholly null memory-decay boundary therefore implies rejection of $\calH_0(t)$, and local validity proves the stated error control. 

For computation, the tracked sets still satisfy $\mathcal T_t\subseteq\mathcal T_{t-1}\cup\{t\}$ and have size at most $k$. The state $L_s(\ell,S)$ concerns raw p-value local hits and does not depend on the criterion used to select its mandatory subset. Hence \eqref{eq:rank_include}--\eqref{eq:rank_update} remain exact for the memory-decay tracked set, with the same operation and state bounds. 
\end{proof}

\subsection{Proof of Corollary~\ref{cor:discount_sufficient}}
\label{appendix:discount_sufficient_proof}

\begin{proof}
The base levels and protected-set updates are those of Proposition~\ref{prop:minS}, independently of the ordering used for the boundary. The local-hit argument in Appendix~\ref{appendix:protected_proof} therefore gives
\begin{equation*}
    |J\cap\calD(t)|\geq k\quad\Longrightarrow\quad\phi_J^k=1
    \qquad(J\subseteq[t]).
\end{equation*}
The first $k$ reported rejections all pass their base levels, so the first boundary is contained in the protected set. Thereafter, common rescaling preserves the historical score order. A rejection with $p_t\leq\eta B_{t-1}^\eta$ preserves the boundary. A rejection with $p_t$ above this level must satisfy $p_t\leq a_t$, so $t\in\calD(t)$ and the new rejection replaces one existing boundary member, while the retained members remain protected. Thus, induction gives $\calM^{\eta,k}(t)\subseteq\calD(t)$ whenever $R_t\geq k$. Every intersection containing the boundary has at least $k$ protected indices and rejects. The certificate and error bound follow. 

Under rank determination, every admissible support $S\subseteq\calD(t-1)$ of size $k-1$ is disjoint from $\calU(t)$. After warm-up, all such supports therefore give the same current rank $t-|\calD(t-1)|+k-1$ and allocation level, so
\begin{equation*}
    a_t
    =\alpha_t^{k,\calU(t)\cup S}
    =h_t\bigl(t-|\calD(t-1)|+k-1\bigr).
\end{equation*}
In the main phase, the boundary inclusion just proved ensures that $M_t^{\eta,+}\setminus\{t\}$ is an admissible support, establishing the single-support identity. Taking $h_t(r)=c_r$ gives the spending formula, with compatible warm-up levels bounded by $w_t\leq c_t$. 
\end{proof}

The same argument also yields $a_t\leq\beta_t(M_t^{\eta,+})$ on this implementation's attainable main-phase histories. Indeed, every hypothetical current value $u\leq a_t$ adds a protected rejection, after which the candidate set $M_t^{\eta,+}$ has $k$ protected members and is certified.

\section{Feedback-enhanced boundary control}
\label{appendix:feedback_proof}

We retain the original local-test family and the feedback convention of Section~\ref{sec:feedback}. Specifically, the sets $\calA(t)$ are nested, measurable before the current test, and contain no true nulls almost surely. We work on the probability-one event on which these properties hold at every time. 

\subsection{Error control and initialization}
\label{appendix:feedback_general_proof}

\begin{proof}[Proof of Proposition~\ref{prop:feedback}]
With the past, the candidate $M$ and $\calA(t)$ fixed, the argument of Lemma~\ref{lem:interval} applies to the retained intersections and hence the feasible set for the current p-value is a finite intersection of measurable closed lower intervals. If none remain, every $u\in[0,1]$ is feasible. Thus $\beta_t^F(M)$ is $\calF_{t-1}^F$-measurable and represents the feasible interval, with $-\infty$ for an empty feasible set. 

Suppose a boundary $M\subseteq[t-1]$ satisfies $\mathcal C_{t-1}^F(M)=1$. Take any $J$ with $M\subseteq J\subseteq[t]$ and $J\cap\calA(t)=\varnothing$, and put $I=J\cap[t-1]$. Then $M\subseteq I$, and nesting $\calA(t-1)\subseteq\calA(t)$ gives $I\cap\calA(t-1)=\varnothing$. The previous certificate therefore implies $\phi_I^k=1$, and predictability of the local tests implies $\phi_J^k=1$. If there is no such $J$, then $\mathcal C_t^F(M)=1$ by convention. An unchanged boundary therefore remains certified after the new feedback and observation. 

Exact transition certifies the first boundary. Subsequently, a rejection with $p_t\leq B_{t-1}$ preserves its members, while any rejection with $p_t>B_{t-1}$ satisfies $p_t\leq\beta_t^F(M_t^+)$ and certifies the updated boundary. Induction proves the certificate assertion. Correct feedback never excludes $\calH_0(t)$. Hence
\begin{equation*}
    \{R_{t}\geq k,\ \calM^k(t)\subseteq\calH_0(t)\}
    \subseteq\{\phi_{\calH_0(t)}^k=1\}.
\end{equation*}
If $|\calH_0(t)|<k$, then both events are empty. Otherwise, local validity bounds the probability of the event on the right by $\alpha$. 

For the threshold comparison, at a fixed pre-test history and candidate $M$, the feedback certificate imposes a subset of the ordinary certificate's constraints. Every ordinary feasible value is therefore feedback-feasible. Taking suprema gives $\beta_t^F(M)\geq\beta_t(M)$, including the empty-constraint and empty-feasible-set cases. 
\end{proof}

\noindent\textit{Feedback-aware initialization.}
As in ordinary BLOCK, the general exact feedback procedure requires only that the warm-up levels $w_t\in[0,1]$ be measurable before the current test. The sufficient implementations additionally require compatibility with the local allocations. 

For example, under the common spending, the available feedback can be incorporated by setting the testing levels as 
\begin{equation*}
    w_t=c_{1+|[t-1]\setminus\calA(t)|}=c_{t-|\calA(t)|}.
    \label{eq:feedback_warmup_default}
\end{equation*}
These levels are measurable before the current test, and monotonicity of the spending sequence gives $w_t\geq c_t$. They also define a $k$-FWER-controlling online rule when used on their own. To see this, let $j_m$ be the index of the $m$th true null in a fixed truth configuration. Correct feedback retains all its $m-1$ true-null predecessors, so
\begin{equation*}
    1+|[j_m-1]\setminus\calA(j_m)|\geq m,
    \qquad w_{j_m}\leq c_m.
\end{equation*}
Thus, rejecting the $m$th true null requires $p_{j_m}\leq w_{j_m}\leq c_m$. For any finite horizon $T$, marginal validity of the null p-values therefore gives
\begin{equation*}
    E\{V_w(T)\}
    \leq\sum_{m:j_m\leq T}\pr(p_{j_m}\leq c_m)
    \leq\sum_{m\geq1}c_m
    \leq k\alpha,
\end{equation*}
where $V_w(T)$ is the number of false rejections under this rule. Markov's inequality yields $\pr\{V_w(T)\geq k\}\leq\alpha$. Since $V_w(T)$ is nondecreasing in $T$, letting $T\to\infty$ establishes $k$-FWER control over the entire stream.

The same conclusion holds for any pre-test measurable levels $\widetilde w_t\leq c_{t-|\calA(t)|}$, including when the rule is stopped at the end of warm-up. This is because every false rejection of $j_m$ still requires $p_{j_m}\leq c_m$ and hence the same expectation bound applies.

\subsection{Exact admission and rank-based recomputation}
\label{appendix:feedback_exact}

We first characterize the exact feedback admission level using historical local-hit counts over retained intersections. Under rank-based allocations, we then derive a dynamic programming recursion that recomputes this level from the retained history without enumerating all intersections. 

\noindent\textit{Historical-hit characterization.}
Consider the local tests in \eqref{eq:alpha_allocation_test} with prespecified allocations satisfying prefix consistency \eqref{eq:allocation_prefix}, and use the counts from Appendix~\ref{appendix:count_threshold}. Set $\mathcal V(t)=[t]\setminus\calA(t)$ and consider a predictable candidate $M$ of size $k$ containing $t$. If $M\cap\calA(t)\ne\varnothing$, then $\beta_t^F(M)=1$. Otherwise, only intersections $M\subseteq J\subseteq\mathcal V(t)$ remain, with historical counts $Q_{t-1}(J)=Q(J\setminus\{t\})$. 

\begin{lemma}[Exact count threshold]
\label{lem:feedback_count}
If $M\cap\calA(t)=\varnothing$, then
\begin{equation}
    \beta_t^F(M)=
    \begin{cases}
        -\infty,
        &\displaystyle\min_{M\subseteq J\subseteq\mathcal V(t)}Q_{t-1}(J)\leq k-2,\\[2mm]
        \displaystyle\min_{\substack{M\subseteq J\subseteq\mathcal V(t)\\Q_{t-1}(J)=k-1}}
            \alpha_t^{k,J},
        &\text{otherwise}.
    \end{cases}
    \label{eq:feedback_count_level}
\end{equation}
The minimum in the second branch is taken over a nonempty set. 
\end{lemma}

\begin{proof}
Apply the proof of Lemma~\ref{lem:count_beta} with the historical sets restricted to $[t-1]\setminus\calA(t)$. A count below $k-1$ makes admission infeasible, a count above $k-1$ imposes no current constraint, and a count equal to $k-1$ requires the displayed current allocation. In the feasible case, $Q_{t-1}(M)\geq k-1$. Since $M\setminus\{t\}$ has exactly $k-1$ members, equality holds, so $J=M$ belongs to the indexing set in the second branch, making the minimum nonempty. 
\end{proof}

\noindent\textit{Rank representation.}
To evaluate \eqref{eq:feedback_count_level} under the rank structure \eqref{eq:rank_allocation}, assume each $h_j$ is nonincreasing in rank and define the pre-test state
\begin{equation}
    L_t^F(\ell,S)
    =\max\{|I|:S\subseteq I\subseteq[t-1]\setminus\calA(t),\ Q(I)\leq\ell\},
    \quad \ell=0,\ldots,k-1,
    \label{eq:feedback_rank_state}
\end{equation}
with $\max\varnothing=-\infty$. The state uses the feedback available before test $\mathbb H_t$ and ranges over retained historical indices. For $M=S\cup\{t\}$ disjoint from $\calA(t)$, where $|S|=k-1$, write $r_\ell=L_t^F(\ell,S)$. Then
\begin{equation}
    \beta_t^F(M)=
    \begin{cases}
        -\infty,&k>1\text{ and }r_{k-2}>-\infty,\\
        h_t(r_{k-1}+1),&\text{otherwise}.
    \end{cases}
    \label{eq:feedback_rank_beta}
\end{equation}
Indeed, a finite $r_{k-2}$ witnesses infeasibility. Otherwise, all feasible historical intersections in $L_t^F(k-1,S)$ have exactly $k-1$ hits. Their current levels are $h_t(|I|+1)$, so monotonicity of $h_t$ implies that the largest cardinality gives the smallest current level. The set $I=S$ guarantees $r_{k-1}>-\infty$. Setting $h_t(r)=c_r$ gives the common spending case. 

\noindent\textit{Rebuilding for a fixed candidate.}
Feedback excludes a newly verified index from every admissible intersection. In Appendix~\ref{appendix:rank_proof}, removing an index from the tracked boundary only makes it optional, so the stored maxima still range over intersections containing that index. However, these maxima do not in general determine the largest feasible sizes after the index is excluded. Nor can the new maxima simply be obtained by subtracting one, since deletion can change the ranks and hit indicators of later members. We therefore need to recompute the states over the retained history. 

For a fixed required set $S$, we evaluate \eqref{eq:feedback_rank_state} by scanning the retained indices in increasing order, without enumerating historical intersections. Write these indices as $j_1<\cdots<j_{n_t}$, where $n_t=|[t-1]\setminus\calA(t)|$. Let $\mathcal J_0=\varnothing$ and $\mathcal J_q=\{j_1,\ldots,j_q\}$, and define
\begin{equation*}
    D_q(\ell)
    =\max\{|I|:S\cap \mathcal J_q\subseteq I\subseteq \mathcal J_q,\ Q(I)\leq\ell\},
    \qquad 0\leq\ell\leq k-1,
\end{equation*}
with an empty maximum equal to $-\infty$. Initialize $D_0(\ell)=0$, and use the conventions $D_q(-1)=-\infty$ and $-\infty+1=-\infty$. 

At step $q\in[n_t]$, an intersection either omits or includes $j_q$. Omission is allowed only when $j_q\notin S$. For inclusion, prefix consistency preserves all historical hit indicators, so the hit count increases by either zero or one. We first compute the largest feasible size $N_q(\ell)$ when $j_q$ is included as a nonhit, then the largest feasible size $K_q(\ell)$ when it is included with either hit status. 

For a nonhit extension, the predecessor may use the full budget $\ell$. If a feasible predecessor of size $r$ permits this extension, then $r\leq D_{q-1}(\ell)$ and rank monotonicity gives $h_{j_q}(D_{q-1}(\ell)+1)\leq h_{j_q}(r+1)<p_{j_q}$. Thus, whenever any predecessor permits a nonhit, a largest feasible predecessor does too. Consequently,
\begin{equation*}
    N_q(\ell)
    =\begin{cases}
        D_{q-1}(\ell)+1,
        &D_{q-1}(\ell)>-\infty\text{ and }
          p_{j_q}>h_{j_q}(D_{q-1}(\ell)+1),\\
        -\infty,&\text{otherwise}.
    \end{cases}
\end{equation*}

Inclusion as a hit requires a predecessor with at most $\ell-1$ hits, giving the size bound $D_{q-1}(\ell-1)+1$. This candidate size is attainable as a feasible inclusion whenever the predecessor state is available since appending $j_q$ adds at most one hit, whether or not it actually hits. Combining this candidate with the nonhit optimum gives
\begin{equation*}
    K_q(\ell)=\max\{D_{q-1}(\ell-1)+1,N_q(\ell)\}.
\end{equation*}

Finally, if $j_q\in S$, inclusion is mandatory and the optimum is $K_q(\ell)$. Otherwise, $S\cap \mathcal J_q=S\cap \mathcal J_{q-1}$, so omitting $j_q$ leaves the previous optimization problem unchanged and gives maximal size $D_{q-1}(\ell)$. Comparing omission with inclusion yields
\begin{equation*}
    D_q(\ell)
    =\begin{cases}
        K_q(\ell),&j_q\in S,\\
        \max\{D_{q-1}(\ell),K_q(\ell)\},&j_q\notin S.
    \end{cases}
    \label{eq:feedback_rank_rebuild}
\end{equation*}
Each step updates all hit budgets from the previous array before replacing it. After all retained indices have been processed, $D_{n_t}(\ell)=L_t^F(\ell,S)$, and \eqref{eq:feedback_rank_beta} gives the admission level. 

Unlike the ordinary streaming implementation, which updates its compressed states without retaining the full history, the feedback implementation needs the remaining historical observations to rebuild its states after exclusions. It therefore retains their p-values and original indices, requiring $O(n_t)$ records in addition to the $O(k)$ auxiliary state entries used by the recursion, apart from output and allocation parameters. Given ordered access to these records and constant-time membership checks and evaluations of $h_j$, each query updates $k$ hit budgets per retained observation, giving a total cost of $O\{k(n_t+1)\}$ operations. 

\begin{remark}[Feedback-indexed spending]
\label{remark:feedback_indexed_spending}
For common spending, a feedback-aware local-test representation uses
\begin{equation*}
    r_F(j;J)=1+|\{i\in J:i<j,\ i\notin\calA(j)\}|,
    \qquad \alpha_j^{F,k,J}=c_{r_F(j;J)}.
\end{equation*}
These allocations are prefix-consistent. Under $\bbH_J$, correct feedback never verifies a member of $J$ as an alternative, so the local test reduces to ordinary rank spending and is level $\alpha$. If $J$ is retained at time $t$, nesting gives $J\cap\calA(j)=\varnothing$ for every $j\in J$, and hence
\begin{equation*}
    r_F(j;J)=\rank(j;J),\qquad
    \alpha_j^{F,k,J}=c_{\rank(j;J)}.
\end{equation*}
Hence the two families agree on every retained intersection, including under every hypothetical current-p-value replacement. Candidates meeting $\calA(t)$ have certificate one under either family. Therefore, ordinary rank spending and feedback-indexed spending yield identical feedback-restricted certificates and admission levels, and hence identical exact procedures when initialized with the same warm-up levels. 
\end{remark}

\subsection{A protected-set sufficient implementation}
\label{appendix:feedback_protected}

Assume that the prespecified allocation tests are level $\alpha$ and satisfy \eqref{eq:allocation_prefix} and \eqref{eq:deletion_monotonicity}, with the conventions for short sets in Appendix~\ref{appendix:local_properties}. Start with $\calD(0)=\calR(0)=\varnothing$. Before testing at time $t$, put 
\begin{equation*}
    \mathcal D^F(t)=\calD(t-1)\setminus\calA(t),\quad
    \calU^{F}(t)=\mathcal V(t)\setminus\calD(t-1),
\label{eq:feedback_active_protected}
\end{equation*}
where $\mathcal V(t)=[t]\setminus\calA(t)$. Choose $\calF_{t-1}^F$-measurable warm-up levels satisfying
\begin{equation}
    0\leq w_t\leq\alpha_t^{k,\mathcal V(t)}
    \qquad\text{when }R_{t-1}<k-1,
    \label{eq:feedback_protected_warmup}
\end{equation}
and define
\begin{equation}
    a_t^{F,D}=
    \begin{cases}
        w_t,&R_{t-1}<k-1,\\[1mm]
        \displaystyle\min_{\substack{S\subseteq \mathcal D^F(t)\\|S|=\min\{k-1,|\mathcal D^F(t)|\}}}
            \alpha_t^{k,\calU^{F}(t)\cup S},&R_{t-1}\geq k-1.
    \end{cases}
    \label{eq:feedback_protected_base}
\end{equation}
The minimum always has at least one support. When $\min\{k-1,|\mathcal D^F(t)|\}=0$, its sole support is empty. If feedback leaves $|\mathcal D^F(t)|<k-1$ after the initial warm-up, the support is $\mathcal D^F(t)$ itself and the base level is $\alpha_t^{k,\mathcal V(t)}$. Use testing level 
\begin{equation}
    \alpha_t^{F,D}=
    \begin{cases}
        a_t^{F,D},&R_{t-1}<k,\\
        \max\{B_{t-1},a_t^{F,D}\},&R_{t-1}\geq k,
    \end{cases}
    \label{eq:feedback_protected_level}
\end{equation}
and update $\calD(t)=\calD(t-1)\cup\{t:p_t\leq a_t^{F,D}\}$ and $\calR(t)=\calR(t-1)\cup\{t:p_t\leq \alpha_t^{F,D}\}$. Note that a verified alternative member of $\calD(t)$ remains a recorded base rejection but is excluded from future support pools by $\calA(t)$. 

\begin{proposition}[Protected-set feedback implementation]
\label{prop:feedback_protected}
Under the stated local-test, allocation, initialization and feedback conditions, the procedure \eqref{eq:feedback_protected_base}--\eqref{eq:feedback_protected_level} satisfies
\begin{equation}
    J\subseteq[t]\setminus\calA(t),\quad |J\cap\calD(t)|\geq k
    \quad\Longrightarrow\quad\phi_J^k=1.
    \label{eq:feedback_protected_certificate}
\end{equation}
Consequently, every $k$-element subset of $\calD(t)$ has feedback certificate one, $\calD(t)$ controls $k$-FWER at level $\alpha$, and the reported boundary satisfies $\calM^k(t)\subseteq\calD(t)$ and $\mathcal C_t^{F}(\calM^k(t))=1$ whenever $R_{t}\geq k$. In particular, $\kbFDR(t)\leq\alpha$ for every $t$. On attainable main-phase histories, $a_t^{F,D}\leq\beta_t^F(M_t^+)$. 
\end{proposition}

\begin{proof}
The base level $a_t^{F,D}$ is pre-test measurable, since it is a finite minimum of pre-test measurable allocations over supports determined by $\calD(t-1)$ and $\calA(t)$.

We prove the stronger statement that, for every $J\subseteq[t]\setminus\calA(t)$, its first $\min\{k,|J\cap\calD(t)|\}$ protected indices are local hits in $J$. Fix such a $J$, take any of the first $\min\{k,|J\cap\calD(t)|\}$ protected indices $i\in J$, and define $J_i=J\cap[i]$. Since $\calA(i)\subseteq\calA(t)$, the set $J_i$ avoids $\calA(i)$ and hence satisfies $J_i\subseteq\mathcal V(i)$. If $i$ is a warm-up rejection, warm-up compatibility, deletion monotonicity and prefix consistency give 
\begin{equation*}
    p_i\leq w_i
       \leq\alpha_i^{k,\mathcal V(i)}
       \leq\alpha_i^{k,J_i}
       =\alpha_i^{k,J}.
\end{equation*}
Now let $i$ be a non-warm-up member among these first protected indices, and let $T_i=J_i\cap\calD(i-1)$ be its protected predecessors in $J$. Because $i$ is among the first $k$ protected indices in $J$, we have $|T_i|\leq k-1$. Moreover, $J_i$ avoids $\calA(i)$, so $T_i\subseteq\mathcal D^F(i)$. Therefore, $|T_i|\leq\min\{k-1,|\mathcal D^F(i)|\}$. We may thus extend $T_i$ to an eligible support $S_i\subseteq\mathcal D^F(i)$ of size $\min\{k-1,|\mathcal D^F(i)|\}$. Every member of $J_i$ outside $\calD(i-1)$ belongs to $\calU^F(i)$, while its protected predecessors belong to $T_i\subseteq S_i$. Hence $J_i\subseteq\calU^F(i)\cup S_i$. Since $i$ is protected, taking $S_i$ in the support minimum and applying deletion monotonicity and prefix consistency yields
\begin{equation*}
    p_i\leq a_i^{F,D}
       \leq\alpha_i^{k,\calU^F(i)\cup S_i}
       \leq\alpha_i^{k,J_i}
       =\alpha_i^{k,J}.
\end{equation*}
Together with the warm-up argument, this proves the stronger statement. In particular, every retained intersection containing at least $k$ protected indices has at least $k$ local hits, proving \eqref{eq:feedback_protected_certificate}. 

Consider any $k$-element subset $M\subseteq\calD(t)$. If $M\cap\calA(t)\ne\varnothing$, its feedback certificate equals one by convention. Otherwise, every retained superset of $M$ contains $k$ protected indices and is rejected by \eqref{eq:feedback_protected_certificate}. Thus every such $M$ has feedback certificate one. Correct feedback ensures that $\calH_0(t)$ avoids $\calA(t)$, so \eqref{eq:feedback_protected_certificate} also gives
\begin{equation*}
    \{|\calD(t)\cap\calH_0(t)|\geq k\}
    \subseteq
    \{\phi_{\calH_0(t)}^k=1\}.
\end{equation*}
Local validity therefore proves $k$-FWER control of $\calD(t)$. 

Reported and protected decisions coincide through transition, so the first reported boundary consists of protected rejections. Thereafter, a boundary-preserving rejection leaves its members unchanged. A rejection that changes the boundary satisfies $p_t>B_{t-1}$ and must therefore satisfy $p_t\leq a_t^{F,D}$, so its new member is protected. Induction gives $\calM^k(t)\subseteq\calD(t)$ whenever $R_t\geq k$, and the preceding certificate argument gives $\mathcal C_t^F(\calM^k(t))=1$. An all-null reported boundary contains $k$ protected true nulls, so the $k$-FWER bound for $\calD(t)$ implies $\kbFDR(t)\leq\alpha$. 

For the threshold comparison, fix an attainable main-phase history. If $M_t^+\cap\calA(t)\ne\varnothing$, then $\beta_t^F(M_t^+)=1\geq a_t^{F,D}$. Otherwise, keep the past and pre-test feedback fixed and replace $p_t$ by any $u\in[0,a_t^{F,D}]$. The current index joins the protected set, and the $k-1$ historical members of $M_t^+$ already belong to $\calD(t-1)$. Under this continuation, every retained intersection containing $M_t^+$ has at least $k$ protected indices and is rejected by the local-hit argument above. Hence $[0,a_t^{F,D}]$ is feasible, proving $a_t^{F,D}\leq\beta_t^F(M_t^+)$. 
\end{proof}

\noindent\textit{Rank and spending simplifications.}
Put $n_t=|[t-1]\setminus\calA(t)|$ as in the main text, and $d_t=|\mathcal D^F(t)|$. All supports in \eqref{eq:feedback_protected_base} have size $\min\{k-1,d_t\}$ and are disjoint from $\calU^{F}(t)$, whose size is $1+n_t-d_t$. Under \eqref{eq:rank_allocation}, the base level after the initial warm-up is therefore
\begin{equation}
    a_t^{F,D}
    =h_t\{1+n_t-d_t+\min(k-1,d_t)\}.
    \label{eq:feedback_protected_rank}
\end{equation}
If the main-phase candidate avoids $\calA(t)$, the set $M_t^+\setminus\{t\}$ containing $k-1$ historical members is an eligible support and the level equals $\alpha_t^{k,\calU^{F}(t)\cup M_t^+}$. 

For the common allocation in \eqref{eq:spending_allocation}, take $h_t(r)=c_r$ and $0\leq w_t\leq c_{n_t+1}$. This is precisely the protected-count example denoted by $a_t^{F,\mathrm{sp}}$ in the main paper:
\begin{equation}
    a_t^{F,\mathrm{sp}}=
    \begin{cases}
        w_t,&R_{t-1}<k-1,\\
        c_{1+n_t-d_t+\min\{k-1,d_t\}},&R_{t-1}\geq k-1.
    \end{cases}
    \label{eq:feedback_protected_spending}
\end{equation}
Combine the base levels in \eqref{eq:feedback_protected_spending} with \eqref{eq:feedback_protected_level} for the complete level and the protected-set update. After the initial warm-up, feedback can reduce $d_t$ below $k-1$. The minimum in \eqref{eq:feedback_protected_spending} adjusts the support size without restarting warm-up. At transition, $d_t\leq k-1$ and the base level is $c_{n_t+1}$. For implementation, a new protected rejection increments the protected count, while a newly verified alternative decreases it only if it previously passed its base level.

\subsection{Feedback with memory decay}
\label{appendix:feedback_decay}

\begin{proof}[Proof of Proposition~\ref{prop:discount_feedback}]
At transition, the $k$ reported indices form the first boundary, which is certified by exact feedback admission. Subsequently, common positive rescaling preserves the order of all historical scores. A nonrejection or a rejection with $p_t\leq\eta B_{t-1}^\eta$ leaves the memory-decay boundary unchanged, and the persistence argument in Appendix~\ref{appendix:feedback_general_proof} preserves its feedback certificate. A rejection above this level satisfies $p_t\leq\beta_t^F(M_t^{\eta,+})$ and certifies the new boundary. Induction yields the certificate at every time. Since correct feedback retains the true-null intersection, the same event containment gives $\decaykbFDR(t)\leq\alpha$. 
\end{proof}

For a sufficient version of the combined extension, use the protected-set construction of Appendix~\ref{appendix:feedback_protected}. To be concrete, compute $a_t^{F,D}$ by \eqref{eq:feedback_protected_base}, use the initialization bound \eqref{eq:feedback_protected_warmup}, and set
\begin{equation}
    \alpha_t^{F,\eta,D}=
    \begin{cases}
        a_t^{F,D},&R_{t-1}<k,\\
        \max\{\eta B_{t-1}^\eta,a_t^{F,D}\},&R_{t-1}\geq k.
    \end{cases}
    \label{eq:feedback_decay_sufficient}
\end{equation}
Update $\calD(t)$ only when $p_t\leq a_t^{F,D}$ and update $\calR(t)$ using \eqref{eq:feedback_decay_sufficient}. The restricted-intersection invariant \eqref{eq:feedback_protected_certificate} depends only on these base levels and their local-hit updates, not on the boundary comparison term. It therefore continues to hold. The initial boundary is certified to be protected, and every later entrant must satisfy
\begin{equation*}
    \eta B_{t-1}^\eta<p_t\leq
      \max\{\eta B_{t-1}^\eta,a_t^{F,D}\},
\end{equation*}
which implies $p_t\leq a_t^{F,D}$. Hence $\calM^{\eta,k}(t)\subseteq\calD(t)$ whenever $R_t\geq k$. If the selected boundary intersects $\calA(t)$, its feedback certificate is one by convention. Otherwise, every retained intersection containing it has at least $k$ protected indices and rejects by \eqref{eq:feedback_protected_certificate}. This proves
\begin{equation*}
    \mathcal C_t^F\{\calM^{\eta,k}(t)\}=1,
    \qquad\decaykbFDR(t)\leq\alpha.
\end{equation*}
The same hypothetical-current-value argument as in Proposition~\ref{prop:feedback_protected} gives $a_t^{F,D}\leq\beta_t^F(M_t^{\eta,+})$ on this implementation's main-phase histories.

The rank formula \eqref{eq:feedback_protected_rank} and its common spending specialization remain valid. When $M_t^{\eta,+}$ avoids $\calA(t)$, $M_t^{\eta,+}\setminus\{t\}$ is an eligible support, giving the corresponding single-support expression. Exact admission uses the restricted rank states in Appendix~\ref{appendix:feedback_exact}, with the required historical set taken from the memory-decay candidate.

\section{E-value extensions}
\label{appendix:testing_via_e-values}

Let $e_t$ be a finite nonnegative e-value satisfying $E(e_t)\leq1$ under $\bbH_t$. Define its weakness value by $v_t=1/e_t$, with $v_t=\infty$ when $e_t=0$. For a testing level $a\in(0,1]$, the comparisons $e_t\geq1/a$ and $v_t\leq a$ are equivalent. Levels $a=0$ and $a=-\infty$ disable rejection since an observed e-value has strictly positive or infinite weakness. 

\noindent\textit{Boundary and replacement candidate.}
Let $i_t^{e,(r)}$ be the $r$th largest weakness among the reported rejections in $\calR(t)$, with ties favouring smaller indices. When $R_t\geq k$, define the boundary $\calM^{e,k}(t)$ as indices of the $k$ largest weakness values, equivalently the $k$ smallest rejected e-values: 
\begin{equation*}
    \calM^{e,k}(t)
    =\{i_t^{e,(1)},\ldots,i_t^{e,(k)}\}. 
\end{equation*}
Our objective is to control the online $k$-bFDR with respect to this boundary set. Let $B_t^e$ be the smallest weakness value on this boundary and $M_t^{e,+}$ be its one-member replacement candidate: 
\begin{equation*}
    B_t^e
    =\min_{j\in\calM^{e,k}(t)}v_j
      =v_{i_t^{e,(k)}},\quad
    M_t^{e,+}
    =\bigl(\calM^{e,k}(t-1)\setminus\{i_{t-1}^{e,(k)}\}\bigr)\cup\{t\}.
\end{equation*}
A new rejection with $v_t\leq B_{t-1}^e$ preserves the boundary, while one with $v_t>B_{t-1}^e$ replaces its outgoing member and produces $M_t^{e,+}$. 

\noindent\textit{Local tests and admission.}
Take prespecified allocations $\alpha_j^{k,J}\in[0,1]$ satisfying \eqref{eq:alpha_allocation_sum}, with allocations on short prefixes defined as in Section~\ref{sec:computation}. Use the local tests
\begin{equation}
    \phi_J^{e,k}
    =\ind\left\{\sum_{j\in J}
         \ind\{\alpha_j^{k,J}e_j\geq1\}\geq k\right\}.
    \label{eq:e_local}
\end{equation}
For a size $k$ set $M\subseteq[t]$, the corresponding boundary certificate is
\begin{equation*}
    \mathcal C_t^e(M)
    =\min_{M\subseteq J\subseteq[t]}\phi_{J}^{e,k}.
\end{equation*}
Suppose $t\in M$ and $M\setminus\{t\}$ is determined before observing $e_t$. Holding the past fixed, let $\phi_J^{e,k,(u)}$ denote the local decision with the current hit indicator replaced by $\ind\{u\leq\alpha_t^{k,J}\}$, for $u\in[0,1]$. Set 
\begin{equation*}
    \beta_t^e(M)
    =\sup\{u\in[0,1]:
       \phi_{J}^{e,k,(u)}=1
       \text{ for every }M\subseteq J\subseteq[t]\},
    \qquad \sup\varnothing=-\infty.
\end{equation*}
For $u>0$, this is equivalent to setting $e_t=1/u$. At $u=0$, it defines a formal endpoint, which allows a nonempty feasible set to be a closed interval. 

\begin{proposition}[E-value BLOCK]\label{prop:evalues}
Suppose the allocations in \eqref{eq:e_local} satisfy prefix consistency. Starting from $\calR(0)=\varnothing$, apply the three-phase rule
\begin{equation*}
    \alpha_t^{e,\operatorname{BLOCK}}
    =
    \begin{cases}
        w_t,&R_{t-1}<k-1,\\
        \beta_t^e(\calR(t-1)\cup\{t\}),&R_{t-1}=k-1,\\
        \max\{B_{t-1}^e,\beta_t^e(M_t^{e,+})\},&R_{t-1}\geq k,
    \end{cases}
\label{eq:e_block}
\end{equation*}
and the decision $\delta_t=\ind\{v_t\leq\alpha_t^{e,\operatorname{BLOCK}}\}$, where the warm-up level $w_t\in[0,1]$ is measurable before observing $e_t$. The procedure is online and satisfies
\begin{equation*}
    \pr\{\exists\,t\geq1:\calM^{e,k}(t)\subseteq\calH_0(t)\}\leq\alpha.
\end{equation*}
In particular, $\kbFDR(t)\leq\alpha$ for every $t$. 
\end{proposition}

\begin{proof}
For every deterministic $a\in[0,1]$, the pointwise bound $\ind\{ae_j\geq1\}\leq ae_j$ holds. Under $\bbH_J$, Markov's inequality and the allocation budget therefore give
\begin{equation*}
    \pr(\phi_{J}^{e,k}=1)\leq\frac1k\sum_{j\in J}\pr(\alpha_j^{k,J}e_j\geq1)
    \leq\frac1k\sum_{j\in J}\alpha_j^{k,J}E(e_j)
    \leq\frac1k\sum_{j\in J}\alpha_j^{k,J}
    \leq\alpha.
\end{equation*}
Tonelli's theorem justifies the same calculation for infinite $J$. Prefix consistency preserves historical hits when later indices are appended. With the past fixed, each local decision is determined by its historical count and the current comparison $u\leq\alpha_t^{k,J}$. Lemma~\ref{lem:interval} therefore gives the closed-interval representation and pre-test measurability of $\beta_t^e(M)$. 

Warm-up and transition reject only weaknesses at most one. The same remains true in the main phase, since both the boundary level and the admission level are at most one. Thus every actual rejection has $v_t\leq1$ and lies in the range covered by the admission definition. Exact transition certifies the first boundary, and the boundary-certificate induction used for Theorem~\ref{thm:block} applies to subsequent updates. Consequently, $\mathcal C_t^e(\calM^{e,k}(t))=1$ whenever $R_t\geq k$. An entirely null boundary then implies $\phi_{\calH_0(t)}^{e,k}=1$, whose probability is bounded by the local validity established above. Furthermore, predictability makes the events $\{\phi_{\calH_0(t)}^{e,k}=1\}$ increasing in $t$. The argument in the proof of Theorem~\ref{thm:block} then establishes the stated guarantee. 
\end{proof}

\noindent\textit{Sufficient e-value implementations.}
Under deletion monotonicity and compatible warm-up levels, the protected-set construction of Proposition~\ref{prop:minS} applies with $v_j$ in place of $p_j$ and protected set $\calD(t)=\{j\leq t:v_j\leq a_j\}$. Its local-hit proof uses only comparisons with local allocations and preservation of historical hits. Under the rank structure, the single-support identity remains valid with this protected set. Taking $h_t(r)=c_r$ gives the common spending implementation. 

\noindent\textit{Exact implementation under rank structure.}
Under the rank and evaluation assumptions of Theorem~\ref{thm:rank_dp}, the dynamic program uses only ranks, counts, and comparisons with levels in $[0,1]$. Therefore, the exact recursion that applies with $v_j$ in place of $p_j$ remains valid, requiring $O(k2^k)$ operations per observation and $O(k2^k)$ state entries. 

\noindent\textit{Memory decay.}
For $\eta\in(0,1]$, assign each reported discovery the score $q_{j,t}^e=\eta^{t-j}v_j$. Let $\calM^{e,\eta,k}(t)$ contain the $k$ largest scores, with ties resolved as before, and define
\begin{equation*}
    B_t^{e,\eta}
    =\min_{j\in\calM^{e,\eta,k}(t)}q_{j,t}^e.
\end{equation*}
Let $M_t^{e,\eta,+}$ be the candidate obtained from $\calM^{e,\eta,k}(t-1)$ by removing the member with the smallest score and adding $t$. The exact main-phase level is
\begin{equation*}
    \alpha_t^{e,\eta}
    =\max\{\eta B_{t-1}^{e,\eta},\beta_t^e(M_t^{e,\eta,+})\}.
\end{equation*}
The local tests continue to use the original e-values. Since all historical scores undergo the same rescaling, Proposition~\ref{prop:discount} gives control of the corresponding memory-decay boundary error. The sufficient implementation uses the same protected-set base level in place of $\beta_t^e(M_t^{e,\eta,+})$, as in Corollary~\ref{cor:discount_sufficient}. The exact rank recursion also applies with the same complexity stated above. 

\noindent\textit{Feedback.}
Under the feedback assumptions of Section~\ref{sec:feedback}, retain the original e-local tests and restrict the certificate to intersections avoiding $\calA(t)$. Denote the resulting admission level by $\beta_t^{e,F}$. Replacing $\beta_t^e$ by $\beta_t^{e,F}$ in the ordinary or memory-decay rule gives the corresponding exact feedback procedure. Correct feedback retains the true-null intersection, so the arguments of Propositions~\ref{prop:feedback} and~\ref{prop:discount_feedback} establish their respective boundary-error guarantees. The protected-set feedback construction of Proposition~\ref{prop:feedback_protected}, including its rank and common spending formulas, applies with $v_j$ in place of $p_j$ under either boundary ordering. Exact admission is evaluated by the retained-history recomputation in Appendix~\ref{appendix:feedback_exact}, with the same substitution.

\section{Additional numerical results}
\label{appendix:additional_numerical}
\subsection{Choice of spending sequence}
\label{appendix:gamma_sequence}

\begingroup

Whereas Section~\ref{sec:simu} illustrates threshold formation for the sufficient and exact implementations on a single stream, we here further compare their empirical $k$-bFDR, power, and computation time for $k\in\{1,2\}$ across 1000 dependent Gaussian streams with $\pi_1=0.3$, $\mu_c=3$, $\rho=0.5$, $L=20$, $T=1000$, and $\alpha=0.1$. The nine spending sequences include the LORD allocation $\gamma_m^{\rm LORD}=C_{\rm L}\log(m\vee2)/(m\exp\{\sqrt{\log m}\})$ with $C_{\rm L}=0.07720838$ \citep{ramdas2017online}, and the following polynomial and uniform allocations: 
\begin{equation*}
\begin{split}
    \gamma_m^{(q)}
    &=\frac{m^{-q}}{Z(q,1)},
    \qquad q\in\{1.1,2,5\},\\
    \gamma_m^{[m_0]}
    &=\frac{1}{m_0}\ind\{m\leq m_0\},
    \qquad m_0\in\{50,100,200,500,1000\}.
\end{split}
\end{equation*}
All sequences have total mass at most one. Table~\ref{tab:suff_exact_allocations_full} reports $k$-bFDR, power and average single-threaded computation time per stream. Both implementations keep empirical $k$-bFDR below the nominal level throughout; exact computation gives identical power for $k=1$ and only small gains for some allocations at $k=2$, at a higher computational cost.
\par
\endgroup

\begin{table}[htbp]

\caption{Complete comparison of the sufficient and exact implementations of BLOCK under all nine spending allocations.}
\label{tab:suff_exact_allocations_full}
\centering
\small
\setlength{\tabcolsep}{4pt}
\renewcommand{\arraystretch}{1.05}
\begin{tabular*}{\textwidth}{@{\extracolsep{\fill}}clrrrrrr@{}}
\toprule
& & \multicolumn{3}{c}{Sufficient} & \multicolumn{3}{c}{Exact $\beta_t$} \\
\cmidrule(lr){3-5}\cmidrule(lr){6-8}
$k$ & Allocation & $k$-bFDR & Power & Time (ms) & $k$-bFDR & Power & Time (ms) \\
\midrule
1 & $\gamma^{\rm LORD}$ & 0.0100 & 0.3061 & 1.096 & 0.0100 & 0.3061 & 2.627 \\
 & $\gamma^{(1.1)}$ & 0.0180 & 0.3792 & 1.099 & 0.0180 & 0.3792 & 2.629 \\
 & $\gamma^{(2)}$ & 0.0680 & 0.4500 & 1.098 & 0.0680 & 0.4500 & 2.631 \\
 & $\gamma^{(5)}$ & 0.0960 & 0.2822 & 0.912 & 0.0960 & 0.2822 & 2.210 \\
 & $\gamma^{[50]}$ & 0.0260 & 0.4994 & 1.104 & 0.0260 & 0.4994 & 2.635 \\
 & $\gamma^{[100]}$ & 0.0220 & 0.4390 & 1.101 & 0.0220 & 0.4390 & 2.630 \\
 & $\gamma^{[200]}$ & 0.0120 & 0.3751 & 1.100 & 0.0120 & 0.3751 & 2.632 \\
 & $\gamma^{[500]}$ & 0.0040 & 0.2922 & 1.099 & 0.0040 & 0.2922 & 2.627 \\
 & $\gamma^{[1000]}$ & 0.0060 & 0.2370 & 1.097 & 0.0060 & 0.2370 & 2.625 \\
\addlinespace[4pt]
2 & $\gamma^{\rm LORD}$ & 0.0000 & 0.2850 & 1.195 & 0.0000 & 0.2850 & 4.713 \\
 & $\gamma^{(1.1)}$ & 0.0000 & 0.3533 & 1.197 & 0.0000 & 0.3534 & 4.723 \\
 & $\gamma^{(2)}$ & 0.0110 & 0.3372 & 1.195 & 0.0110 & 0.3379 & 4.724 \\
 & $\gamma^{(5)}$ & 0.0030 & 0.0656 & 0.816 & 0.0030 & 0.0665 & 3.055 \\
 & $\gamma^{[50]}$ & 0.0060 & 0.5376 & 1.202 & 0.0060 & 0.5376 & 4.733 \\
 & $\gamma^{[100]}$ & 0.0010 & 0.4994 & 1.200 & 0.0010 & 0.4994 & 4.730 \\
 & $\gamma^{[200]}$ & 0.0000 & 0.4430 & 1.199 & 0.0000 & 0.4430 & 4.719 \\
 & $\gamma^{[500]}$ & 0.0000 & 0.3573 & 1.201 & 0.0000 & 0.3573 & 4.715 \\
 & $\gamma^{[1000]}$ & 0.0000 & 0.2950 & 1.197 & 0.0000 & 0.2950 & 4.701 \\
\bottomrule
\end{tabular*}
\end{table}

To examine how the spending sequence affects boundary formation, we use the sufficient implementation under the same setting. Table~\ref{tab:gamma_sequence_gaussian} reports empirical bFDR, FDR and power, together with the probability of entering the main phase and the mean entry time for those that enter it. It also gives the mean and median testing threshold for the last hypothesis, calculated over all 1000 repetitions.

\begin{table}[htbp]
\caption{Effect of the spending allocation on BLOCK with $k=1$ and $\alpha=0.1$. }
\label{tab:gamma_sequence_gaussian}
\centering
\small
\setlength{\tabcolsep}{3pt}
\renewcommand{\arraystretch}{1.1}
\begin{tabular*}{\textwidth}{@{\extracolsep{\fill}}lrrrrrrr@{}}
\toprule
& & & & \multicolumn{2}{c}{Main-phase entry} & \multicolumn{2}{c}{Final threshold} \\
\cmidrule(lr){5-6}\cmidrule(lr){7-8}
\makebox[100pt][l]{Spending sequence} & \makebox[26pt][r]{bFDR} & \makebox[26pt][r]{FDR} & \makebox[25pt][r]{Power} & \makebox[45pt][r]{Probability} & \makebox[43pt][r]{Mean time} & \makebox[51pt][r]{Mean} & \makebox[51pt][r]{Median} \\
\midrule
$\gamma_m^{\rm LORD}$ & 0.0100 & 0.0028 & 0.3061 & 1.0000 & 8.92 & $4.39\times10^{-4}$ & $1.74\times10^{-4}$ \\
$\gamma_m^{(1.1)}$ & 0.0180 & 0.0045 & 0.3792 & 1.0000 & 7.02 & $8.68\times10^{-4}$ & $3.70\times10^{-4}$ \\
$\gamma_m^{(2)}$ & 0.0680 & 0.0152 & 0.4500 & 1.0000 & 6.70 & $5.25\times10^{-3}$ & $6.45\times10^{-4}$ \\
$\gamma_m^{(5)}$ & 0.0960 & 0.0204 & 0.2822 & 0.6290 & 3.22 & $8.66\times10^{-3}$ & $9.43\times10^{-6}$ \\
\addlinespace[2pt]
$\gamma_m^{[50]}$ & 0.0260 & 0.0069 & 0.4994 & 1.0000 & 6.46 & $1.40\times10^{-3}$ & $1.51\times10^{-3}$ \\
$\gamma_m^{[100]}$ & 0.0220 & 0.0048 & 0.4390 & 1.0000 & 7.78 & $8.03\times10^{-4}$ & $8.46\times10^{-4}$ \\
$\gamma_m^{[200]}$ & 0.0120 & 0.0034 & 0.3751 & 1.0000 & 9.34 & $4.40\times10^{-4}$ & $4.55\times10^{-4}$ \\
$\gamma_m^{[500]}$ & 0.0040 & 0.0020 & 0.2922 & 1.0000 & 12.82 & $1.87\times10^{-4}$ & $1.91\times10^{-4}$ \\
$\gamma_m^{[1000]}$ & 0.0060 & 0.0015 & 0.2370 & 1.0000 & 16.01 & $1.00\times10^{-4}$ & $1.00\times10^{-4}$ \\
\bottomrule
\end{tabular*}
\end{table}

All nine allocations keep the empirical bFDR below the nominal level of 0.1. The choice of spending sequence affects power in this experiment without changing the validity of the boundary guarantee. We will discuss the mechanism of the effect of the choice of spending sequence on power performance further.

First, the three polynomial allocations exhibit a non-monotone power pattern: power rises and then falls for $q=1.1, 2$ and 5. At $\alpha=0.1$, their first three spending levels $(\gamma_1,\gamma_2, \gamma_3)$ are $(0.09448,0.04408,0.02822)$, $(0.60793,0.15198,0.06755)$ and $(0.96439,0.03014,0.00397)$, respectively. The $q=1.1$ sequence is too diffuse for this finite horizon: only about 52.65\% of its infinite-horizon mass is spent by $T=1000$, leaving the early levels relatively small. Thus it suffers a relatively long process to form the first rejection boundary. The $q=2$ sequence assigns a substantial level to the first test while preserving meaningful opportunities to form or raise the boundary at subsequent tests. By contrast, $q=5$ places about 96.44\% of the entire budget on the first term, after which its spending levels collapse. It therefore enters the main phase in only 629 of the 1000 repetitions, while the other 371 repetitions never form a boundary and give rejections to nothing.

For $q=5$, the large mean final threshold contrasts with a near-zero median of \mbox{$9.43\times10^{-6}$}, indicating a strongly right-skewed distribution. A small subset of paths with large early boundaries raises the mean, while many paths retain very small thresholds or never form a boundary. This is consistent with the power analysis in Section~\ref{sec:power_analysis}: an aggressive sequence can create a higher boundary when it succeeds, but power also depends on the probability of forming that boundary within the observation horizon.

Second, the uniform-prefix allocations show the effect of the larger boundary p-values induced by finite-horizon front-loading. Because non-null hypotheses are relatively common in this experiment, reducing the support from 1000 to 50 raises the early level from $0.1/1000$ to $0.1/50$ without increasing the risk of failing to encounter an early signal. All five allocations form a boundary in every repetition, while the mean entry time increases as the spending is more conservative. The larger early levels also permit less significant, and hence larger, rejected p-values. For $k=1$, such a p-value becomes the boundary $B_t$ and continues to contribute through the main-phase threshold even after the finite spending support has been exhausted. Accordingly, both the mean final threshold and power increase as the support contracts from 1000 to 50.

Proposition~\ref{prop:uniform_power} quantifies how the spending prefix determines the limiting boundary and power under the independent mixture model. The present simulations examine the same spending mechanism in finite streams with temporal dependence. For BLOCK, the spending sequence is therefore not merely a schedule of isolated testing opportunities: it helps establish the least significant rejected p-value, which then becomes a persistent state variable governing future rejections. This differs fundamentally from the role of the slowly decaying sequences recommended for online FDR procedures, where alpha wealth must remain available throughout a potentially unbounded stream. Front-loading can be advantageous for boundary power because a sufficiently large early boundary can sustain later rejections, but a finite-support allocation can be fragile when signals are sparse or arrive late. We therefore recommend the normalized $m^{-2}$ sequence as a transparent infinite-horizon baseline in the remaining experiments unless stated otherwise.

\subsection{Graphical allocation}
\label{appendix:graphical_allocation}

We use the same Gaussian setting of Section~\ref{sec:simu} to evaluate the graphical allocation. Each of the nine spending sequences in Table~\ref{tab:suff_exact_allocations_full} supplies initial node weights $w_t=\gamma_t$, with fixed forward edges $g_{j,t}=2^{-(t-j)}$ for $j<t$. Within each intersection, weights of excluded nodes are redistributed along these edges. The graphical threshold is computed by the representative-state method in Proposition~\ref{prop:frontier}. We compare the graphical allocation with the rank allocation, for which the base level is computed using the sufficient formula \eqref{eq:single_rank_level}. 

Table~\ref{tab:suff_graphical_allocations} shows that both allocations keep the empirical $k$-bFDR below the nominal level. Graphical allocation gives modest power gains for most sequences. Its computation time increases markedly from $k=1$ to $k=2$, whereas the sufficient implementation changes little. At $k=1$, the graphical recursion retains a single representative, since including a local hit already causes the intersection to be rejected. At $k=2$, intersections with one local hit remain unrejected and can allocate different budgets to future hypotheses, so these states accumulate and require separate updates. By contrast, the sufficient implementation computes its level directly from the protected count $|\mathcal D(t-1)|$ through the rank formula, avoiding this growth in the number of states.

\begin{table}[htbp]
\caption{Empirical $k$-bFDR, power and computation time for the original allocation with the sufficient implementation and graphical allocation at $\alpha=0.1$.}
\label{tab:suff_graphical_allocations}
\centering
\small
\setlength{\tabcolsep}{5pt}
\renewcommand{\arraystretch}{1.05}
\begin{tabular*}{\textwidth}{@{\extracolsep{\fill}}lrrrrrr@{}}
\toprule
& \multicolumn{3}{c}{Sufficient} & \multicolumn{3}{c}{Graphical} \\
\cmidrule(lr){2-4}\cmidrule(lr){5-7}
Weight sequence & $k$-bFDR & Power & Time (ms) & $k$-bFDR & Power & Time (ms) \\
\midrule
\multicolumn{7}{l}{\textit{Panel A: $k=1$}} \\
$\gamma^{\rm LORD}$ & 0.0100 & 0.3061 & 1.101 & 0.0100 & 0.3120 & 1.720 \\
$\gamma^{(1.1)}$ & 0.0180 & 0.3792 & 1.104 & 0.0200 & 0.3839 & 1.723 \\
$\gamma^{(2)}$ & 0.0680 & 0.4500 & 1.103 & 0.0680 & 0.4516 & 1.723 \\
$\gamma^{(5)}$ & 0.0960 & 0.2822 & 0.913 & 0.0810 & 0.2861 & 1.586 \\
$\gamma^{[50]}$ & 0.0260 & 0.4994 & 1.108 & 0.0360 & 0.5115 & 1.728 \\
$\gamma^{[100]}$ & 0.0220 & 0.4390 & 1.105 & 0.0300 & 0.4579 & 1.726 \\
$\gamma^{[200]}$ & 0.0120 & 0.3751 & 1.105 & 0.0200 & 0.3961 & 1.727 \\
$\gamma^{[500]}$ & 0.0040 & 0.2922 & 1.103 & 0.0110 & 0.3113 & 1.725 \\
$\gamma^{[1000]}$ & 0.0060 & 0.2370 & 1.101 & 0.0090 & 0.2530 & 1.722 \\
\addlinespace[4pt]
\multicolumn{7}{l}{\textit{Panel B: $k=2$}} \\
$\gamma^{\rm LORD}$ & 0.0000 & 0.2850 & 1.196 & 0.0000 & 0.2884 & 6.749 \\
$\gamma^{(1.1)}$ & 0.0000 & 0.3533 & 1.200 & 0.0000 & 0.3544 & 7.328 \\
$\gamma^{(2)}$ & 0.0110 & 0.3372 & 1.196 & 0.0130 & 0.3386 & 4.257 \\
$\gamma^{(5)}$ & 0.0030 & 0.0656 & 0.819 & 0.0030 & 0.0708 & 1.846 \\
$\gamma^{[50]}$ & 0.0060 & 0.5376 & 1.204 & 0.0090 & 0.5341 & 3.826 \\
$\gamma^{[100]}$ & 0.0010 & 0.4994 & 1.204 & 0.0020 & 0.5061 & 4.944 \\
$\gamma^{[200]}$ & 0.0000 & 0.4430 & 1.201 & 0.0000 & 0.4545 & 6.724 \\
$\gamma^{[500]}$ & 0.0000 & 0.3573 & 1.203 & 0.0000 & 0.3717 & 9.821 \\
$\gamma^{[1000]}$ & 0.0000 & 0.2950 & 1.203 & 0.0000 & 0.3065 & 10.607 \\
\bottomrule
\end{tabular*}
\end{table}

\subsection{Gaussian sensitivity}
\label{appendix:gaussian_sensitivity}

We extend the dependent Gaussian experiment in Section~\ref{sec:simu} by varying the nominal level, signal strength and signal proportion. Throughout this subsection, we use $T=1000$, $\rho=0.5$ and $L=20$, with 1000 repetitions per configuration and no feedback or memory decay.

\begin{figure}[htb]
\centering
\includegraphics[width=\textwidth]{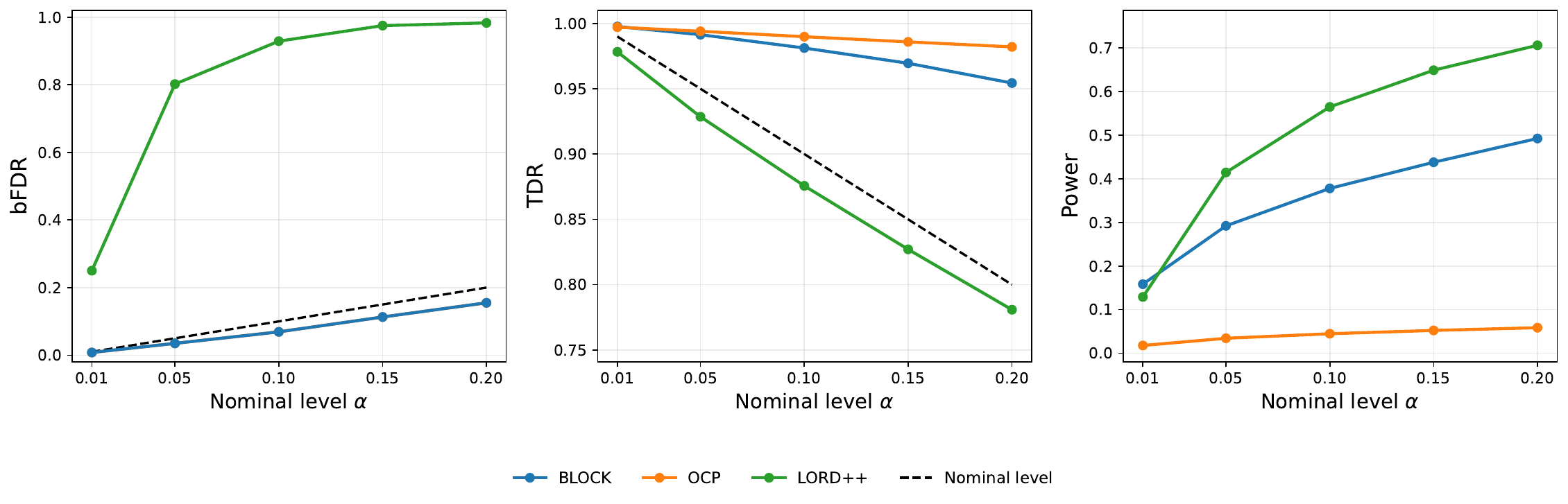}
\caption{bFDR, TDR and power at $T=1000$ across nominal levels for BLOCK, OCP and LORD++, with $k=1$ and $\pi_1=0.2$.}
\label{fig:alphachange}
\end{figure}

We first vary $\alpha\in\{0.01,0.05,0.1,0.15,0.2\}$ and evaluate the procedures at time $T$. Figure~\ref{fig:alphachange} compares BLOCK, OCP based on closed Alpha-Spending, and LORD++ with $k=1$, $\pi_1=0.2$ and $\mu_c=3$. All three procedures use polynomial spending $\gamma_m^{(2)}=m^{-2}/Z(2,1)$ and are evaluated on the same simulated streams.

Across the nominal levels considered, BLOCK keeps empirical bFDR below the target and maintains high TDR. Its power increases with $\alpha$ and remains substantially higher than that of OCP, whose bFDR curve coincides with that of BLOCK. LORD++ achieves higher power at moderate and larger nominal levels, but its TDR is lower and its boundary error approaches one.

\begin{figure}[htb]
\centering
\includegraphics[width=\textwidth]{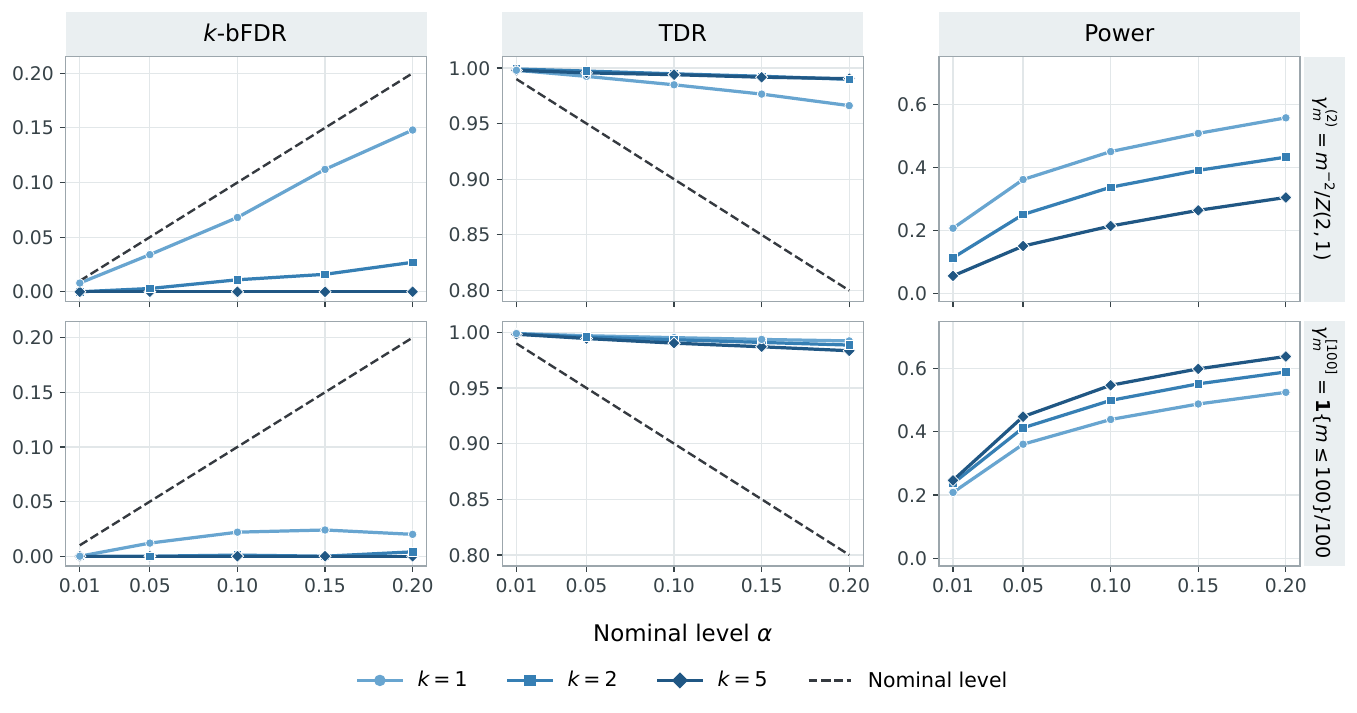}
\caption{Empirical $k$-bFDR, TDR and power of BLOCK at $T=1000$ across nominal levels for $k\in\{1,2,5\}$ under polynomial spending (top) and uniform spending over the first 100 ranks (bottom). Dashed lines mark $\alpha$ for $k$-bFDR and $1-\alpha$ for TDR.}
\label{fig:kchange_combined}
\end{figure}
Figure~\ref{fig:kchange_combined} examines BLOCK with $\pi_1=0.3$ and $k\in\{1,2,5\}$ over the same nominal levels, keeping $\mu_c=3$. The top row uses polynomial spending $\gamma_m^{(2)}$, and the bottom row uses uniform spending $\gamma_m^{[100]}=100^{-1}\ind\{m\leq100\}$.
Both allocations keep empirical $k$-bFDR below the nominal level. Power decreases with $k$ under polynomial spending, whereas the uniform-prefix allocation generally benefits from larger $k$. These terminal-time comparisons agree with the patterns in Figures~\ref{fig:online_monitoring_k}, and show that they persist across the nominal levels considered.

\begin{figure}[htb]
\centering
\includegraphics[width=\textwidth]{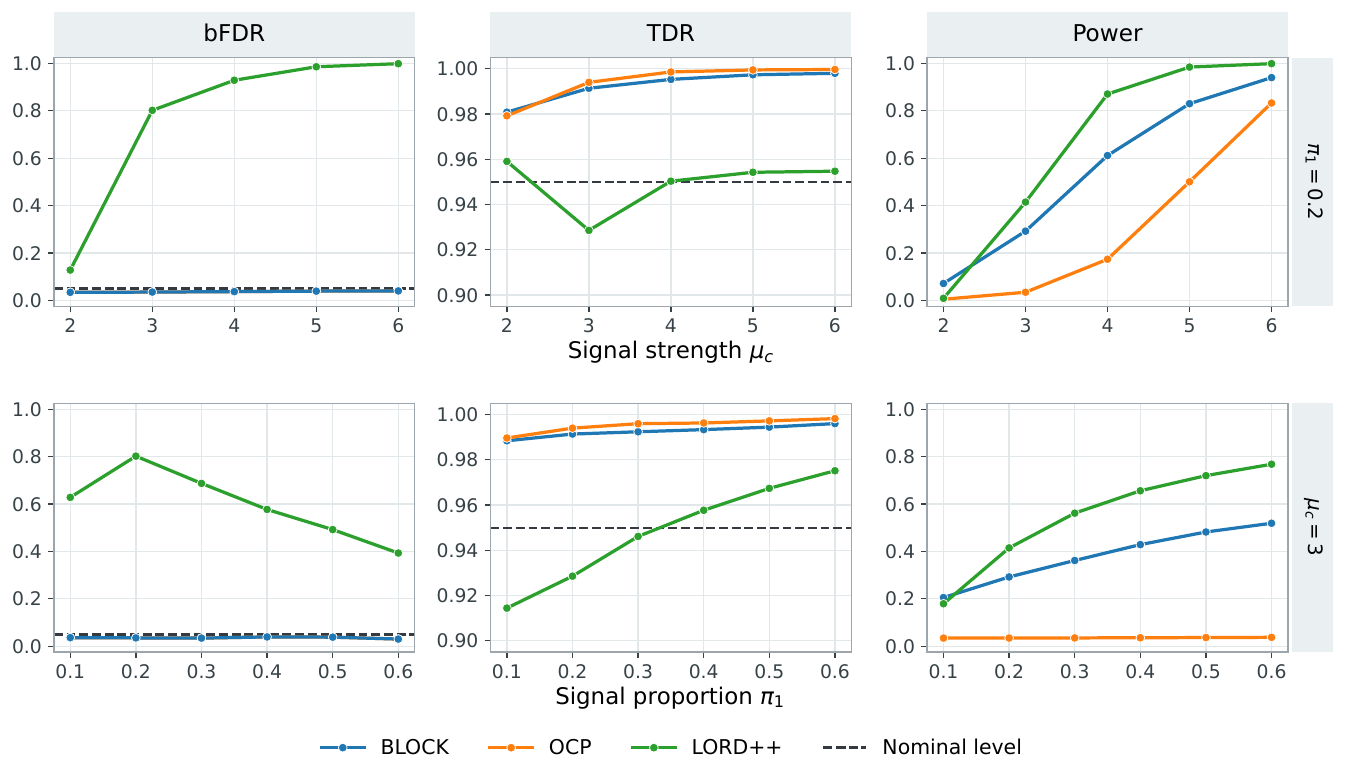}
\caption{Sensitivity of bFDR, TDR and power to signal strength (top) and signal proportion (bottom) in the dependent Gaussian experiment. Dashed lines mark $\alpha=0.05$ for bFDR and $1-\alpha=0.95$ for TDR.}
\label{fig:gaussian_signal_sensitivity}
\end{figure}

We next fix $k=1$ and $\alpha=0.05$ and vary the signal strength and signal proportion separately, using polynomial spending $\gamma_m^{(2)}$ for all three procedures and 1000 repetitions. In the top row of Figure~\ref{fig:gaussian_signal_sensitivity}, we vary $\mu_c\in\{2,3,4,5,6\}$ with $\pi_1=0.2$.
As signals become stronger, BLOCK detects a larger proportion of the non-nulls while keeping empirical bFDR below the nominal level and maintaining high TDR. Its bFDR curve coincides with that of OCP, but its power is substantially higher, especially for moderate signals. The difference reflects the ability of BLOCK to admit further discoveries through a protected boundary. LORD++ achieves high power for strong signals, but its boundary error approaches one, even when its overall FDR is comparatively small. Thus, stronger signals improve discovery yield without necessarily improving the reliability of the weakest discovery.

In the bottom row of Figure~\ref{fig:gaussian_signal_sensitivity}, we vary $\pi_1\in\{0.1,0.2,\ldots,0.6\}$ with $\mu_c=3$. The power of BLOCK increases as signals become more frequent, while its empirical bFDR remains below the nominal level and its TDR stays high. OCP has the same empirical boundary error but detects a much smaller proportion of signals. LORD++ is more powerful at most signal proportions, although its boundary error remains substantially above the nominal level. Its boundary error generally declines as signals become more prevalent beyond the sparsest settings, reflecting the changing composition of the stream. Across these settings, BLOCK combines increasing discovery yield with reliable boundary discoveries.

\subsection{Memory decay and the spending sequence}
\label{appendix:memory_decay_experiment}

We study memory-decay BLOCK under the same Gaussian model with $T=1000$, $\pi_1=0.3$, $\mu_c=4$, $L=20$ and $\rho=0.5$. We set $\eta=0.99$ and use no feedback, so the memory-decay weakness score is $q_{j,t}=\eta^{t-j}p_j$. We show results for $k\in\{1,2,5\}$ and $\alpha\in\{0.01,0.05,0.10,0.15,0.20\}$. The three spending sequences are $\gamma_m^{\rm LORD}$, $\gamma_m^{(2)}=m^{-2}/Z(2,1)$ and $\gamma_m^{[100]}=100^{-1}\ind\{m\leq100\}$, as defined in Appendix~\ref{appendix:gamma_sequence}. All configurations are evaluated on the same 1000 Gaussian data streams.

\begin{figure}[htb]
\centering
\includegraphics[width=\textwidth]{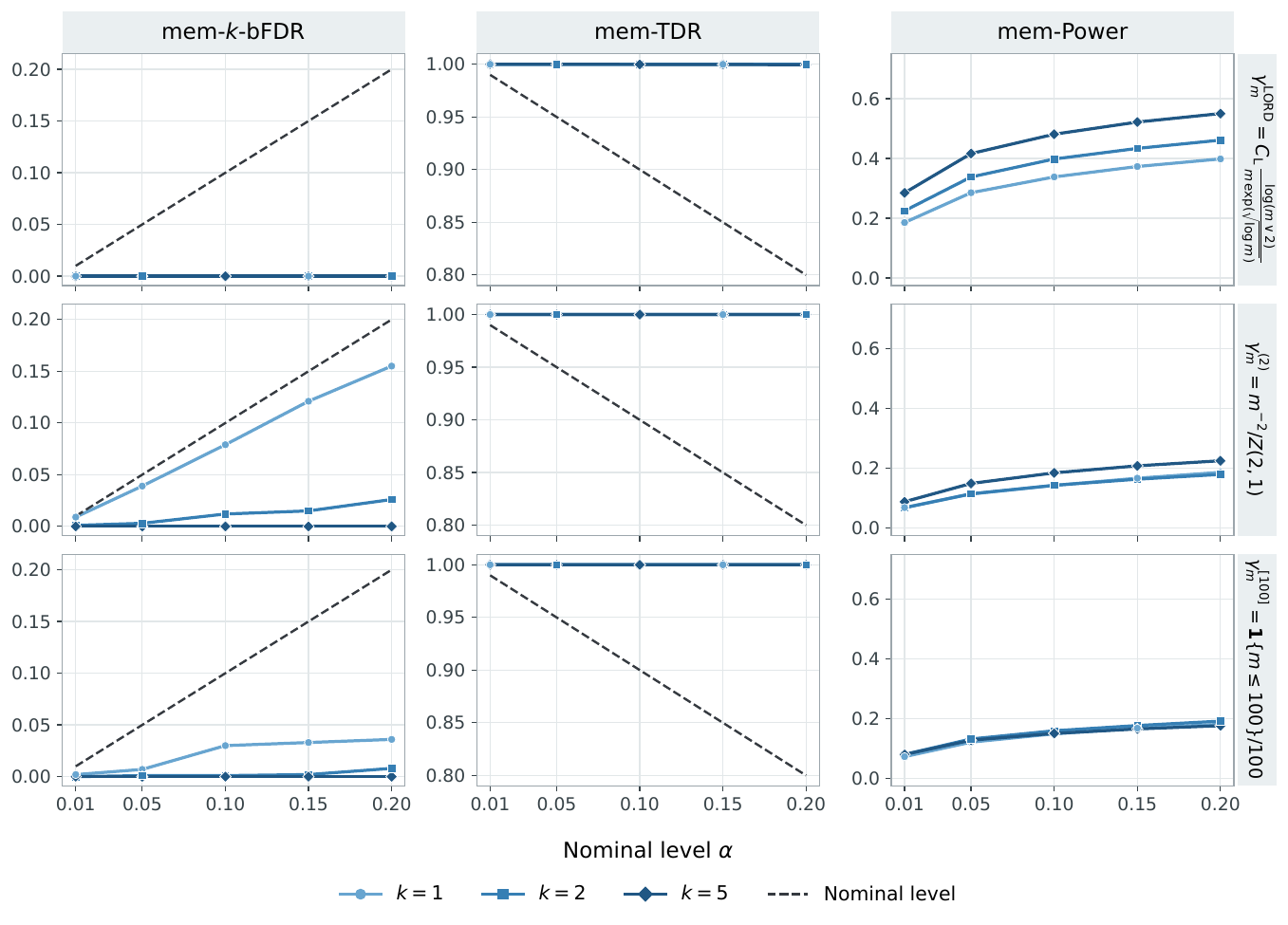}
\caption{Memory-decay $k$-bFDR, memory-weighted TDR and power of BLOCK at $T=1000$ across nominal levels for $k\in\{1,2,5\}$. From top to bottom, rows show LORD, polynomial and uniform spending over the first 100 ranks, respectively.}
\label{fig:memory_decay_combined}
\end{figure}

Figure~\ref{fig:memory_decay_combined} reports memory-decay $k$-bFDR from \eqref{eq:discount_error}, together with memory-weighted TDR and power at time $T$. As in the main text, we display ${\rm mem\text{-}TDR}=1-{\rm mem\text{-}FDR}$. Writing $\omega_{t,T}=\eta^{T-t}$, the memory-weighted FDR and power are
\begin{equation*}
{\rm mem\text{-}FDR}
=E\left\{\frac{\sum_{t=1}^T \omega_{t,T}(1-\theta_t)\delta_t}
{\left(\sum_{t=1}^T \omega_{t,T}\delta_t\right)\vee1}\right\},~
{\rm mem\text{-}Power}
=E\left\{\frac{\sum_{t=1}^T \omega_{t,T}\theta_t\delta_t}
{\left(\sum_{t=1}^T \omega_{t,T}\theta_t\right)\vee1}\right\}.
\end{equation*}

Thus, these power curves emphasize detection of recent signals. The boundary error is assessed by selecting the $k$ largest decayed weakness scores, rather than by weighting the ordinary boundary error after selection.

All three allocations keep empirical memory-decay $k$-bFDR below the nominal level, and memory-weighted FDR remains low. The LORD sequence has the highest memory-weighted power throughout the comparison, with power increasing with both $\alpha$ and $k$. At every nominal level shown, memory-weighted power is highest at $k=5$ under polynomial spending and at $k=2$ under uniform spending. These patterns reflect how spending interacts with a boundary whose contribution fades over time.

For ordinary BLOCK with no memory decay, an early boundary provides a persistent lower bound on subsequent thresholds. With memory decay, its contribution decreases geometrically unless a new rejection replaces a boundary member, which requires support from the closed-testing component. The rejections below the current boundary do not renew it. The spending sequence therefore affects not only the formation of the initial boundary but also its later renewal.

The slow tail of $\gamma_m^{\rm LORD}$ leaves useful testing levels at later ranks and supports continued detection as old boundary scores fade. Increasing $k$ raises these closed-testing levels and thus contributes to the sustained gain in power. The $m^{-2}$ sequence concentrates more budget near the start, so its small tail leads to lower recent-signal power. Nevertheless, as the early boundary decays, the $k$-fold increase in the closed-testing component becomes more influential. This explains why larger $k$ can improve memory-weighted power here, in contrast to the decreasing power pattern for ordinary BLOCK in the top row of Figure~\ref{fig:online_monitoring_k}.

Uniform spending over the first 100 ranks can support early discoveries, but its closed-testing component vanishes once the effective rank exceeds 100. From that point onwards, the boundary can no longer be renewed and its threshold decays geometrically, whereas under the ordinary procedure a boundary formed within the spending window can continue to support later discoveries. Moreover, a larger $k$ requires more boundary members; after spending ends, the $k$th decayed score can be small even when some early rejected p-values are large. In this experiment, memory-weighted power decreases when $k$ increases from 2 to 5 under uniform spending. These results suggest that a short spending window effective without memory decay may not remain effective when recent discoveries are the focus.

\subsection{Effect of feedback}
\label{appendix:feedback_experiment}

We next examine the feedback-enhanced version of BLOCK under the dependent Gaussian model of Section~\ref{sec:simu}. We set $T=1000$, $k=1$, $\alpha=0.05$, $\pi_1=0.5$, $\mu_c=2$, $L=20$ and $\rho=0.5$, use $\gamma_m=m^{-2}/Z(2,1)$, and apply no memory decay. The state of each hypothesis is revealed after a fixed delay $\Delta$, with $\Delta=0$ denoting immediate feedback before the next test. We compare $\Delta\in\{0,2,10,20,100\}$ with no feedback, represented by $\Delta=T+1$. Table~\ref{tab:feedback_delay} reports results from 1000  repetitions.

\begin{table}[htbp]
\caption{Effect of feedback delay in the Gaussian experiment with $\mu_c=2$. The last column is the average closed-testing rank used for the last hypothesis.}
\label{tab:feedback_delay}
\centering
\begin{tabular}{lrrrr}
\toprule
Feedback delay $\Delta$ & bFDR & FDR & Power & Final closed rank \\
\midrule
$0$                 & 0.029 & 0.0134 & 0.1891 & 499.86 \\
$2$                 & 0.030 & 0.0111 & 0.1561 & 500.85 \\
$10$                & 0.028 & 0.0103 & 0.1424 & 504.86 \\
$20$                & 0.028 & 0.0103 & 0.1412 & 509.85 \\
$100$               & 0.027 & 0.0102 & 0.1401 & 549.88 \\
No feedback ($T+1$) & 0.027 & 0.0102 & 0.1400 & 997.50 \\
\bottomrule
\end{tabular}
\end{table}

Both error criteria remain below the nominal level for every delay. Earlier feedback improves power, with the gain diminishing as the delay increases. As explained in Section~\ref{sec:feedback}, verified alternatives are excluded from the effective spending rank. Earlier revelation therefore produces smaller ranks and larger spending coefficients, allowing additional signals to be detected. A reduction in the final rank alone is not sufficient: when feedback arrives late, it has little opportunity to affect earlier decisions, which explains the small power gain for long delays.

We also vary the signal strength over $\mu_c\in\{1,2,3,4\}$, keeping all other parameters unchanged. Table~\ref{tab:feedback_signal_strength} compares immediate feedback with no feedback at each signal strength. The relative gain is the difference in mean power divided by the no-feedback mean power, expressed as a percentage.

\begin{table}[htbp]
\caption{Power and relative power gain from immediate feedback at different signal strengths.}
\label{tab:feedback_signal_strength}
\centering
\begin{tabular}{crrr}
\toprule
Signal strength $\mu_c$ & No-feedback power & Power with $\Delta=0$ & Relative gain (\%) \\
\midrule
$1$ & 0.0147 & 0.0224 & 52.4 \\
$2$ & 0.1400 & 0.1891 & 35.1 \\
$3$ & 0.4819 & 0.5155 & 7.0 \\
$4$ & 0.7610 & 0.7729 & 1.6 \\
\bottomrule
\end{tabular}
\end{table}

The relative power gain of feedback decreases as signals become stronger, while the empirical bFDR remains below the nominal level. Strong signals already produce small p-values that the no-feedback procedure can detect, leaving less room for improvement. Weaker signals are more sensitive to the testing threshold, so the additional level made available by feedback has a greater effect. The results therefore show that timely feedback is particularly useful for improving detection of weaker signals in this setting.

\subsection{International Mouse Phenotyping Consortium data}
\label{appendix:impc}

The International Mouse Phenotyping Consortium (IMPC) coordinates a large-scale international effort to determine the function of protein-coding mouse genes. The consortium systematically generates knockout mouse lines and subjects them to standardized phenotyping procedures, thereby building a growing catalogue that links genes to mammalian phenotypes \citep{munozfuentes2018impc}. Since new genes and phenotypic measurements enter the repository over time, the resulting sequence of hypotheses provides a natural application of online multiple testing.

Following the real-data analysis of \citet{fischer2024online}, we analyse two online sequences of 5000 p-values from the same IMPC data set derived from the study of sexual dimorphism in mammalian phenotypic traits by \citet{karp2017prevalence}. The variable \texttt{Sex.P.Val} quantifies the evidence for a contribution of sex to the measured phenotype. The variable \texttt{Weight.P.Val} tests whether the body-weight coefficient is zero in the fitted generalized least-squares model for each continuous phenotypic outcome.  The observations form 84 contiguous experimental batches indexed by \texttt{Experimental.Id}. Several consecutive hypotheses within a batch are evaluated using the same group of mice, inducing within-batch dependence among the p-values \citep{tian2021online,fischer2024online}.

We compare BLOCK with $k=1$, OCP, and LORD++ without feedback or memory decay. As in the Gaussian comparison in Section~\ref{sec:simu}, all three procedures use the spending sequence $\gamma_m=C/m^2$, where $C=1/Z(2,1)$. We consider $\alpha\in\{0.05,0.1,0.2\}$. Table~\ref{tab:impc_rejections} presents the number of rejections for both p-value sequences after all 5000 hypotheses have been tested.

\begin{table}[htbp]
\caption{Rejection numbers for the IMPC sex-effect and weight-covariate p-values.}
\label{tab:impc_rejections}
\centering
\small
\setlength{\tabcolsep}{5pt}
\begin{tabular}{lrrrrrr}
\toprule
& \multicolumn{3}{c}{\texttt{Sex.P.Val}} & \multicolumn{3}{c}{\texttt{Weight.P.Val}} \\
\cmidrule(lr){2-4}\cmidrule(lr){5-7}
Procedure & $\alpha=0.05$ & $\alpha=0.10$ & $\alpha=0.20$ & $\alpha=0.05$ & $\alpha=0.10$ & $\alpha=0.20$ \\
\midrule
BLOCK ($k=1$) & 2022 & 2774 & 2774 & 2112 & 3112 & 3112 \\
OCP & 707 & 800 & 864 & 1610 & 1657 & 1714 \\
LORD++ & 2438 & 2663 & 2963 & 3176 & 3312 & 3602 \\
\bottomrule
\end{tabular}
\end{table}

For both p-value sequences and all three nominal levels, BLOCK rejects substantially more hypotheses than OCP. This reflects the difference between protecting the boundary and controlling the more stringent family-wise error event. Relative to LORD++, the rejection yield of BLOCK remains of the same order. For the sex-effect p-values, BLOCK makes fewer rejections at $\alpha=0.05$ and $0.2$, but more at $\alpha=0.1$. For the weight-covariate p-values, it makes fewer rejections at all three levels, although the difference is small at $\alpha=0.1$. Although bFDR has often been more conservative than FDR control in simulation studies and previous empirical comparisons \citep{zhang2026generalized}, BLOCK still attains a rejection yield broadly comparable to that of LORD++. Since the true states are unknown, such a comparison is based on the number of rejections and evidence in simulation and prior research rather than realized error rates.

\end{document}